\documentclass[preprint,11pt]{elsarticle}

\usepackage{amsmath}
\usepackage{amssymb}
\usepackage{mathtools}

\usepackage[mathscr]{eucal} 
\makeatletter
\@ifclassloaded{USG}{}{}
\makeatother
\usepackage{bm}             
\usepackage{upgreek}        
\usepackage{siunitx}        
\DeclareSIUnit\mmhg{mmHg}

\usepackage{xcolor}
\definecolor{colUniBwOr}{rgb}{0.929,0.431,0.0} 
\definecolor{colUniBwGr}{RGB}{113,112,114} 
\definecolor{matlabBlue}{rgb}{0 0.4470 0.7410} 
\definecolor{matlabOrange}{rgb}{0.8500 0.3250 0.0980} 
\definecolor{matlabYellow}{rgb}{0.9290 0.6940 0.1250} 
\definecolor{matlabGreen}{rgb}{0.4660 0.6740 0.1880} 

\definecolor{displacmentgreen}{HTML}{00891B}   
\definecolor{forcered}{HTML}{00891B}   

\definecolor{OIblue}{HTML}{0072B2}
\definecolor{OIorange}{HTML}{E69F00}
\definecolor{OIgreen}{HTML}{009E73}
\definecolor{OIverm}{HTML}{D55E00}
\definecolor{OIpurple}{HTML}{CC79A7}
\definecolor{OIred}{HTML}{D55E00}

\definecolor{MCBlue}{HTML}{4682B4}
\definecolor{MCGreyparaview}{HTML}{b0b7c3}

\definecolor{Markeryellow}{HTML}{ffff00}

\definecolor{PresentationBlue}{RGB}{170,184,219}
\definecolor{PresentationOrange}{RGB}{241,193,159}
\definecolor{PresentationTeal}{RGB}{166,204,196}
\definecolor{PresentationRose}{RGB}{224,163,170}

\include{preamble-doc-settings}

\newcommand{\apriori}{\emph{a priori}}

\newcommand{\SoftwarePackage}[1]{\textsc{#1}} 

\newcommand{\abaqus}{\SoftwarePackage{Abaqus}}
\newcommand{\beamme}{\SoftwarePackage{BeamMe}}

\newcommand{\transpose}[1]{{#1}^T}						
\newcommand{\abs}[1]{\left| {#1} \right|}				

\newcommand{\identitymatrix}{\mat{I}}

\newcommand{\macaulaybrack}[1]{\langle {#1} \rangle}

\newcommand{\area}{A}			
\newcommand{\youngsmod}{E}		
\newcommand{\shearmod}{G}
\newcommand{\poloarmoment}{I}

\newcommand{\youngsmodof}[1]{\youngsmod^{#1}}
\newcommand{\areaof}[1]{\area^{#1}}

\newcommand{\trace}{\text{tr}}

\newcommand{\klr}[1]{\left(#1\right)}

\newcommand{\vct}[1]{\boldsymbol{#1}}
\newcommand{\mat}[1]{\boldsymbol{#1}}

\newcommand{\norm}[1]{\|{#1}\|}

\newcommand{\virtual}{\delta}							
\newcommand{\initial}{0}

\newcommand{\displacement}{\vct{u}}					    
\newcommand{\solid}{S}
\newcommand{\xref}{\vct{X}}
\newcommand{\xrefX}{X_1}
\newcommand{\xrefY}{X_2}
\newcommand{\xrefZ}{X_3}

\newcommand{\xcurr}{\vct{x}}
\newcommand{\us}{\vct{u}^\solid}

\newcommand{\usdirichinitial}{\hat{\vct{u}}^\solid_{\initial}}
\newcommand{\virtualus}{\virtual \us}
\newcommand{\external}{ext}						
\newcommand{\work}{W}
\newcommand{\cauchystress}{\boldsymbol{\sigma}}
\newcommand{\firstpiolakirchhoff}{\boldsymbol{P}}
\newcommand{\secpiola}{\mat{S}}
\newcommand{\greenlagrangestrain}{\mat{E}}
\newcommand{\rightcauchygreen}{\mat{C}}

\newcommand{\firstinvariant}{I_1}

\newcommand{\jacobian}{J}
\newcommand{\defgrad}{\mat{F}}

\newcommand{\initialnormal}{\vct{N}}

\newcommand{\strainenergyfct}{\Psi\klr{\greenlagrangestrain}}
\newcommand{\strainenergyfunction}{\Psi}
\newcommand{\strainenergyiso}{\strainenergyfunction_{\mathrm{iso}}}
\newcommand{\strainenergyvol}{\strainenergyfunction_{\mathrm{vol}}}
\newcommand{\strainenergyfunctionnhp}{\Psi_{NHP}}

\newcommand{\initialbodyforce}{\hat{\vct{b}}_{\initial}}
\newcommand{\initialtractionsolid}{\hat{\vct{t}}_{\initial}^{\solid}}

\newcommand{\poissonratio}{\nu}

\newcommand{\powerlawlinearparam}{\alpha}
\newcommand{\powerlawstiffeningparam}{\beta}
\newcommand{\volumetricparam}{\gamma}
\newcommand{\bulkmod}{K}

\newcommand{\boundarysolid}{\Gamma^\solid}
\newcommand{\boundaryneumansolid}{\Gamma_N^\solid}							
\newcommand{\boundarydirichsolid}{\Gamma_D^\solid}

\newcommand{\initialvolume}{V_{\initial}}
\newcommand{\initialarea}{A_{\initial}}

\newcommand{\domainsolidinitial}{\Omega^{\solid}_{\initial}}

\newcommand{\potential}{\Pi}

\newcommand{\beam}{B}
\newcommand{\beamdomain}{\Omega^{\beam}}				
\newcommand{\beamlenght}{l_{\beam}}
\newcommand{\beamarclength}{s}
\newcommand{\beamcenterline}{\vct{r}}

\newcommand{\beamcenterlinesds}{\vct{r}'\klr{\beamarclength}}
\newcommand{\beammatdefmeas}{\vct{\Gamma}}					
\newcommand{\beammatcurvevector}{\vct{\Omega}}				

\newcommand{\beamcrossectionradius}{R}

\newcommand{\beamspinvector}{\boldsymbol{\Lambda}}

\newcommand{\externalbeammoment}{\vct{m}^{\external}}
\newcommand{\externalbeamforce}{\vct{f}^{\external}}

\newcommand{\beaminternalforce}{\vct{n}}
\newcommand{\beaminternalmoment}{\vct{m}}
\newcommand{\beaminternalforcematerial}{\vct{N}}
\newcommand{\beaminternalmomentmaterial}{\vct{M}}

\newcommand{\beamtosolid}{BS}
\newcommand{\beamtobeam}{BB}

\newcommand{\beamconsitF}{\mat{C}_F}						
\newcommand{\beamconsitM}{\mat{C}_M}						

\newcommand{\beamyoungsmod}{\youngsmod^{\beam}}
\newcommand{\beamshearsmod}{\shearmod^{\beam}}

\newcommand{\gap}{g}
\newcommand{\contactangle}{\alpha_c}
\newcommand{\contactangleone}{\alpha_{c,1}}
\newcommand{\contactangletwo}{\alpha_{c,2}}
\newcommand{\contactanglei}{\alpha_{c,i}}

\newcommand{\btb}{BB}

\newcommand{\penaltyfactor}{\epsilon}

\newcommand{\beamtangentvector}{\vct{t}}

\newcommand{\btbpoint}{p}
\newcommand{\btbpointpenalty}{\penaltyfactor_{\btbpoint}}

\newcommand{\gapbtbpoint}{\gap^{\btb}_{\btbpoint}}

\newcommand{\btbline}{l}
\newcommand{\btblinepenalty}{\penaltyfactor_{\btbline}}

\newcommand{\gapbtbparallel}{\gap^{\btb}_{\btbline}}

\newcommand{\couplingdistance}{\vct{d}_{ij}}
\newcommand{\couplingset}{\mathcal{C}}
\newcommand{\pointcoupling}{\mathrm{cpl}}
\newcommand{\pointcouplingparam}{\penaltyfactor_{\pointcoupling}}

\newcommand{\unitvec}{\vct{e}}
\newcommand{\unitvecx}{\vct{e}_x}

\newcommand{\radius}{r}

\newcommand{\positionx}{\vct{x}}

\newcommand{\diam}{d}

\newcommand{\fd}{fd}
\newcommand{\length}{l}
\newcommand{\fdtotalhelixlength}{l_{h}}
\newcommand{\fdbraidingangle}{\alpha_{\fd}}
\newcommand{\fdpitchgangle}{\beta_{\fd}}
\newcommand{\rfd}{\radius_{\fd}}
\newcommand{\lfd}{\length_{\fd}}
\newcommand{\dfd}{\diam_{\fd}}

\newcommand{\rfdwire}{\radius_w}
\newcommand{\dfdwire}{\diam_w}
\newcommand{\lfdcenterline}{\length^{\fd}_{c}}

\newcommand{\fdinterwoovenfamiliy}{n_{if}}
\newcommand{\fdbradingdirection}{d_{b}}
\newcommand{\fdwavelength}{L_{c}}
\newcommand{\fdw}{w_{\fd}} 

\newcommand{\parametert}{t}

\newcommand{\fdxparametricsingle}{\vct{x}_{\fd}\klr{\parametert,\fdbradingdirection,\fdwireindex}}

\newcommand{\fdinterwoovenamplitude}{A_p}

\newcommand{\nwire}{n_w}

\newcommand{\statezero}{0}
\newcommand{\stateone}{1}
\newcommand{\statetwo}{2}
\newcommand{\statethree}{3}

\newcommand{\mcat}{MC}

\newcommand{\mcatthickness}{t_{\mcat}}

\newcommand{\dmcatzero}{\diam_{\mcat}^{\statezero}}
\newcommand{\dmcatone}{\diam_{\mcat}^{\stateone}}

\newcommand{\dmcatthree}{\diam_{\mcat}^{\statethree}}

\newcommand{\lmcat}{\length_{\mcat}}

\newcommand{\loadstepparameter}{\lambda}

\newcommand{\statefrom}[2]{#1 \rightarrow #2}

\newcommand{\disfctzerotothree}{\displacement^{\statefrom{\statezero}{\statethree}}(\xref,\loadstepparameter)}

\newcommand{\pressureblood}{p_{b}}
\newcommand{\pressureintracanial}{p_{ic}}

\newcommand{\cosserats}{s}
\newcommand{\deploymentpath}{\vct{c}_{\mathrm{p}}}
\newcommand{\crosssectionangle}{\phi}
\newcommand{\cosseratcenterline}{\vct{c}}

\newcommand{\cosseratrotation}{\mat{R}}

\newcommand{\cosseratlength}{\length_{c}}

\newcommand{\disfct}[2]{\boldsymbol{u}^{#1\rightarrow #2}}
\newcommand{\cosseratinterpfactwo}{f}

\newcommand{\cosserattwist}{\boldsymbol{\kappa}}
\newcommand{\cosseratdirectionofcircularsection}{\boldsymbol{e}_{\mathrm{r}}}

\newcommand{\rcosserattorus}{\radius_{tor}}

\newcommand{\toruspoloidaldirection}{\theta_{pol}}

\newcommand{\centerlinetorus}{\cosseratcenterline_T(\parametert)}

\newcommand{\mcr}{\mathrm{MCR}}

\newcommand{\wallpoint}{\vct{p}}
\newcommand{\wallpoints}{\{\wallpoint_i\}_{i=1}^{N_w}}
\newcommand{\centerlineinit}{\vct{c}_{\mathrm{seg}}}
\newcommand{\centerlineopt}{\vct{c}_{\mathrm{cl}}}
\newcommand{\generalcenterline}{\vct{c}}
\newcommand{\curvature}{\kappa}
\newcommand{\centerlineparam}{s}
\newcommand{\centerlinedomain}{[0,\cosseratlength]}

\newcommand{\dcompressed}{\diam_c}
\newcommand{\ddecompressed}{\diam_e}

\newcommand{\distcenterline}[1]{d_{#1}}

\newcommand{\nwall}{N_w}

\newcommand{\distancefdaneurysm}{d_{FD-A}}

\newcommand{\logisticsteepness}{a_{\lambda}}
\newcommand{\logisticaxialrate}{a_x}
\newcommand{\loadstepshift}{\loadstepparameter_{\mathrm{shift}}}

\newcommand{\beamarclengthone}{\beamarclength_1}
\newcommand{\beamarclengthtwo}{\beamarclength_2}
\newcommand{\beammatbasevector}{\unitvec_1}					
\newcommand{\contactanglecosine}{z}
\newcommand{\abcweight}{\chi}						
\newcommand{\segmentationangletol}{\Delta\contactangle^{\mathrm{seg}}}
\newcommand{\distbtsunilateral}{d^{\mathrm{ul}}}
\newcommand{\solidsurfxi}{\xi}					
\newcommand{\solidsurfeta}{\eta}
\newcommand{\btspenalty}{\penaltyfactor_{c}}
\newcommand{\btspotential}{\potential^{\beamtosolid}_{c}}
\newcommand{\couplingpotential}{\potential^{\beamtobeam}_{\pointcoupling}}
\newcommand{\fdwireindex}{k}
\newcommand{\fdphaseangle}{\theta}
\newcommand{\fdphaseanglefct}{\fdphaseangle(\parametert,\fdbradingdirection,\fdwireindex)}
\newcommand{\virtualworkbeamint}{\virtual \work^{\beam}_{\mathrm{int}}}
\newcommand{\virtualworkbeamext}{\virtual \work^{\beam}_{\mathrm{ext}}}
\newcommand{\abcpotential}{\potential^{\beamtobeam}_{\mathrm{abc}}}
\newcommand{\virtualworkallanglebeamcontact}{\virtual \work^{\beamtobeam}_{\mathrm{abc}}}
\newcommand{\virtualworkbtscontact}{\virtual \work^{\beamtosolid}_{c}}
\newcommand{\virtualworkcoupling}{\virtual \work^{\beamtobeam}_{\pointcoupling}}
\newcommand{\virtualworktot}{\virtual \work_{\mathrm{tot}}}
\newcommand{\regularizationweight}{w}

\begin{document}

\noindent
\par\bigskip

\begin{frontmatter}

  \title{A mechanics-based approach to virtual deployment of braided flow diverters for cerebral aneurysms}

  \author[imcs]{Martin Frank\corref{cor1}}\ead{martin.frank@unibw.de}
  \author[imcs]{Ivo Steinbrecher}\ead{ivo.steinbrecher@unibw.de}
  \author[tum]{Julian Schwarting}\ead{julian.schwarting@tum.de}
  \author[tum]{Chiara Emrich}\ead{chiara.emrich@tum.de}
  \author[imcs,dsc]{Matthias Mayr}\ead{matthias.mayr@unibw.de}
  \author[tum]{Jan Kirschke}\ead{jan.kirschke@tum.de}
  \author[imcs]{Alexander Popp}\ead{alexander.popp@unibw.de}

  \address[imcs]{Institute for Mathematics and Computer-Based Simulation, Universit\"{a}t der Bundeswehr M\"{u}nchen,\\Werner-Heisenberg-Weg 39, D-85577 Neubiberg, Germany}
  \address[dsc]{Data Science \& Computing Lab, Universit\"{a}t der Bundeswehr M\"{u}nchen,\\Werner-Heisenberg-Weg 39, D-85577 Neubiberg, Germany}
  \address[tum]{Department of Neuroradiology, School of Medicine and Health, TUM University Hospital, Technical University of Munich, Munich, Germany}

  \cortext[cor1]{corresponding author}

  \begin{abstract}
    Flow-diverter treatment of cerebral aneurysms requires a device that conforms to the
patient-specific vessel and covers the aneurysm neck. Predicting its deployed
configuration before the intervention remains challenging. This work proposes a virtual
deployment strategy for braided flow diverters based on fully resolved mechanics,
including the interaction of the device with a deformable, prestressed arterial wall.
Each wire is modeled as a geometrically exact Simo--Reissner beam, and an all-angle
beam-to-beam contact formulation captures the transition from point to line contact
between nearly parallel wires. A newly developed placement procedure gradually bends
the catheter enclosing the device onto the deployment path and translates the clinical
intervention into device compression, placement, and radial expansion. For strongly
curved vessels, the deployment path is obtained from a centerline optimization that
ensures its geometric admissibility.

In a toroidal bending scenario, the variation of the pitch angle agrees well with
established geometrical and experimental reference results. A parameter study on an
aneurysm geometry examines how the nominal device diameter and initial braiding angle
affect the axial position, deployed length, wall apposition, and local metal coverage
ratio. In the investigated configurations, larger nominal diameters increase the
device--vessel gap, whereas larger initial braiding angles locally increase the metal
coverage ratio along the inner vessel curvature. Finally, in a clinically relevant
patient-specific case, the simulation predicts a malapposition at the proximal device
end, which illustrates the challenges of device selection. The proposed framework
thereby provides a basis for the systematic comparison of devices and for
patient-specific virtual treatment planning.

  \end{abstract}

  \begin{keyword}
    Beam Finite Elements, Patient-Specific Modeling, Stent Deployment, Flow Diverter,
    Intracranial Aneurysm
  \end{keyword}
  \begin{graphicalabstract}
    \begin{figure}
      \centering
      \begin{minipage}[b]{\textwidth}
        \centering
        \includegraphics[width=\linewidth]{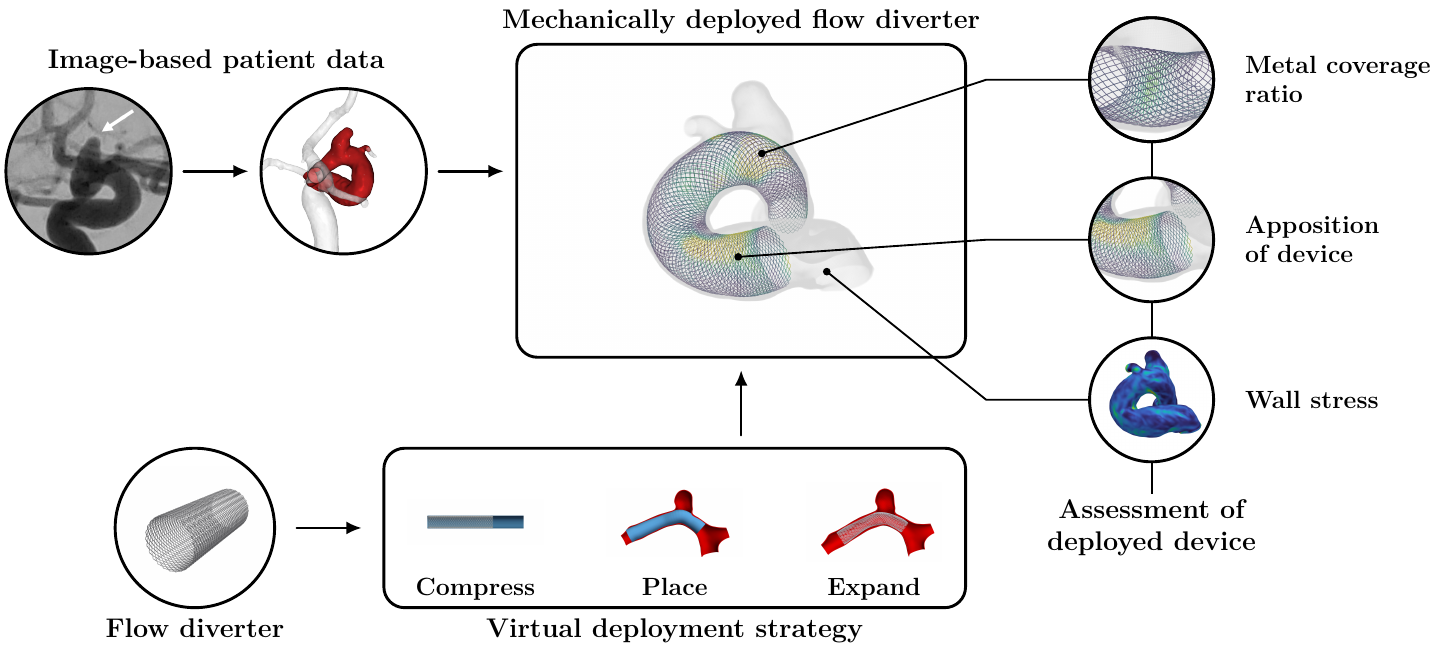}
      \end{minipage}

    \end{figure}
  \end{graphicalabstract}

\end{frontmatter}

\section{Introduction}
\glsresetall

An \textit{aneurysm} denotes a pathological, localized enlargement of an artery
resulting from a focal weakness of the vessel wall~\cite{gasparotti_intracranial_2005}.
In the intracranial vasculature, aneurysms frequently arise in arteries of the circle
of Willis~\cite{keedy_overview_2006,Korja2017} and are therefore often referred to as
intracranial aneurysms or simply~\glspl{ac:CA}. The development and progression
of~\glspl{ac:CA} are driven by inflammation-mediated remodeling and degradation of the
vessel wall, combined with persistent hemodynamic loading that progressively weakens
and enlarges the affected arterial segment~\cite{chalouhi_review_2013}. If left
undetected and untreated, these aneurysms may rupture and result in
a~\gls{ac:SAH}~\cite{ABRAHAM2016901}. Such hemorrhages are associated with substantial
morbidity and mortality and can lead to long-term neurological impairment among
survivors~\cite{findlay_causes_1998}. Depending on their morphology,~\glspl{ac:CA} are
commonly classified as saccular, fusiform, or dissecting
aneurysms~\cite{rice_canetto_review_2025}. The decision to treat an intracranial
aneurysm is guided by an assessment of its rupture risk, which depends on aneurysm
characteristics such as location, size, shape, and documented growth, as well as
patient-specific factors including age or medical
history~\cite{dhar_morphology_2008,wermer_risk_2007,toth_intracranial_2018}. The
currently available treatment options for intracranial aneurysms include endovascular
techniques~\cite{lee_evolution_2022,Pierot_2013}, such as
coiling~\cite{Guglielmi1991a,Guglielmi1991b,eddleman_endovascular_2013,Brilstra1999},
intrasaccular flow disruptors~\cite{liebig_intrasaccular_2015,hecker_comparison_2023},
and~\glspl{ac:FD}~\cite{Alderazi2014,maragkosOverviewDifferentFlow2020,Briganti2015},
as well as microsurgical approaches including
clipping~\cite{desai_adenosine_2017,Britz2004}. For complex aneurysms, particularly
those with challenging geometries, large sizes, wide necks, or unfavorable locations, a
combination of these techniques may be required to achieve durable aneurysm occlusion
while preserving the parent vessel and surrounding
branches~\cite{Higashida1997,wallace_balloon_assisted_2019,vollherbst_web_2020}.
Consequently, selecting the most appropriate treatment strategy constitutes a critical
step in the clinical decision-making process and determining which device or treatment
modality is most suitable for a given aneurysm remains a central challenge in
neurovascular therapy~\cite{lee_evolution_2022,toth_intracranial_2018}.

Among the available treatment modalities,~\glspl{ac:FD} have emerged as a particularly
attractive option for the safe treatment of aneurysms with a wide neck or a dissecting
form~\cite{Briganti2015,Shehata2022,Wakhloo2014}. Unlike conventional endovascular
techniques that primarily target the aneurysm sac itself, flow diversion aims to
reconstruct the parent vessel by placing a densely braided stent across the aneurysm
neck. The device modifies the local hemodynamic environment, reducing the inflow into
the aneurysm sac while maintaining perfusion of the parent artery and adjacent
branches~\cite{Alderazi2014}. Following implantation, the altered flow conditions
promote intra-aneurysmal thrombosis, while endothelialization along the~\gls{ac:FD} and
across the aneurysm neck progressively remodels the vessel, eventually leading to
aneurysm occlusion~\cite{Ravindran2019,DUrso2011}. Owing to these
advantages,~\glspl{ac:FD} have become an important component of neurovascular therapy
and are increasingly considered for a wide range of aneurysm
morphologies~\cite{Lubicz2010}.

In recent years, several commercial software platforms, including PreSize
Neurovascular, Sim\&Size, Ankyras, and AneuGuide, have demonstrated the clinical
utility of virtual treatment planning for flow-diverter interventions. These systems
have been shown to accurately predict deployed device length, foreshortening behavior,
and landing zones, thereby supporting device sizing and procedural planning prior to
intervention~\cite{patankar_how_2022,
ngo_virtual_2023,piergallini_virtual_2020,mantilla_clinical_2023,
tong_predicting_2023,lv_aneuguide_2024,thormann_computational_2024,
sanders_software_based_2025,Rothe2026,ospelComparisonPipelineEmbolization2019}.
Substantial research efforts have focused on the development of transparent and
reproducible virtual stenting approaches capable of predicting the final configuration
of flow-diverting stents in patient-specific vascular geometries. These can be grouped
into three categories: purely geometrical methods, models with simplified mechanics,
and fully resolved mechanical models. In~\cite{janiga_realistic_2013}, a virtual
stenting approach based on free-form deformation was introduced, primarily to
facilitate subsequent hemodynamic
analyses~\cite{berg_virtual_2018,stahlAssessmentFlowdiverterEfficacy2023}. The work
in~\cite{fernandezComputationChangeLength2015} focused on predicting the foreshortening
behavior of braided~\glspl{ac:FD} and the final deployed device length. This concept
was extended in~\cite{bouillotGeometricalDeploymentBraided2016} through a geometrical
braid model capable of estimating local stent porosity. Its clinical potential was
outlined in~\cite{bouillot_virtual_versus_real_2016}. More
recently,~\cite{jeken-ricoVirtualFlowDiverter2024} enhanced the geometrical deployment
concepts with robust validation and mesh embedding strategies for computational fluid
dynamics simulations. Furthermore,~\cite{zavodszkyNovelVirtualFlow2020} proposed a
computationally efficient spring--mass formulation to include a realistic, but
simplified mechanical behavior during the deployment. This approach is able to capture
the expansion, foreshortening, and push--pull occurring during the deployment.

Although purely geometrical deployment methods and models with simplified device
mechanics have demonstrated excellent performance in predicting clinically relevant
quantities such as foreshortening, landing zones, deployed device length, and porosity
distributions at low computational costs, they do not resolve the mechanics of the
individual wires or assume idealized contact between the parent artery and the device.
Consequently, these approaches provide only limited insight into wall apposition and
the mechanical response of the braided structure itself or the arterial vessel.

To overcome these limitations, fully resolved mechanical deployment models based on
finite elements have been developed that explicitly account for the structural behavior
of the~\glspl{ac:FD} during implantation. Early work
by~\cite{bernardiniDeploymentSelfexpandableStents2012,Zunino2016a} investigated
different finite-element representations of self-expandable stents. It was demonstrated
that beam-based formulations can accurately reproduce simplified deployed
configurations while remaining computationally efficient compared to full
three-dimensional solid representations.

Subsequent developments focused on the mechanics of braided devices.
In~\cite{aguirreImplicit3DCorotational2020}, a three-dimensional corotational beam
formulation with frictional contact against rigid surfaces was introduced, which later
formed the basis of the open-source framework
EndoBeams.jl~\cite{bisighiniEndoBeamsjlJuliaFinite2022}. Within this framework, braided
stents were successfully deployed in idealized vascular geometries. However,
beam-to-beam interactions were not explicitly resolved, the braiding pattern was
maintained through kinematic constraints imposed on selected node pairs and no
validation regarding the device mechanics was conducted. In
contrast,~\cite{shiozakiComputationalModelingBraidedstent2021} considered both
beam-to-beam and beam-to-solid contact interactions, enabling a detailed investigation
of the influence of vessel curvature on the mechanical response of braided stents.
Their study demonstrated increasing torsional energy and progressive stent flattening
with increasing arterial curvature.

A major milestone for intracranial flow-diverter modeling was achieved
by~\cite{maComputerModelingDeployment2012}, who introduced a high-fidelity
finite-element deployment framework for braided~\glspl{ac:FD} based on Euler--Bernoulli
beam theory within an explicit time-stepping formulation provided
by~\abaqus~\cite{abaqus2009}. The model captured the complete deployment process from
the delivery catheter into a patient-specific aneurysm geometry and was validated
against analytical braid theory~\cite{jedwabStudyGeometricalMechanical1993}. In a
subsequent study~\cite{maHighFidelityVirtual2013}, the deployment methodology was
validated against in-vitro experiments performed in patient-specific phantom models
while incorporating clinically observed push--pull deployment maneuvers. These studies
demonstrated that finite-element-based deployment can accurately predict the final
configuration of braided~\glspl{ac:FD} in~\glspl{ac:CA}. Building upon this
framework,~\cite{damianoCompactingSingleFlow2017} investigated the hemodynamic
consequences of different deployment strategies and showed that a properly compacted
single~\gls{ac:FD} can achieve flow reduction comparable to that of overlapping
devices.

While these studies primarily focused on predicting the deployed device configuration,
more recent work has emphasized the importance of the mechanical interaction between
the device and the surrounding tissue.
In~\cite{ubachsComputationalModelingBraided2023}, it was demonstrated that
device--vessel interaction substantially influences the mechanical response of braided
implants and concluded that realistic vessel interaction should be taken into account
during device design and evaluation.

In our preceding work~\cite{frank2026mechanicalmodelingbraidedneurovascular}, we
developed a mechanically resolved model specifically designed for braided
neurovascular~\glspl{ac:FD}. The model combines geometrically exact Simo--Reissner beam
elements with beam-to-beam and beam-to-surface contact and was assessed using
established mechanical and geometrical reference cases. The underlying
mixed-dimensional finite-element techniques have also been successfully applied to
clinically relevant coronary interventions~\cite{Datz2025,Datz2026}.

The present contribution builds directly on this model and extends it to a
mechanics-based framework for the virtual deployment of braided~\glspl{ac:FD} in
patient-specific~\gls{ac:CA} geometries. The goal is to combine a mechanically
resolved, explicitly braided device model based on geometrically exact beam elements
with a deformable, prestressed solid representation of the vascular wall to
\textit{in-silico} deploy an~\gls{ac:FD}. In contrast to purely geometrical approaches
and models with simplified mechanics or rigid vessel walls, this framework captures the
coupled deformation of the device and the surrounding vascular tissue. The mechanical
device model and its underlying assumptions were previously quantified against
established literature benchmarks
in~\cite{frank2026mechanicalmodelingbraidedneurovascular}. The proposed computational
deployment strategy is based on a Cosserat curve and uses a simplified radial-expansion
strategy to deploy an~\gls{ac:FD} in a computationally efficient and robust manner.
Throughout this work important relations and considerations regarding the deployment
assumptions and clinical interventional details will be given. Furthermore, it will be
shown that the proposed deployment strategy is capable of providing clinically relevant
information such as wall apposition and local~\gls{ac:MCR}. To this end, the deployment
strategy and the resulting device geometry are additionally verified in a toroidal
bending scenario of a~\gls{ac:MC}. The framework is employed to systematically
investigate how variations in nominal device diameter and initial braiding angle affect
the deployed configuration within an aneurysm geometry.
Finally, the applicability of the framework is demonstrated by an \textit{in-silico}
treatment of a patient-specific aneurysm.

The remainder of this manuscript is organized as follows. In~\cref{sec:preprocessing},
the preprocessing of patient-specific vascular geometries is described. The mechanical
models of the arterial wall, the~\gls{ac:MC}, and the braided~\gls{ac:FD}, including
their contact interactions, are presented in~\cref{sec:mathematicalmodeling}.
Subsequently, the clinical intervention is translated into the proposed
Cosserat-curve-based virtual deployment strategy in~\cref{sec:deployment-strategy}.
In~\cref{sec:results}, the framework is first verified in a toroidal bending scenario,
then applied to an aneurysm geometry to investigate the influence of device diameter
and initial braiding angle, and finally demonstrated for a patient-specific
intervention. The implications and limitations of the proposed approach are summarized
in~\cref{sec:conclusion}.

\section{Preprocessing of patient-specific vascular geometries}\label{sec:preprocessing}
\begin{figure*}
  \centering
  \begin{minipage}[b]{\textwidth}
    \centering
    \includegraphics[width=\linewidth]{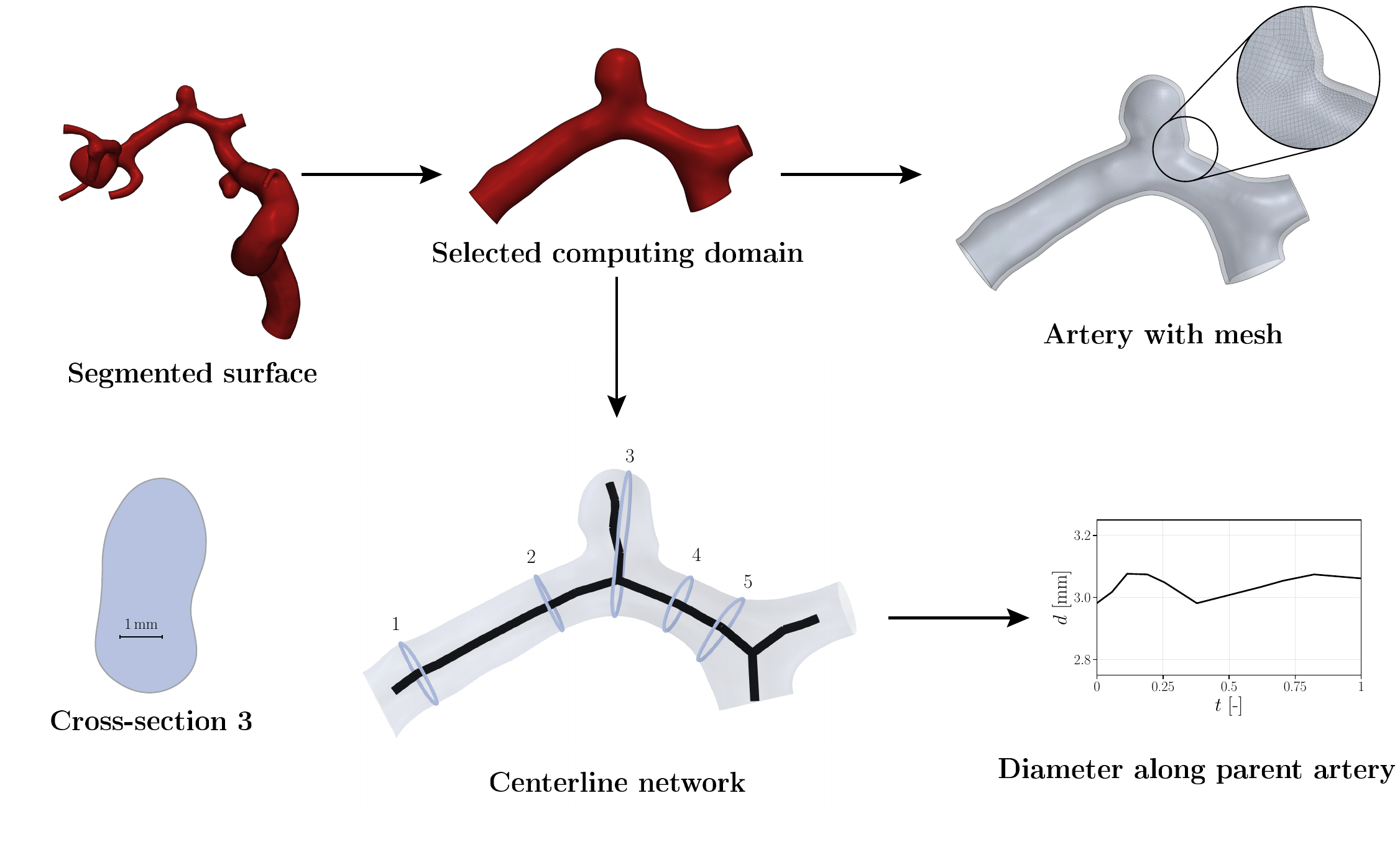}
  \end{minipage}
  \caption{Visualization of the preprocessing pipeline for the
    case~\textit{mca45} from the library~\cite{PozoSoler2017}.}
  \label{fig:overview-preprocessing}
\end{figure*}

The preprocessing pipeline converts patient-specific medical image data into a vascular
wall mesh and extracts the corresponding centerline representation from the
reconstructed vascular geometry. Together, the vascular wall and the centerline provide
the geometric information required for device selection and subsequent virtual
deployment. To this end, the vascular surface is reconstructed from the medical images
by semi-automatic segmentation using the open-source software
\SoftwarePackage{ITK-SNAP}~\cite{py06nimg}. The resulting segmented vessel surface
provides a geometric representation comparable to those available from
open-source~\gls{ac:CA} databases and vascular modeling
frameworks~\cite{PozoSoler2017,Antiga2008,yang2020intra}. The necessary steps of this
pipeline are based on~\cite{frankNumericalSimulationEndovascular2024} and visually
outlined in~\cref{fig:overview-preprocessing}.

The segmented vascular geometry generally contains branches outside the region relevant
to the deployment simulation. The extent of the computational domain is therefore
defined manually and comprises the~\gls{ac:CA}, the aneurysm's parent artery, and the
proximal and distal vessel segments required for the delivery and placement of the
device. The remaining branches are removed by interactively clipping the surface in
\SoftwarePackage{VMTK}~\cite{vmtk}. Once the identifiers of the individual vessel
segments and surfaces are set correctly, all subsequent processing steps are performed
automatically. First, the resulting luminal surface is regularized using the Taubin
smoothing algorithm~\cite{Taubinsmoother} to reduce segmentation artifacts while
limiting undesired surface shrinkage.


A vascular wall with a uniform thickness is subsequently constructed by extruding the
luminal surface along its averaged outward normal directions. The inner surface is
first discretized using quadrilateral elements, which are then swept through the
prescribed wall thickness to generate a three-dimensional hexahedral mesh using
Coreform Cubit~\cite{cubit}. Since the wall thickness is small compared to the local
radii of curvature of the luminal surface, self-intersections of the extruded wall do
not occur for the considered geometries.

The centerline of the~\gls{ac:CA} and in particular the varying diameter along the
parent artery are of interest for the device selection. Therefore, a complete network
of the centerlines is extracted based on the computing domain using a Voronoi
diagram~\cite{Antiga2008} with the software packages \SoftwarePackage{VMTK}~\cite{vmtk}
and \SoftwarePackage{3D-Slicer}~\cite{Fedorov2012MRI}. The resulting network comprises
all vessel branches of the computational domain, including the bifurcations and a
branch leading to the ostium of the~\gls{ac:CA}. The network also provides the vessel
diameter along each segment. Since the subsequent device placement requires the
centerline of the aneurysm's parent artery, the network is reduced to this centerline
and approximated by a spline, with the corresponding vessel diameter assigned along its
length.

\section{Mechanical modeling} \label{sec:mathematicalmodeling}
This section introduces the mechanical models of the individual components involved in
the virtual deployment. First, the arterial wall and the~\gls{ac:MC} are described,
followed by the braided~\gls{ac:FD} model and the contact interactions between all
components. Finally, the resulting coupled finite element problem is summarized.

\subsection{Solid continuum} \label{sec:solidcontinuum}
The solid body is defined within the reference configuration~$\domainsolidinitial
\subset \mathbb{R}^3$, where the boundary of the solid~$\boundarysolid$ is decomposed
into a Dirichlet and a Neumann part~$\boundarysolid =\boundarydirichsolid \cup
\boundaryneumansolid$. The current position is defined by~$\xcurr$ and the displacement
field of the solid is characterized by~$\us(\xref) = \xcurr(\xref) - \xref$
with~$\xref=\transpose{\klr{\xrefX,\xrefY,\xrefZ}}$ defining the reference coordinates.
The deformation gradient and its Jacobian as well as the Green--Lagrange strain tensor
are defined as
\begin{align}
  \defgrad = \frac{\partial \xcurr}{\partial \xref}
  = \identitymatrix + \nabla_{\xref}\us
  ,\quad
  \jacobian= \det(\defgrad) \quad \text{and} \quad
  \greenlagrangestrain
  = \tfrac{1}{2}\left(\transpose{\defgrad}\defgrad - \identitymatrix\right)\text{,}
\end{align}
where~$\identitymatrix$ corresponds to the identity tensor and~$\nabla_{\xref}$ denotes
the gradient operator with respect to the reference coordinates~$\xref$.
The right Cauchy--Green tensor~$\rightcauchygreen$ is defined as~$\rightcauchygreen=\transpose{\defgrad}\defgrad$
and its first invariant as~$\firstinvariant=  \trace\klr{\rightcauchygreen}$.
For a material with strain energy density~$\strainenergyfct$,
the second Piola--Kirchhoff stress tensor follows as
\begin{equation}
  \secpiola = \frac{\partial \strainenergyfct}{\partial \greenlagrangestrain}\text{.}
\end{equation}
The first Piola--Kirchhoff stress tensor is defined as~$ \firstpiolakirchhoff = \defgrad\,\secpiola~$
and the respective Cauchy stress~tensor~$\cauchystress$ by~$\cauchystress = \frac{1}{J}\,\firstpiolakirchhoff\,\transpose{\defgrad}$.
In the reference configuration, the quasi-static balance of linear momentum reads as
\begin{equation}
  \operatorname{Div}_{\xref}\firstpiolakirchhoff + \initialbodyforce = \vct{0}
  \qquad \text{in } \domainsolidinitial,
\end{equation}
where the divergence operator is defined componentwise by~$
  (\operatorname{Div}_{\xref}\firstpiolakirchhoff)_i
  := \partial (\firstpiolakirchhoff)_{iJ}/\partial X_J$.
The Dirichlet and Neumann boundary conditions are
\begin{align}
  \us                                  & = \usdirichinitial \qquad \text{on } \boundarydirichsolid,       \\
  \firstpiolakirchhoff\,\initialnormal & = \initialtractionsolid \qquad \text{~on } \boundaryneumansolid,
\end{align}
where~$\initialnormal$ denotes the outward facing unit normal on~$\boundarysolid$ in the reference
configuration.
The vectors~$\usdirichinitial$ and~$\initialtractionsolid$ denote the prescribed displacement and traction on~$\boundarydirichsolid$ and~$\boundaryneumansolid$, respectively, and~$\initialbodyforce$ denotes the prescribed body force per unit reference volume.
The resulting weak form of the solid~$\virtual\work^{\solid}$ can be stated as
\begin{equation}
  \virtual\work^{\solid}=\int_{\domainsolidinitial}
  \secpiola : \virtual \greenlagrangestrain \,\mathrm{d}\initialvolume
  -
  \int_{\domainsolidinitial}
  \initialbodyforce \cdot \virtualus\,\mathrm{d}\initialvolume
  -
  \int_{\boundaryneumansolid}
  \initialtractionsolid \cdot \virtualus\,\mathrm{d}\initialarea
\end{equation}
in terms of the virtual displacements~$\virtualus$.
Here, the virtual strain is defined as
\begin{equation}
  \virtual \greenlagrangestrain
  =
  \tfrac{1}{2}\left(
  \transpose{\defgrad}\,\nabla_{\xref}(\virtual\displacement)
  +
  \transpose{\nabla_{\xref}(\virtual\displacement)}\,\defgrad
  \right)\text{.}
\end{equation}
For further details on the formulation, the reader is referred to the literature
on nonlinear continuum mechanics~\cite{Antman2005fem,holzapfel_nonlinear_2002}.

\subsubsection{Material model for the arterial wall}
The arterial wall is modeled using the generalized Neo-Hookean power-law
material~\cite{raghavanBiomechanicalToolEvaluate2000,VandeGeest2006}, where the
strain-energy density function is additively split into an isochoric and a volumetric
contribution:
\begin{equation}
  \strainenergyfunctionnhp
  =
  \strainenergyiso
  +
  \strainenergyvol .
  \label{eq:neo_hooke_powerlaw}
\end{equation}
The isochoric part~$\strainenergyiso$ is defined as
\begin{equation}
  \strainenergyiso
  =
  \powerlawlinearparam
  \klr{\jacobian^{-2/3}\firstinvariant - 3}
  +
  \powerlawstiffeningparam
  \klr{\jacobian^{-2/3}\firstinvariant - 3}^2 \text{.}
  \label{eq:iso_powerlaw}
\end{equation}
The linear material parameter~$\powerlawlinearparam$ is related to Young's modulus by
$
  \powerlawlinearparam
  =
  \frac{\youngsmod}{6}$, while the stiffening parameter~$\powerlawstiffeningparam$ governs the
nonlinear stiffening at larger strains. The volumetric contribution~$\strainenergyvol$ is given by
\begin{equation}
  \strainenergyvol
  =
  \bulkmod \volumetricparam^{-2}
  \klr{
    \volumetricparam \ln \jacobian
    +
    \jacobian^{-\volumetricparam}
    -
    1
  },
  \qquad
  \volumetricparam=-2,
  \label{eq:vol_powerlaw}
\end{equation}
where the bulk modulus~$\bulkmod$ is computed as
\begin{equation}
  \bulkmod
  =
  \frac{\youngsmod}
  {3\klr{1-2\poissonratio}} .
\end{equation}
This material model has been used to characterize
the behavior of abdominal aortic aneurysms~\cite{Gasser2010,Maier2010}
and provides a compact effective material description that can reproduce the nonlinear stiffening.
In~\cite{demeerssemanExperimentalInvestigationMicrostructure2026}, diseased and
non-diseased human middle cerebral artery samples were investigated with respect to
their stress--strain response in a simple ring-extension test. Since a similar
nonlinear stiffening can be identified from these experimental data, the material model
is used here to characterize the vessel wall.
To this end, a setup similar to the ring-extension test based on an idealized circular
cross-section is used to fit the coefficients~$\youngsmod,\poissonratio,\powerlawstiffeningparam$
of the selected material law to the experimental reference data.
The parameter identification was performed using the~\SoftwarePackage{QUEENS}
framework~\cite{queens} with the multiphysics solver~\SoftwarePackage{4C}~\cite{4C}, and the
resulting coefficients for the non-diseased case \textit{nCVD-M1}
are~$\youngsmod=\qty{66.34}{\kilo\pascal}~$,~$\poissonratio=0.47~$ and~$\powerlawstiffeningparam=\qty{5376.84}{\mega\pascal}$.
%
The vessel geometry obtained from the images is not stress-free, since it is loaded by
the blood pressure on the luminal surface and by the surrounding brain tissue on the
outer surface. Therefore, prestressing must be considered. For this purpose, the
modified prestressing algorithm from~\cite{gebauerHomogenizedConstrainedMixture2023},
which is based
on~\cite{mousaviPatientspecificStressAnalyses2017,weisbeckerGeneralizedPrestressingAlgorithm2014},
is used.

\subsubsection{Kinematically prescribed catheter}
The motion and deformation of the~\gls{ac:MC} are fully prescribed throughout the
deployment process. Hence, no mechanical model of the~\gls{ac:MC} is required, but only
a geometric representation of its surfaces. Since the beam-to-surface contact
formulation introduced in~\cref{sec:contact-interactions} operates on a finite element
discretization of the contacting surface, the~\gls{ac:MC} is nevertheless discretized,
sufficiently fine to ensure a smooth contact interaction with the~\gls{ac:FD}.


\subsection{Model of the flow diverter}\label{sec:fd-model}
\subsubsection{Simo--Reissner beam theory}\label{sec:modeling_of_fd}
Following the approach in~\cite{frank2026mechanicalmodelingbraidedneurovascular}, which
is briefly revisited here, the~\gls{ac:FD} is modeled as an interwoven structure of
individual slender wires, where each wire is represented by a geometrically exact
Simo--Reissner
beam~\cite{reissnerOnedimensionalFinitestrainBeam1972,simoDynamicsSpaceRods1988}. This
particular beam theory allows finite displacements and rotations while accounting for
axial, shear, bending, and torsional deformation modes. The configuration of each beam
is described by its centerline~$\beamcenterline_i(\beamarclength)$ and an orthonormal
director triad~$\beamspinvector_i(\beamarclength)\in SO(3)$ attached to the
cross-section. The objective material deformation measures are defined as
\begin{align}
  \beammatdefmeas     & = \transpose{\beamspinvector} \beamcenterlinesds - \beammatbasevector, \\
  \beammatcurvevector & = \transpose{\beamspinvector} \beamspinvector',
\end{align}
where~$(\cdot)'$ denotes differentiation with respect to the reference arc
length~$\beamarclength\in\beamdomain=[0,\beamlenght]$, with the one-dimensional beam
domain~$\beamdomain$ and the reference beam length~$\beamlenght$. The vector~$\beammatdefmeas$ contains axial and
shear strains, while~$\beammatcurvevector$ contains torsional and bending
strains. 
The material force and moment resultants are obtained from the strong form
of the equilibrium
\begin{align}
  \beaminternalforce' + \externalbeamforce                                                & = \vct{0}, \\
  \beaminternalmoment' + \beamcenterline' \times \beaminternalforce + \externalbeammoment & = \vct{0}.
\end{align}
Here, the internal forces and moments
$\beaminternalforce$ and~$\beaminternalmoment$ are described in the current configuration
and the external forces and moments are denoted by~$\externalbeamforce$ and~$\externalbeammoment$, respectively.
Following~\cite{frank2026mechanicalmodelingbraidedneurovascular}, where this modeling
choice is discussed in detail, a linear elastic constitutive law is assumed for the
individual wires, which reads
\begin{align}
  \beaminternalforcematerial   = \beamconsitF \beammatdefmeas \qquad \text{and} \qquad
  \beaminternalmomentmaterial  = \beamconsitM\beammatcurvevector,
\end{align}
with the diagonal material stiffness matrices
\begin{align}
  \beamconsitF
   & =
  \mathrm{diag}\!\left(
  \beamyoungsmod \areaof{\beam},
  \beamshearsmod \areaof{\beam}_2,
  \beamshearsmod \areaof{\beam}_3
  \right),
  \\
  \beamconsitM
   & =
  \mathrm{diag}\!\left(
  \beamshearsmod \poloarmoment_T,
  \beamyoungsmod \poloarmoment_2,
  \beamyoungsmod \poloarmoment_3
  \right).
\end{align}
Here,~$\beamyoungsmod$ and~$\beamshearsmod$ denote the Young's and shear
moduli, respectively,~$\areaof{\beam}$ is the cross-sectional area,~$\areaof{\beam}_2$ and~$\areaof{\beam}_3$ are the effective shear areas, and~$\poloarmoment_T$,~$\poloarmoment_2$, and~$\poloarmoment_3$ are the torsional
and principal second moments of area. The corresponding internal virtual work
is given by
\begin{equation}
  \virtualworkbeamint
  =
  \int_{\beamdomain}
  \left(
  \beaminternalforcematerial\cdot\virtual\beammatdefmeas
  +
  \beaminternalmomentmaterial\cdot\virtual\beammatcurvevector
  \right)
  \,\mathrm{d}\beamarclength
\end{equation}
in terms of the virtual deformation measures~$\virtual\beammatdefmeas$
and~$\virtual\beammatcurvevector$, which follow from the virtual centerline
displacements and the virtual rotations of the cross-sections.
A complete derivation of the respective weak equations, treatment of external contributions and discretizations
can be found in~\cite{meierGeometricallyExactFinite2019a,crisfieldObjectivityStrainMeasures1999,frank2026mechanicalmodelingbraidedneurovascular}.
\subsubsection{Parametric geometry of the braided flow diverter}
\begin{figure}
  \centering
  \begin{minipage}[b]{\textwidth}
    \centering
    \includegraphics[width=0.75\linewidth]{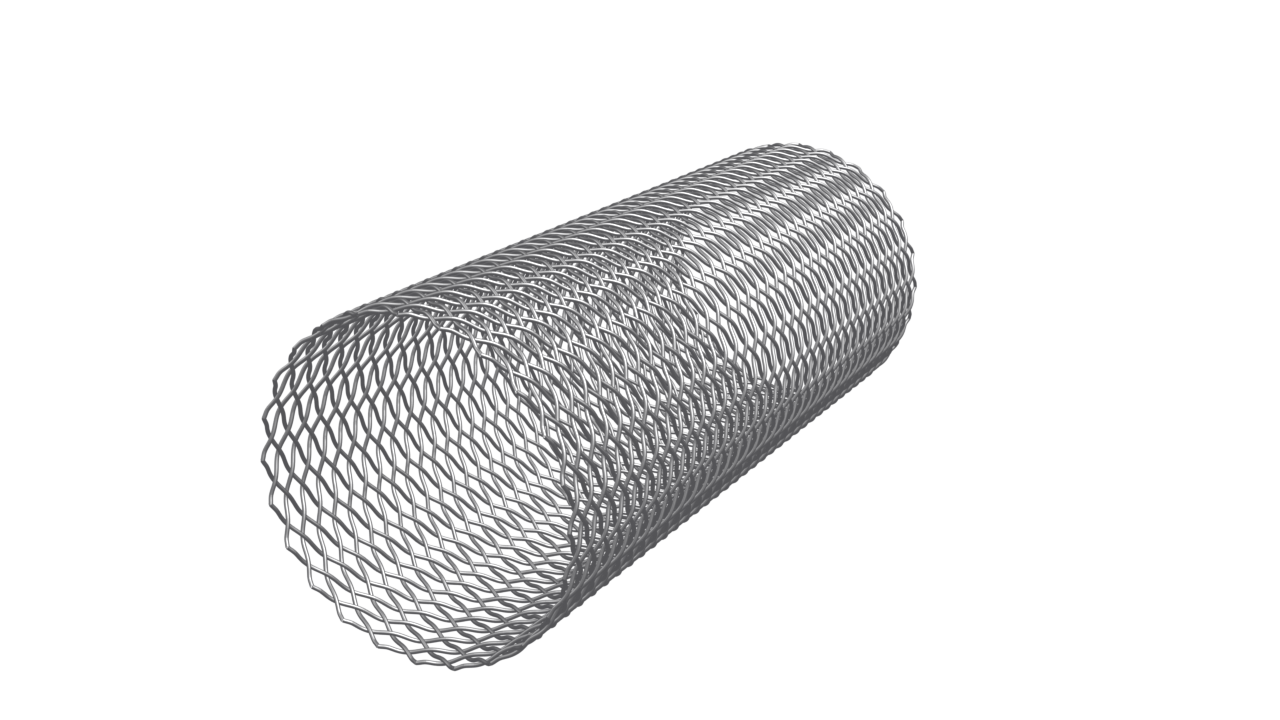}
  \end{minipage}
  \caption{Visualization of an~\gls{ac:FD} based on the parametric
    description presented in~\cref{eq:parametric-radius,eq:parametric-position,eq:parametric-theta,eq:parametric-length}. }
  \label{fig:fd-model}
\end{figure}

The initial geometry of the~\gls{ac:FD} is prescribed by a smooth parametric
description of the individual interwoven wires as outlined
in~\cite{frank2026mechanicalmodelingbraidedneurovascular}. For a wire
index~$\fdwireindex=0,\dots,\nwire-1$ and braiding
direction~$\fdbradingdirection\in\{-1,+1\}$, the reference centerline is defined as
\begin{equation}
  \fdxparametricsingle
  =
  \begin{bmatrix}
    \parametert\,\fdtotalhelixlength
    \cos\!\left(\fdpitchgangle\right)
    \\
    \radius_h(\parametert,\fdbradingdirection)
    \cos\!\left(\fdphaseanglefct\right)
    \\
    \radius_h(\parametert,\fdbradingdirection)
    \sin\!\left(\fdphaseanglefct\right)
  \end{bmatrix}\quad \text{~with~} \quad
  \parametert\in[0,1]. \label{eq:parametric-position}
\end{equation}
The circumferential phase angle
is given by
\begin{equation}
  \fdphaseanglefct
  =
  \fdbradingdirection
  \left(
  \frac{2\pi \fdwireindex}{\nwire}
  -
  \frac{\parametert \fdtotalhelixlength}{\rfd}
  \sin\!\left(\fdpitchgangle\right)
  \right),\label{eq:parametric-theta}
\end{equation}
where~$\fdtotalhelixlength=\lfd/\cos(\fdpitchgangle)$ denotes the wire length
associated with the pitch angle~$\fdpitchgangle$. The interwoven character of
the braid is introduced by a direction-dependent radial modulation
\begin{equation}
  \radius_h(\parametert,\fdbradingdirection)
  =
  \rfd
  +
  \fdbradingdirection\,\fdinterwoovenamplitude
  \sin\!\left(
  \frac{2\pi}{\fdwavelength}
  \parametert\fdtotalhelixlength
  +
  \frac{\pi}{4}
  \right), \label{eq:parametric-radius}
\end{equation}
where~$\fdinterwoovenamplitude$ controls the radial offset between crossing
wires. The wavelength of the interweaving pattern is
\begin{equation}
  \fdwavelength
  =
  \frac{
    2\pi\,\rfd\,\fdinterwoovenfamiliy
  }{
    \cos\!\left(\fdpitchgangle\right)
    \tan\!\left(\fdpitchgangle\right)\nwire
  } . \label{eq:parametric-length}
\end{equation}
The parameter~$\fdinterwoovenfamiliy$ determines whether the over-under pattern
is applied at every crossing or only at every~$\fdinterwoovenfamiliy$-th crossing.
The resulting parametric curves are
discretized using the open-source beam finite element pre-processor {\beamme}~\cite{BeamMe}.
The resulting model of the~\gls{ac:FD} is shown in~\cref{fig:fd-model}.
\subsection{Coupling of endpoints}
At both ends of the~\gls{ac:FD}, coinciding wire nodes are connected by a penalty-based
positional coupling~\cite{Steinbrecher2026}. This is a modeling simplification, since
the wire ends of real devices are not connected and individual wires may fray at the
device ends. However, resolving free wire ends would introduce additional numerical
difficulties, whereas the coupling prevents fraying and results in a numerically robust
approach. To this end, all endpoints are added to the coupling set~$\couplingset$ and
for all node pairs~$(i,j)\in\couplingset$, the relative distance is obtained by
\begin{equation}
  \couplingdistance
  =
  \beamcenterline_i-\beamcenterline_j \text{,}
\end{equation}
where~$\beamcenterline_i$ and~$\beamcenterline_j$ denote the centerline positions of the two
end nodes, which belong to different wires.
A penalty potential with the penalty parameter~$\pointcouplingparam$ enforces identical
positions for all node pairs in the coupling set
\begin{equation}
  \couplingpotential
  =
  \sum_{(i,j)\in\couplingset}
  \frac{1}{2}\,
  \pointcouplingparam\,
  \norm{\couplingdistance}^{2} \text{.}
\end{equation}

\subsection{Contact interactions}\label{sec:contact-interactions}

\subsubsection{All-angle beam-to-beam contact}
Contact between individual wires of the~\gls{ac:FD} is modeled using a
frictionless~\gls{ac:abc} formulation~\cite{meierUnifiedApproachBeamtobeam2017}. The
point-contact contribution and its application to the underlying mechanical~\gls{ac:FD}
model are described in detail
in~\cite{frank2026mechanicalmodelingbraidedneurovascular}. The formulation used there
was restricted to point contact because the considered wire-crossing angles remained
sufficiently large. During deployment, however, individual wires can become nearly
parallel, so that the bilateral closest-point projection may become non-unique. The
full~\gls{ac:abc} formulation is therefore used in this work. For two beam
centerlines~$\beamcenterline_1(\beamarclengthone)$
and~$\beamcenterline_2(\beamarclengthtwo)$ with cross-section
radii~$\beamcrossectionradius_1$ and~$\beamcrossectionradius_2$, the point-contact
gap~$\gapbtbpoint$ and line-contact gap~$\gapbtbparallel(\beamarclengthone)$ are
defined as
\begin{align}
  \gapbtbpoint
   & =
  \min_{\beamarclengthone,\beamarclengthtwo}
  \norm{\beamcenterline_1(\beamarclengthone)-\beamcenterline_2(\beamarclengthtwo)}
  -\beamcrossectionradius_1-\beamcrossectionradius_2,
  \\
  \gapbtbparallel(\beamarclengthone)
   & =
  \min_{\beamarclengthtwo}
  \norm{\beamcenterline_1(\beamarclengthone)-\beamcenterline_2(\beamarclengthtwo)}
  -\beamcrossectionradius_1-\beamcrossectionradius_2 \text{.}
\end{align}
The first expression is evaluated at the bilateral closest-point pair~$(\beamarclength_{1c},\beamarclength_{2c})$.
The second defines a unilateral projection from every point~$\beamarclengthone$
of the target beam onto the source beam and thereby yields a distributed line-contact
contribution. A negative gap represents a violation of the
non-penetration condition and activates the respective contribution.
The active contact contribution is selected according to the local angle between the
beam tangents,
\begin{equation}
  \contactangle=\arccos(\contactanglecosine),
  \qquad
  \contactanglecosine=
  \frac{
    \abs{\beamtangentvector_1\cdot\beamtangentvector_2}
  }{
    \norm{\beamtangentvector_1}\,
    \norm{\beamtangentvector_2}
  } .
\end{equation}
Here,~$\contactanglecosine_c$ denotes the evaluation at the bilateral closest-point pair, whereas~$\contactanglecosine(\beamarclengthone)$ denotes the corresponding quantity along the unilateral line-contact
projection. The transition between the two contact regimes is controlled by~$\contactangleone<\contactangletwo$ through
\begin{equation}
  \abcweight(\contactanglecosine)
  =
  \begin{cases}
    1,
     & \contactangle < \contactangleone,
    \\[3pt]
    \dfrac{1}{2}
    \left[
      1-\cos\!\left(
      \pi\frac{\contactanglecosine-\contactanglecosine_2}{\contactanglecosine_1-\contactanglecosine_2}
      \right)
      \right],
     & \contactangleone\leq\contactangle\leq\contactangletwo,
    \\[7pt]
    0,
     & \contactangle > \contactangletwo,
  \end{cases}
  \quad
  \contactanglecosine_i=\cos(\contactanglei) \text{.}
\end{equation}
Thus,~$\abcweight=1$ selects pure line contact at small angles,~$\abcweight=0$ selects pure point
contact at large angles, and both contributions are combined smoothly and in a
variationally consistent manner within the transition interval. The resulting potential-based~\gls{ac:abc} formulation is
\begin{equation}
  \begin{split}
    \abcpotential
    ={} &
    \frac{1}{2}\,
    \btbpointpenalty(\loadstepparameter)
    \left[1-\abcweight^2(\contactanglecosine_c)\right]
    \macaulaybrack{\gapbtbpoint}^2
    \\
        & +
    \frac{1}{2}\,
    \btblinepenalty(\loadstepparameter)
    \int_{\beamdomain_1}
    \abcweight^2(\contactanglecosine(\beamarclengthone))
    \macaulaybrack{\gapbtbparallel(\beamarclengthone)}^2
    \,\mathrm{d}\beamarclengthone ,
  \end{split}
\end{equation}
where~$\btbpointpenalty(\loadstepparameter)$ and~$\btblinepenalty(\loadstepparameter)$ denote the point- and line-contact penalty
parameters, respectively, and~$\beamdomain_1$ denotes the beam domain of the first beam. Both parameters may be prescribed as functions of the
load-step parameter~$\loadstepparameter$, allowing the contact regularization to be
adjusted during deployment. Here,~$\loadstepparameter$ serves as a pseudo-time of the
incrementally solved quasi-static problem. The variation of
the contact potential then provides the beam-to-beam contact contribution to the
coupled weak form
\begin{equation}
  \virtualworkallanglebeamcontact
  =
  \virtual\abcpotential \text{.}
\end{equation}
Further details on the closest-point projections, contact search, and consistent
linearization are provided in~\cite{meierUnifiedApproachBeamtobeam2017}.

\subsubsection{Beam-to-surface contact}
The interaction of the~\gls{ac:FD} with a surrounding structure, such as an~\gls{ac:MC}
or idealized vessel wall, is described by a frictionless beam-to-surface contact
formulation~\cite{Steinbrecher2025,ivodissertion}. For each beam centerline point
$\beamcenterline(\beamarclength)$, the closest
distance~$\distbtsunilateral(\beamarclength)$ on the solid
surface~$\xcurr^{\solid}(\solidsurfxi^{\solid},\solidsurfeta^{\solid})$ is obtained
from
\begin{equation}
  \distbtsunilateral(\beamarclength)
  =
  \min_{\solidsurfxi^{\solid},\solidsurfeta^{\solid}}
  \norm{
    \beamcenterline(\beamarclength)
    -
    \xcurr^{\solid}(\solidsurfxi^{\solid},\solidsurfeta^{\solid})
  } .
\end{equation}
The beam-to-surface gap~$\gap^{\beamtosolid}(\beamarclength)$ is defined as
\begin{equation}
  \gap^{\beamtosolid}(\beamarclength)
  =
  \distbtsunilateral(\beamarclength)
  -
  \rfdwire ,
\end{equation}
and the associated penalty potential~$\btspotential$ is defined as
\begin{equation}
  \btspotential
  =
  \frac{1}{2}
  \int_{\beamdomain}
  \btspenalty\,
  \macaulaybrack{\gap^{\beamtosolid}(\beamarclength)}^2
  \,\mathrm{d}\beamarclength \text{.}
\end{equation}
This contact formulation allows sliding and separation between the device and
the surrounding structure and therefore provides a more realistic deployment
model than prescribed, purely kinematic constraints.
\subsection{Virtual work of the coupled problem}
Combining the beam mechanics, beam-to-beam contact, beam-to-surface contact, external
loads, and endpoint coupling, the total virtual work of the coupled system is given by
\begin{equation}
  \virtualworktot
  =
  \virtualworkbeamint
  +
  \virtualworkallanglebeamcontact
  +
  \virtual\work^{\solid}
  +
  \virtualworkbtscontact
  +
  \virtualworkcoupling
  -
  \virtualworkbeamext
  =
  0 \text{.} \label{eq:tot-virtual}
\end{equation}
The formulation from~\cref{eq:tot-virtual} is implemented and solved with \SoftwarePackage{4C}~\cite{4C},
which was used to conduct the simulations in~\cref{sec:results}.
\section{Virtual deployment strategy}\label{sec:deployment-strategy}
This section translates the clinical intervention into a virtual deployment procedure.
After outlining the clinical stages, a Cosserat-curve-based placement mapping is
introduced, its three stages are detailed, and the requirements on the deployment path
are discussed.

\subsection{From clinical intervention to virtual deployment}\label{sec:virtual-deployment}
\begin{figure*}[htbp]
  \centering
  \begin{subfigure}[t]{0.32\textwidth}
    \centering
    \includegraphics[width=\linewidth]{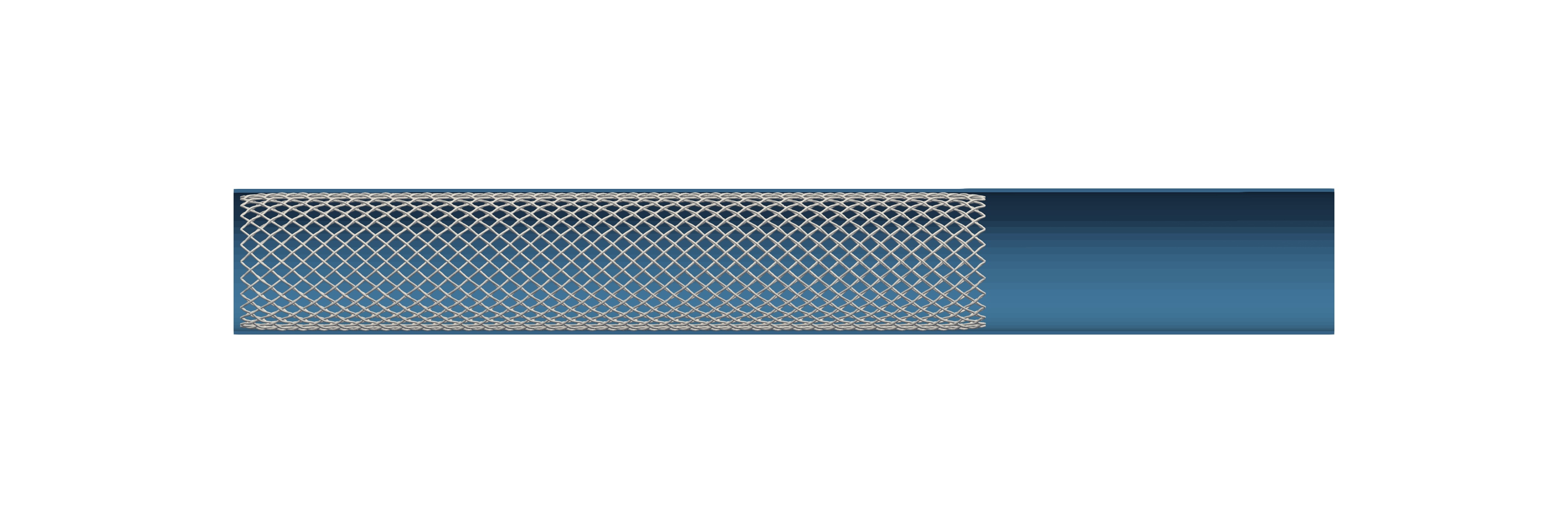}
    \caption{Compressed \gls{ac:FD} in an \gls{ac:MC} - State~$\stateone$}
    \label{fig:clinical-intervention-compression}
  \end{subfigure}
  \hfill
  \begin{subfigure}[t]{0.32\textwidth}
    \centering
    \includegraphics[width=\linewidth]{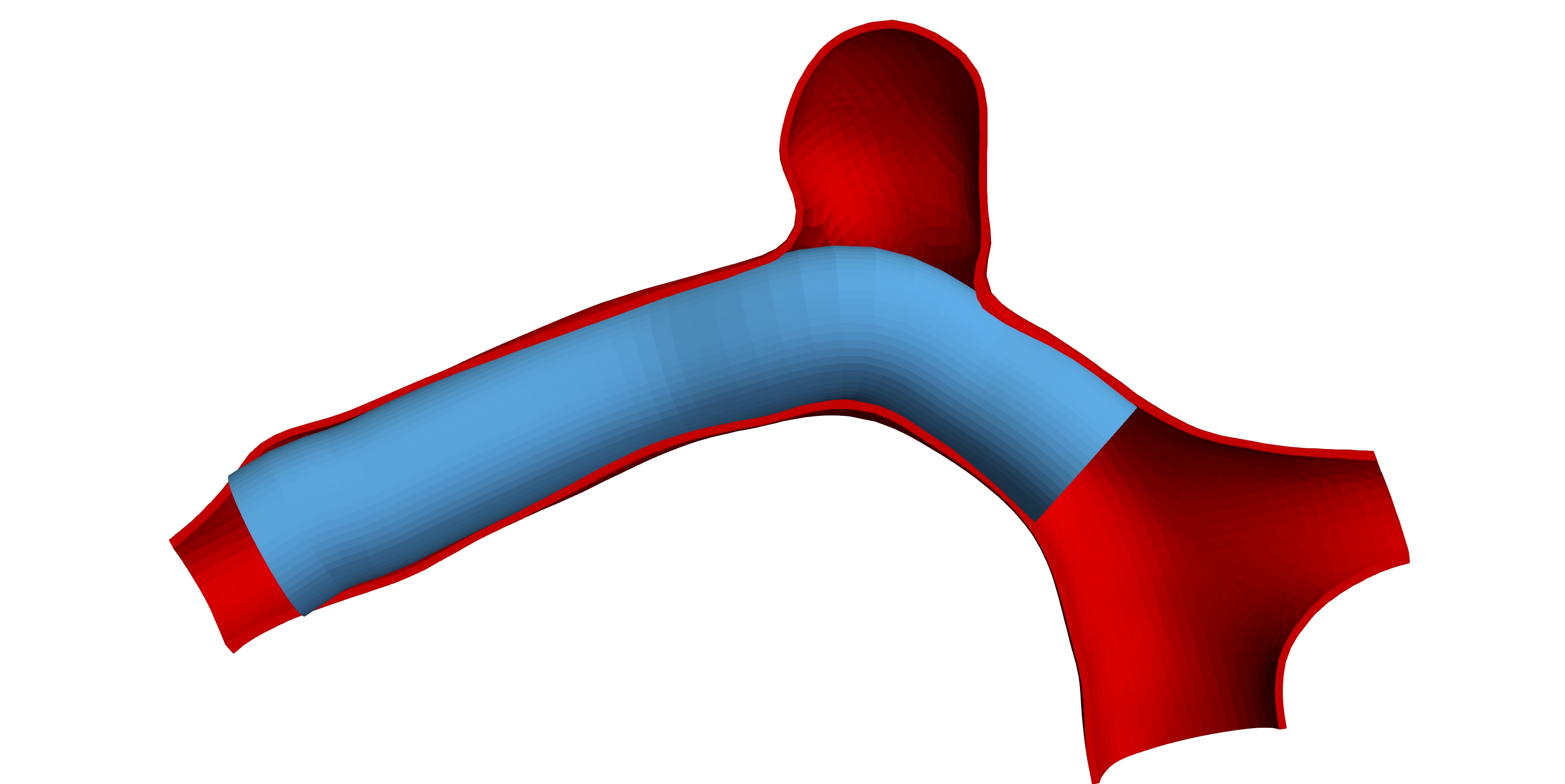}
    \caption{\gls{ac:MC} delivered to the \gls{ac:CA} - State~$\statetwo$}
    \label{fig:clinical-intervention-delivery}
  \end{subfigure}
  \hfill
  \begin{subfigure}[t]{0.32\textwidth}
    \centering
    \includegraphics[width=\linewidth]{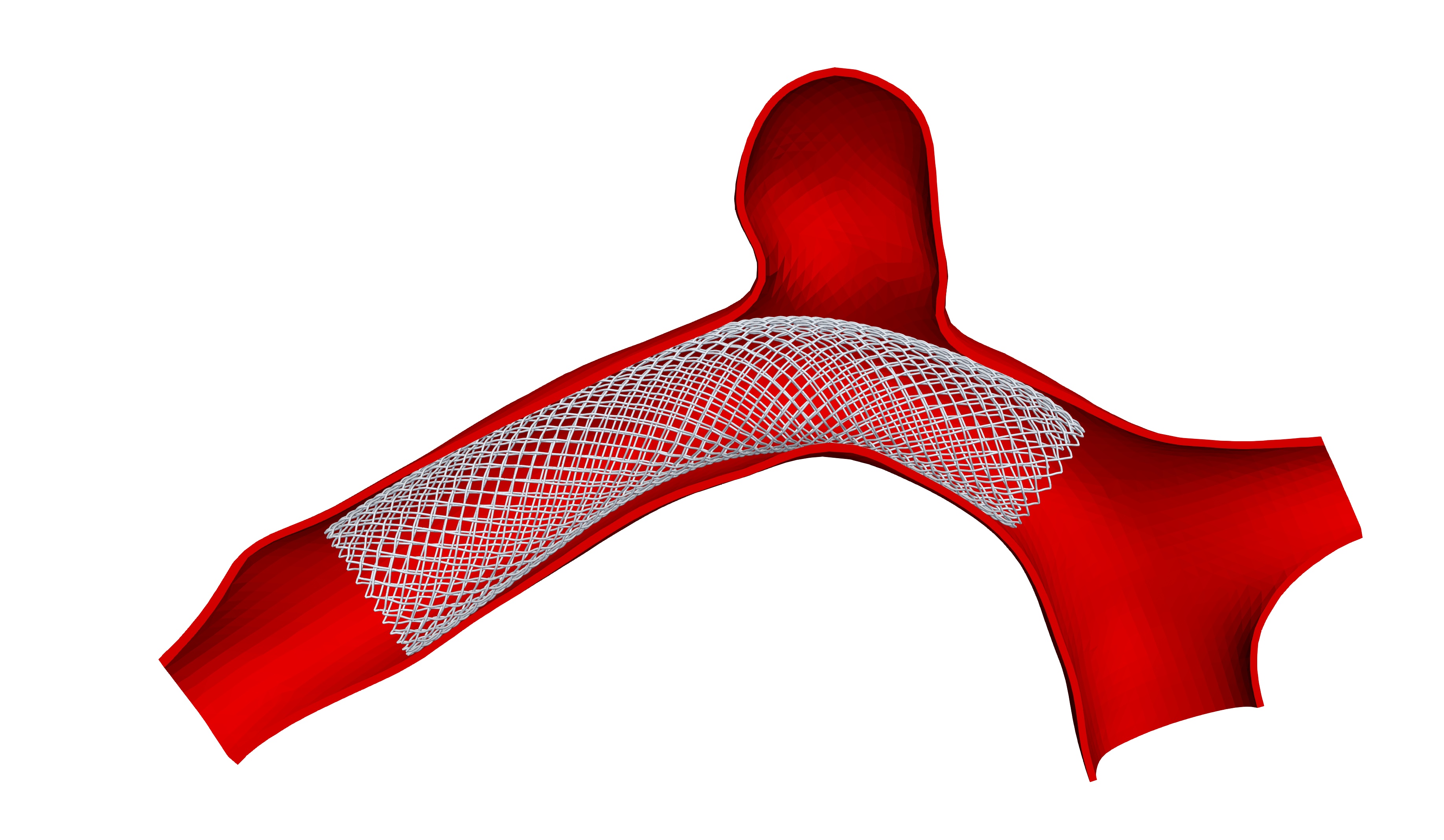}
    \caption{Deployed \gls{ac:FD} in the \gls{ac:CA} - State~$\statethree$}
    \label{fig:clinical-intervention-deployment}
  \end{subfigure}
  \caption{Final states of the three stages of the clinical intervention.
    \Cref{fig:clinical-intervention-compression} shows the~\gls{ac:FD} after it has been
    compressed into the~\gls{ac:MC} and is ready for delivery.
    In~\cref{fig:clinical-intervention-delivery}, the~\gls{ac:MC} containing the
    compressed~\gls{ac:FD} has been advanced to the~\gls{ac:CA}, shortly before deployment.
    \Cref{fig:clinical-intervention-deployment} shows the~\gls{ac:FD} deployed in
    the~\gls{ac:CA} after the~\gls{ac:MC} has been retracted.}
  \label{fig:clinical-intervention-stages}
\end{figure*}

The endovascular intervention can be conceptually divided into three main stages:
compression of the~\gls{ac:FD} into the~\gls{ac:MC}, delivery of the~\gls{ac:MC}
containing the~\gls{ac:FD} into the parent artery, and deployment of the~\gls{ac:FD}.
The final state of each stage is shown in~\cref{fig:clinical-intervention-stages}.

In the first stage, the~\gls{ac:FD} is radially compressed into a thin delivery tube,
the~\gls{ac:MC}, which enables the device to be transported through the vascular system
to the parent artery of the~\gls{ac:CA}. Since the nominal diameter of the
selected~\gls{ac:FD} is commonly larger than the local vessel
diameter~\cite{mutEffectsFlowDivertingDevice2012}, the device undergoes pronounced
radial compression before being placed inside the~\gls{ac:MC}. Owing to the braided
structure of the device, this radial compression is accompanied by axial elongation,
which is one of the main reasons why the final deployed length is difficult to
predict~\cite{fernandezComputationChangeLength2015,zavodszkyNovelVirtualFlow2020}.

In the second stage, the compressed~\gls{ac:FD} is delivered through the~\gls{ac:MC} to
the target~\gls{ac:CA}. Clinically, vascular access is commonly obtained via a
transfemoral route through the femoral--iliac--aortic system or, alternatively, via a
transradial approach~\cite{Li2020}. The target treatment region can be subdivided into
a distal landing zone, the~\gls{ac:CA} neck region, and a proximal landing
zone~\cite{Fiehler2024}. While the neck region contains the diseased vessel segment,
the proximal and distal landing zones should preferably be located in sufficiently
long, appropriately sized, and comparatively straight parent-vessel segments to promote
complete device opening, wall apposition, and stable
anchoring~\cite{shapiroVariablePorosityPipeline2014}. A central challenge during
treatment planning is the identification of suitable landing zones~\cite{Rai2023}. In
particular, the device ends should preferably not be located in regions of high vessel
curvature, since this may promote incomplete wall apposition and result in braid
deformation or fishmouthing~\cite{OrtegaGutierrez2023}. The~\gls{ac:FD} should be as
short as possible to minimize unnecessary coverage of healthy vessel segments and side
branches, while still being long enough to ensure complete coverage towards the ostium
of the~\gls{ac:CA} and stable positioning. The final proximal and distal device
positions depend on the selected device diameter and length, the local vessel geometry,
device foreshortening, and the applied deployment maneuvers. Therefore, the final
deployed configuration is difficult to predict \apriori{} without mathematical or
mechanical models~\cite{patankar_how_2022,ngo_virtual_2023,
bouillot_virtual_versus_real_2016}.

In the third stage, the~\gls{ac:FD} is released from the~\gls{ac:MC} into the parent
artery. Once the~\gls{ac:MC} is positioned in the desired distal region, the device is
gradually pushed out of the catheter. Due to its self-expanding behavior,
the~\gls{ac:FD} expands radially, shortens axially, and establishes contact with the
vessel wall. During this process, the medical operator actively controls the relative
motion between the~\gls{ac:MC} and the device. Pushing, pulling, partial resheathing,
or combined axial motion of the~\gls{ac:MC} and~\gls{ac:FD} can alter the local braid
compaction, wall apposition, and final landing positions. These procedural maneuvers
are clinically relevant, but difficult to prescribe in advance since they depend on the
patient-specific anatomy, the behavior of the access system, and the operator-dependent
deployment strategy~\cite{maHighFidelityVirtual2013,zavodszkyNovelVirtualFlow2020,
bouillot_virtual_versus_real_2016}. Consequently, the clinical deployment process
involves several coupled geometrical and mechanical effects, including device crimping,
axial elongation, foreshortening, wall apposition, and operator-dependent deployment
maneuvers.

\subsection{Placement mapping based on a Cosserat curve}
\begin{figure*}
  \centering
  \begin{minipage}[b]{\textwidth}
    \centering
    \includegraphics[width=\linewidth]{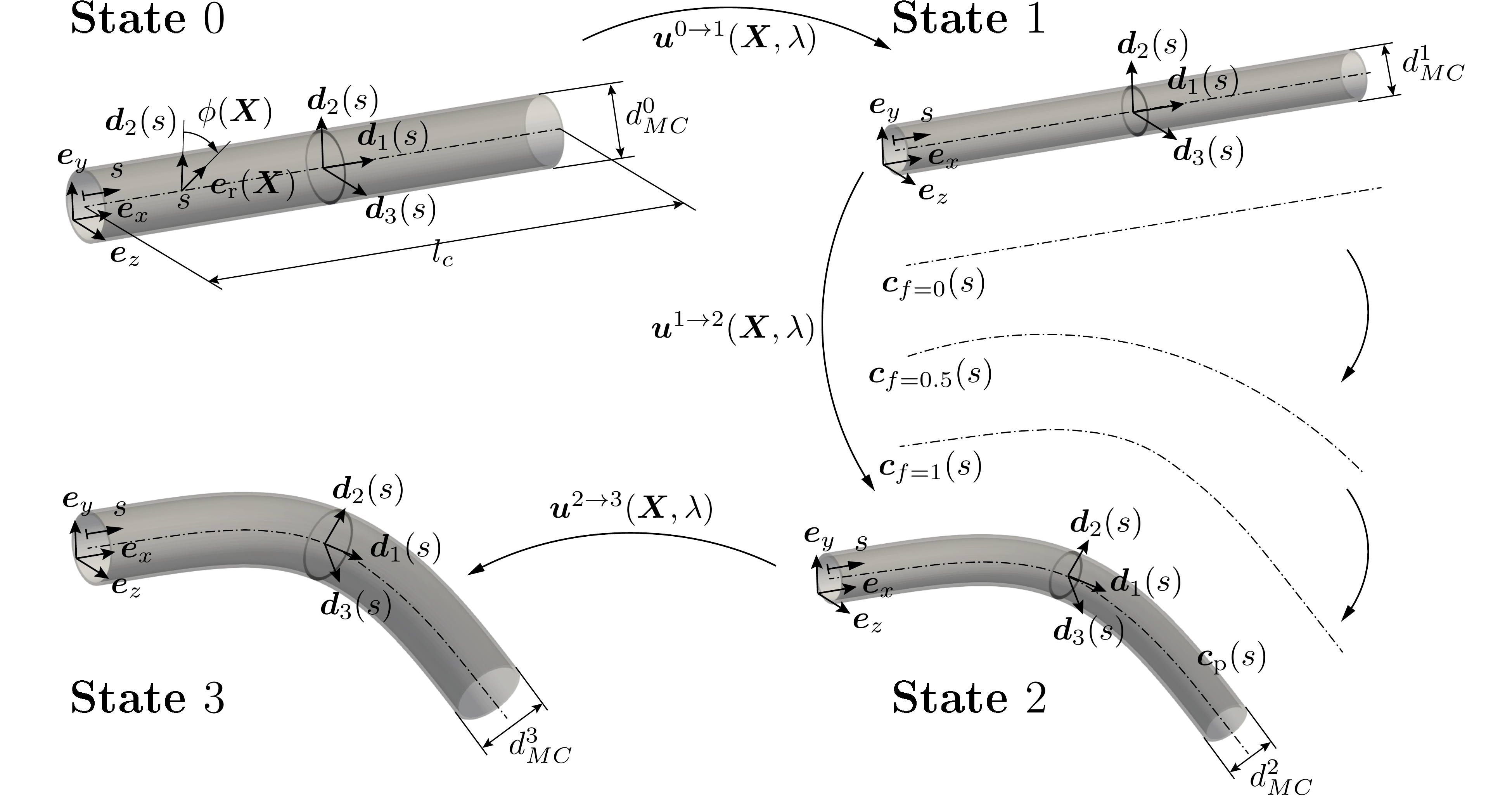}
  \end{minipage}
  \caption{Configurations of the~\gls{ac:MC} in the four states of the virtual
    deployment procedure: the straight reference state~$\statezero$, the straight
    compressed state~$\stateone$, the compressed~\gls{ac:MC} bent onto the deployment
    path~$\deploymentpath\klr{\cosserats}$ in state~$\statetwo$, and the expanded~\gls{ac:MC}
    along the deployment path in state~$\statethree$.}
  \label{fig:overview-deployment}
\end{figure*}

The virtual deployment process abstracts the three clinical stages by means of the
load-step parameter~$\loadstepparameter\in[0,3]$. Starting from the straight reference
state~$\statezero$, the~\gls{ac:MC} is compressed for~$0\le\loadstepparameter\le1$,
placed inside the parent artery by bending it onto the deployment
path~$\deploymentpath(\cosserats)$ for~$1<\loadstepparameter\le2$, and expanded to
release the~\gls{ac:FD} for~$2<\loadstepparameter\le3$. To fully prescribe this
process, a load-step-dependent placement mapping of the~\gls{ac:MC} is required, which
connects the four states as shown in~\cref{fig:overview-deployment}. The deployment
path is obtained from the centerline of the parent artery, as introduced
in~\cref{sec:preprocessing}, and has to satisfy geometric requirements that are
elaborated in~\cref{sec:optimized-centerline}. Based on it, the mapping has to describe
the centerline position, the cross-sectional orientation, and the diameter of the
cross-section with respect to an initial straight configuration. To this end, a
Cosserat curve is introduced as the pair of a positional
field~$\cosseratcenterline(\cosserats)\in\mathbb{R}^3$ and an orientational
field~$\cosseratrotation(\cosserats) = \left[ \vct{d}_1(\cosserats) \quad
\vct{d}_2(\cosserats) \quad \vct{d}_3(\cosserats) \right] \in SO(3)$, parameterized by
the arc length~$\cosserats\in[0,\cosseratlength]$. The curvature
vector~$\cosserattwist(\cosserats)$ of the Cosserat curve is defined by
\begin{equation}
  \left[\cosserattwist(\cosserats)\right]_{\times}
  =
  \transpose{\cosseratrotation(\cosserats)}\,\cosseratrotation'(\cosserats)
  \text{,}
\end{equation}
where~$[\cdot]_{\times}$ denotes the associated skew-symmetric
tensor~\cite{meierGeometricallyExactFinite2019a}. The kinematics of the Cosserat curve
resemble a shear-free Kirchhoff--Love beam~\cite{meierGeometricallyExactFinite2019a},
utilizing that the first director coincides with the unit tangent of the centerline
\begin{equation}
  \cosseratcenterline'(\cosserats)
  =
  \cosseratrotation(\cosserats)\unitvecx
  =
  \vct{d}_1(\cosserats)
  \text{.}
\end{equation}
In state~$\statetwo$, the centerline of the Cosserat curve coincides with the deployment
path,~$\cosseratcenterline_{\statetwo}(\cosserats)=\deploymentpath(\cosserats)$.
What remains to be defined is the
rotation of the cross-sections about this tangent. The
rotation~$\cosseratrotation_{\statetwo}(\cosserats)$ is constructed
in~\SoftwarePackage{BeamMe}~\cite{BeamMe} as a rotation-minimizing
frame~\cite{Bishop1975,frankNumericalSimulationEndovascular2024} along the deployment
path. Consequently, the cross-sections do
not twist about the tangent, such
that~$\cosserattwist_{\statetwo}(\cosserats)\cdot\unitvecx=0$. As a result, the Cosserat
curve~$\left(\cosseratcenterline_{\statetwo}(\cosserats),\cosseratrotation_{\statetwo}(\cosserats)\right)$
in state~$\statetwo$ is fully prescribed.

During the second stage~$1<\loadstepparameter\le2$, the straight compressed
state~$\stateone$ is bent onto the deployment path. The intermediate states are
described by Cosserat
curves~$\left(\cosseratcenterline_{\cosseratinterpfactwo(\loadstepparameter)}(\cosserats),
\cosseratrotation_{\cosseratinterpfactwo(\loadstepparameter)}(\cosserats)\right)$,
which are parameterized with respect to the local
parameter~$\cosseratinterpfactwo(\loadstepparameter)=\loadstepparameter-1\in[0,1]$. The
centerline and rotation fields are obtained in~\SoftwarePackage{BeamMe} by solving the
initial value problem~\cite{TrevenSaje2015,Boyle2017}
\begin{equation}
  \cosseratcenterline_{\cosseratinterpfactwo}'(\cosserats)
  =
  \cosseratrotation_{\cosseratinterpfactwo}(\cosserats)\unitvecx\text{,}
  \qquad
  \cosseratrotation_{\cosseratinterpfactwo}'(\cosserats)
  =
  \cosseratrotation_{\cosseratinterpfactwo}(\cosserats)
  \left[
    \cosseratinterpfactwo\,\cosserattwist_{\statetwo}(\cosserats)
    \right]_{\times}\text{.}
\end{equation}
This can be interpreted as integrating the scaled curvature along
the deployment path.
The limits of
this family recover states~$\stateone$ and~$\statetwo$,~$
  \left(\cosseratcenterline_{\cosseratinterpfactwo=0},\cosseratrotation_{\cosseratinterpfactwo=0}\right)
  =
  \left(\cosseratcenterline_{\stateone},\cosseratrotation_{\stateone}\right)
$~and~$
  \left(\cosseratcenterline_{\cosseratinterpfactwo=1},\cosseratrotation_{\cosseratinterpfactwo=1}\right)
  =
  \left(\cosseratcenterline_{\statetwo},\cosseratrotation_{\statetwo}\right)
$. Hence, the~\gls{ac:MC} is bent onto the deployment path by gradually increasing its
curvature rather than by a linear interpolation of the centerline and rotation fields
between both states. Such an interpolation would introduce undesirable axial and shear
strains along the Cosserat curve, whereas every intermediate configuration obtained
here remains a kinematically admissible Cosserat curve.

The position of an arbitrary material point of the~\gls{ac:MC} is now governed by the
load-step-dependent centerline, rotation and diameter fields introduced above, combined
into the placement mapping
\begin{equation}
  \positionx
  (\xref,\loadstepparameter)
  =
  \cosseratcenterline(\cosserats,\loadstepparameter)
  +
  \frac{\diam_{\mcat}(\cosserats,\loadstepparameter)}{2}
  \cosseratrotation(\cosserats,\loadstepparameter)
  \cosseratdirectionofcircularsection(\xref)
  \label{eq:deployment-general-placement} \text{.}
\end{equation}
Here, the arc-length coordinate~$\cosserats=\xref\cdot\unitvecx$ identifies the
cross-section to which a material point belongs, while the unit vector
\begin{equation}
  \cosseratdirectionofcircularsection(\xref)
  =
  \transpose{\left[0,\,\cos\klr{\crosssectionangle(\xref)},\,\sin\klr{\crosssectionangle(\xref)}\right]}
\end{equation}
describes its position on the circumference of this cross-section.
The circumferential angle~$\crosssectionangle(\xref)$ is measured within the
cross-sectional plane from the director~$\vct{d}_2$ towards~$\vct{d}_3$ and is computed
once from the transverse reference coordinates of the straight initial configuration as
$\crosssectionangle(\xref)=\operatorname{atan2}(\xrefZ,\xrefY)$.
Since the components of~$\cosseratdirectionofcircularsection$ refer to the local
frame,~$\cosseratdirectionofcircularsection$ itself is independent of the load step
and the arc length, while its spatial orientation
$\cosseratrotation(\cosserats,\loadstepparameter)\,\cosseratdirectionofcircularsection(\xref)$
co-rotates with the cross-section.
The scalar field~$\diam_{\mcat}(\cosserats,\loadstepparameter)$
prescribes the local \gls{ac:MC} diameter as a function of load step and arc length.
It is defined piecewise with respect to the three stages as
outlined in~\cref{tab:deployment-functions}.
The specific behavior during each stage is discussed
in~\cref{sec:deployment-compression,sec:deployment-placement,sec:deployment-expansion}.
\begin{table*}[htbp]
  \centering
  \renewcommand{\arraystretch}{2.0}
  \setlength{\tabcolsep}{5pt}
  \begin{adjustbox}{max width=\textwidth}
    \begin{tabular}{c c c c}
      \hline
      Load-step interval
       & ~$\cosseratcenterline(\cosserats,\loadstepparameter)$
       & ~$\cosseratrotation(\cosserats,\loadstepparameter)$
       & ~$\diam_{\mcat}(\cosserats,\loadstepparameter)$
      \\
      \hline
      ~$0 \leq \loadstepparameter \leq 1$
       & ~$\cosserats\unitvecx$
       & ~$\identitymatrix$
       & ~$\displaystyle
        \dmcatzero
        +
        \vartheta_{\statezero\rightarrow\stateone}
        (\cosserats,\loadstepparameter)
        \left(\dmcatone-\dmcatzero\right)$

      \\
      ~$1 < \loadstepparameter \leq 2$
       & ~$\cosseratcenterline_{\cosseratinterpfactwo(\loadstepparameter)}(\cosserats)$
       & ~$\cosseratrotation_{\cosseratinterpfactwo(\loadstepparameter)}(\cosserats)$
       & ~$\dmcatone$

      \\
      ~$2 < \loadstepparameter \leq 3$
       & ~$\cosseratcenterline_{\statetwo}(\cosserats)$
       & ~$\cosseratrotation_{\statetwo}(\cosserats)$
       & ~$\displaystyle
        \dmcatone
        +
        \vartheta_{\statetwo\rightarrow\statethree}
        (\cosserats,\loadstepparameter)
        \left(\dmcatthree-\dmcatone\right)$

      \\
      \hline
    \end{tabular}
  \end{adjustbox}
  \caption{Resulting load-step-dependent definitions for the three stages
    of the centerline~$\cosseratcenterline(\cosserats,\loadstepparameter)$,
    the cross-sectional rotation~$\cosseratrotation(\cosserats,\loadstepparameter)$
    and diameter of the~\gls{ac:MC}~$\diam_{\mcat}(\cosserats,\loadstepparameter)$.}
  \label{tab:deployment-functions}
\end{table*}

For the sake of completeness, the total displacement
$\displacement(\xref,\loadstepparameter)$ relative to the initial configuration is
given by
\begin{equation}
  \displacement(\xref,\loadstepparameter)
  =
  \positionx(\xref,\loadstepparameter)
  -\xref \text{.}
\end{equation}
During the transition from state~$i$ to state~$j$, with~$0\le i<j\le3$, the incremental
displacement~$\disfct{i}{j}(\xref,\loadstepparameter)$
relative to state~$i$ is obtained from
\begin{equation}
  \disfct{i}{j}(\xref,\loadstepparameter)
  =
  \positionx(\xref,\loadstepparameter)
  -\positionx(\xref,i),
  \quad\text{~with~} \loadstepparameter\in[i,j] \text{,}
\end{equation}
since state~$i$ is reached at~$\loadstepparameter=i$ by construction.

\subsection{Stage 1: Compression}\label{sec:deployment-compression}
The crimping or compression stage is defined by decreasing the~\gls{ac:MC} radius
according to the diameter evolution given in~\cref{tab:deployment-functions}.
Additionally, a spatially and load-step-dependent transition function
\begin{equation}
  \vartheta_{\statezero\rightarrow\stateone}
  (\cosserats,\loadstepparameter)
  =
  \frac{
    \loadstepparameter
  }{
    1+
    e^{
        -\logisticsteepness
        \left(
        \loadstepparameter
        -
        \loadstepshift
        \right)
        +
        \logisticaxialrate
        \cosserats
      }
  }
  \label{eq:load-step-funnelfunction}
\end{equation}
is employed. This sigmoid-type function is defined with respect to the arc-length
coordinate~$\cosserats$ of the centerline. Its transition between~$1$ and~$0$ is centered
at~$\cosserats=\logisticsteepness\left(\loadstepparameter-\loadstepshift\right)/\logisticaxialrate$
and travels along the~\gls{ac:MC} with increasing~$\loadstepparameter$, such that the radial
displacement is applied in a wave or funnel-based
fashion~\cite{frank2026mechanicalmodelingbraidedneurovascular}. This wave-like
compression avoids instabilities caused by the contact between the wires and the inner
surface of the~\gls{ac:MC}. Here, the parameter~$\logisticsteepness$ controls the
steepness of the transition with respect to the load step, whereas~$\logisticaxialrate$
determines its spatial extent along the Cosserat curve. Together, both parameters define
the speed~$\logisticsteepness/\logisticaxialrate$ of the traveling compression.
Note that the rotation tensor of the Cosserat curve~$\cosseratrotation(\cosserats,\loadstepparameter)$
is the identity tensor during the first stage. As a result,
the compression is a displacement purely in radial direction of the \gls{ac:MC}.
The remaining parameter~$\loadstepshift$ can be used to
shift the wave along the \gls{ac:MC} which may be necessary due to the respective
load-step interval or initial position.

\subsection{Stage 2: Placement in the parent artery} \label{sec:deployment-placement}
A complete representation of the delivery process, starting from the
compressed~\gls{ac:MC} outside the patient's body, would involve considerable geometric
and mechanical complexity and require detailed knowledge of the entire arterial access
path. Hence, the present approach restricts the deployment strategy to the segment of
the aneurysm centerline that primarily governs the interaction between the vessel
geometry and the~\gls{ac:FD} during deployment. The compressed state, which is based on
the initially straight configuration, is transformed by means of the Cosserat curve
~$\klr{\cosseratcenterline_{\cosseratinterpfactwo(\loadstepparameter)}(\cosserats),\cosseratrotation_{\cosseratinterpfactwo(\loadstepparameter)}(\cosserats)}$
onto the prescribed deployment path~$\deploymentpath \klr{\cosserats}$. During this
stage, the compressed diameter~$\diam_{\mcat}(\cosserats,\loadstepparameter)=\dmcatone$
is constant and chosen such that the compressed \gls{ac:MC} fits inside the arterial
lumen.
In contrast to purely geometrical approaches and models with simplified mechanics,
which place the device directly in the curved configuration, this intermediate step is
crucial for the mechanics-based placement simulations. It provides the initial state to
incorporate device--artery interaction through contact into the placement simulation
and, thus, is key to achieving a mechanically equilibrated device configuration at the
end of the virtual placement procedure.

\subsection{Stage 3: Expansion} \label{sec:deployment-expansion}
As outlined in~\cref{sec:virtual-deployment}, within the final stage of the clinical
deployment procedure, the~\gls{ac:FD} is released from the~\gls{ac:MC} through a
combined push--pull maneuver. A mechanically faithful representation of this process
would require the corresponding device and catheter kinematics, together with
frictional contact between the~\gls{ac:FD}, the~\gls{ac:MC}, and the arterial wall.
Since the patient-specific push--pull maneuver is \apriori{} unknown, the present
approach replaces the explicit release process with a uniform radial expansion of
the~\gls{ac:MC} along the prescribed centerline. This expansion is controlled by
\begin{equation}
  \vartheta_{\statetwo\rightarrow\statethree}
  (\cosserats,\loadstepparameter)
  =
  \loadstepparameter - 2
  \text{.}
\end{equation}
Throughout all stages, contact between the~\gls{ac:MC} and the arterial wall is
neglected, whereas contact between the~\gls{ac:FD} and the arterial wall is activated
only in this stage. This combination allows the~\gls{ac:MC} to pass through the
arterial wall, such that the expanding~\gls{ac:FD} can establish contact with the inner
surface of the parent artery. This approach deliberately does not reproduce the
physical release mechanism and thereby avoids the associated contact nonlinearities
between the~\gls{ac:FD}, the~\gls{ac:MC}, and the arterial wall, which improves the
numerical robustness. Since these interactions, friction, and the operator-dependent
push--pull maneuver may affect the final configuration, the strategy provides a
reproducible reference state for comparing devices under identical conditions, also in
patient-specific geometries, rather than reproducing the operator-specific maneuver of
an individual intervention. Incorporating these effects is left for future work.

\subsection{Centerline requirements and optimization} \label{sec:optimized-centerline}
\begin{figure*}
  \centering
  \begin{minipage}[b]{\textwidth}
    \centering
    \includegraphics[width=\linewidth]{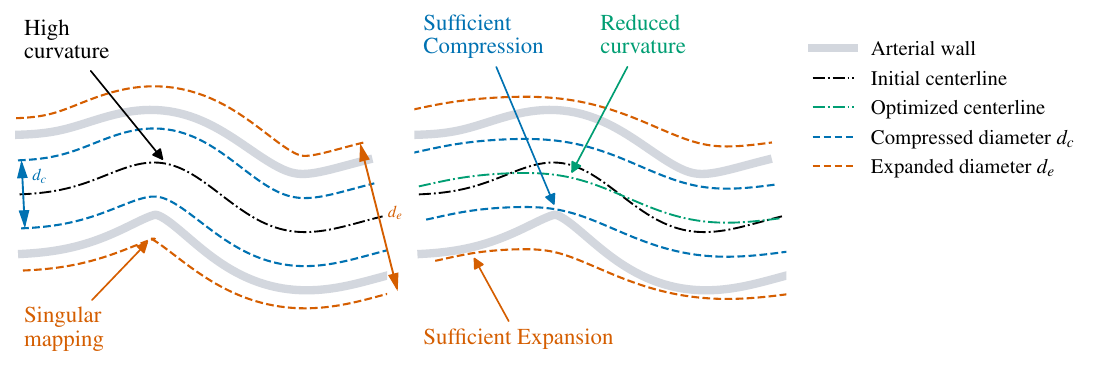}
  \end{minipage}
  \caption{Visualization of the requirements of the centerline. Left: along the initial
    centerline, the expanded~\gls{ac:MC} with diameter~$\ddecompressed$ self-intersects in
    regions of high curvature. Right: along the optimized centerline with reduced
    curvature, the compressed~\gls{ac:MC} with diameter~$\dcompressed$ fits inside the
    lumen, whereas the expanded~\gls{ac:MC} exceeds the arterial wall.}
  \label{fig:centerline-optimization}
\end{figure*}

Since the device deployment is modeled by a uniform radial expansion about a prescribed
centerline, the configuration of the centerline is important. In particular, the
deployment path $\deploymentpath(\centerlineparam)$ has to satisfy several geometric
requirements as shown in~\cref{fig:centerline-optimization}. First, the centerline
should be sufficiently smooth in order to avoid artificial kinks or oscillations.
Second, it has to remain geometrically admissible with respect to the local vessel
curvature, such that the expanded diameter of the~\gls{ac:MC} can be realized without
self-intersection in strongly bent regions. Third, the centerline must be located
inside the vascular domain in such a way that the compressed~\gls{ac:MC} still fits
inside the arterial lumen, whereas the expanded~\gls{ac:MC} exceeds the vascular wall.
A centerline extracted directly from the segmented vascular geometry does not
necessarily fulfill these requirements. To this end,~$\centerlineopt(\centerlineparam)
\in \mathbb{R}^3$ denotes the optimized centerline with~$\centerlineparam \in
\centerlinedomain,$ and~\(\centerlineinit(\centerlineparam)\) denotes the initial
centerline extracted from the vascular geometry. The local curvature of a general
curve~$\generalcenterline$ can be calculated by
\begin{equation}
  \curvature(\centerlineparam)
  =
  \frac{
    \norm{
      \generalcenterline'(\centerlineparam)
      \times
      \generalcenterline''(\centerlineparam)
    }
  }{
    \norm{
      \generalcenterline'(\centerlineparam)
    }^3
  }\text{.}
\end{equation}
Based on this curvature, the second requirement yields a local geometric upper bound
for the diameter of a cylindrical~\gls{ac:MC} swept along the centerline. Since its
radius must not exceed the local radius, this bound reads
\begin{equation}
  \diam_{\max,\mathrm{local}}(\centerlineparam)
  =
  \frac{2}{\curvature(\centerlineparam)}\text{.} \label{eq:definition_dmax}
\end{equation}
To account for the deployment states, a compressed diameter~\(\dcompressed\) and an
expanded diameter~\(\ddecompressed\) of the~\gls{ac:MC} are prescribed for the
optimization. 
Hence, the curvature requirement can be checked directly by
comparing~\(\ddecompressed\) with the locally admissible
diameter~\(\diam_{\max,\mathrm{local}}\).
Furthermore, \(\wallpoints\) denotes the set of mesh points on the selected
parent-artery segment. Points belonging to the aneurysm sac, branch vessels,
bifurcation regions, and inlet and outlet caps are excluded. For each
point~\(\wallpoint_i\), the minimum Euclidean distance to the centerline is calculated
by
\begin{equation}
  \distcenterline{i}(\centerlineopt)
  =
  \min_{\centerlineparam \in \centerlinedomain}
  \norm{
    \wallpoint_i - \centerlineopt(\centerlineparam)
  }
\end{equation}
and used to verify whether the centerline is positioned appropriately with respect to the
selected parent artery domain.
In order for the compressed~\gls{ac:MC} to fit inside the lumen while the
expanded~\gls{ac:MC} still exceeds the wall, the admissible wall-distance condition reads
\begin{equation}
  \frac{\dcompressed}{2}
  \le
  \distcenterline{i}(\centerlineopt)
  \le
  \frac{\ddecompressed}{2}
\end{equation}
The provided centerline is first checked with respect to these criteria. If it does not
satisfy them, an optimization problem is formulated and solved using
\SoftwarePackage{QUEENS}~\cite{queens} in order to obtain an admissible deployment
path~$\deploymentpath(\centerlineparam)$. The result is visualized
in~\cref{fig:centerline-optimization-result}. To summarize, the optimization problem is
stated over the admissible set
\begin{equation}
  \mathcal{C}_{\mathrm{ad}}
  :=
  \left\{
  \generalcenterline\in C^2(\centerlinedomain,\mathbb{R}^3)
  \,\middle|\,
  \begin{aligned}
     & \generalcenterline(0)=\centerlineinit(0),\;
    \generalcenterline(\cosseratlength)
    =
    \centerlineinit(\cosseratlength),                    \\
     & \lVert\generalcenterline'(\centerlineparam)\rVert
    >0
  \end{aligned}
  \right\} \text{,}
\end{equation}
where the optimized centerline~$\centerlineopt(\centerlineparam)$ is obtained from
\begin{equation}
  \min_{\centerlineopt}
  \;
  \int_{0}^{\cosseratlength}
  \norm{\centerlineopt(\centerlineparam)-\centerlineinit(\centerlineparam)}^2
  \,\mathrm{d}\centerlineparam
  +
  \regularizationweight
  \int_{0}^{\cosseratlength}
  \norm{
    \centerlineopt''(\centerlineparam)
  }^2
  \,\mathrm{d}\centerlineparam
\end{equation}
subject to
\begin{equation}
  \frac{\dcompressed}{2}
  \le
  \distcenterline{i}(\centerlineopt)
  \le
  \frac{\ddecompressed}{2},
  \quad i=1,\dots,\nwall,
  \quad
  \curvature(\centerlineparam)
  \le
  \frac{2}{\ddecompressed},
  \qquad \centerlineparam \in \centerlinedomain \text{.}
\end{equation}
The regularization weight~$\regularizationweight$ balances the proximity to the initially provided centerline
$\centerlineinit(\centerlineparam)$ and the smoothness of the optimized centerline.
The resulting optimized centerline~$\centerlineopt(\centerlineparam)$
can now be used as deployment path~$\deploymentpath(\centerlineparam)$.

\section{Results}\label{sec:results}
This section applies the proposed modeling and deployment framework to three selected
cases. In~\cref{sec:toroidal-deployment}, a toroidal bending scenario is used to assess
the deployment procedure by comparing the pitch angle of the deployed device with
geometrical and experimental reference results. In~\cref{sec:aneurysm-behavior}, a
selected aneurysm geometry is considered to investigate how variations in the device
diameter and initial braiding angle affect the deployed configuration, wall apposition,
and local \gls{ac:MCR}. Finally, the applicability of the complete workflow is
demonstrated using a geometrically complex patient-specific case from clinical practice
in~\cref{sec:patient-specific-deployment}.

\subsection{Geometric assessment for a toroidal bending scenario}\label{sec:toroidal-deployment}
\begin{figure*}
  \begin{minipage}[b]{\textwidth}
    \centering
    \includegraphics[width=\linewidth]{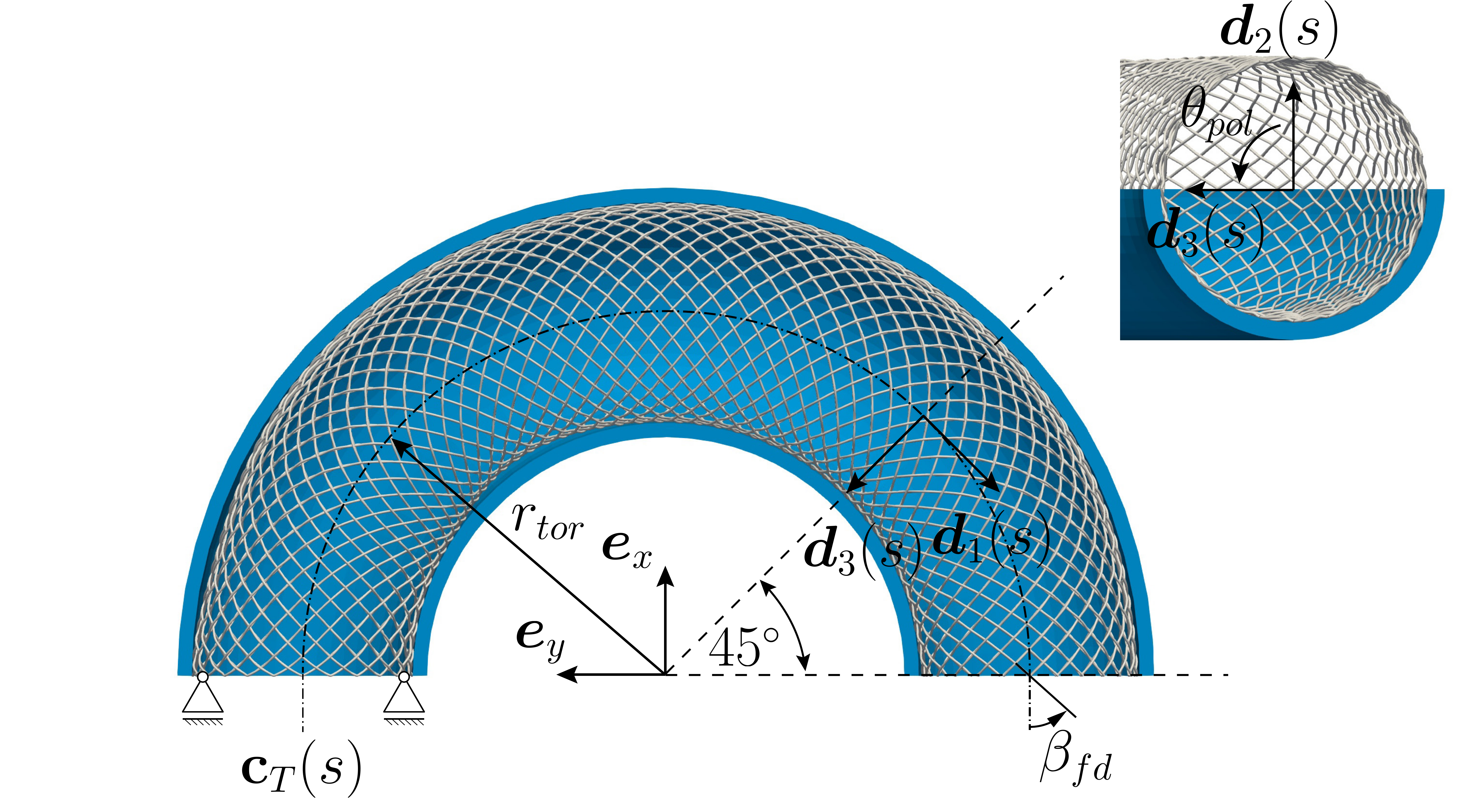}
  \end{minipage}
  \caption{Visualization of the simulation results with the respective drawings for the toroidal deployment.
    The cross-section at an angle of~$\qty{45}{\degree}$, where the poloidal angle~$\toruspoloidaldirection$ is measured, is displayed with respect to the centerline directions.
    Results beyond the half torus are not shown.}
  \label{fig:results-bending-side}
\end{figure*}

To investigate the behavior of the~\gls{ac:FD} model during deployment and to assess
the plausibility of the Cosserat-curve-based deployment strategy, a simplified toroidal
bending scenario is considered first. In this example, an~\gls{ac:FD} is placed inside
an initially straight tubular~\gls{ac:MC}, which is continuously bent into a toroidal
configuration through the prescribed placement mapping, as outlined in
in~\cref{fig:results-bending-side}. Due to the contact interaction between
the~\gls{ac:MC} and the~\gls{ac:FD}, the device deforms into the corresponding curved
configuration. Although the fully resolved beam mechanics and contact interactions
provide considerably more insight into the device behavior, the approach is first
assessed against available reference data from the literature. To this end, the example
is set up with the geometric properties given
in~\cite{bouillotGeometricalDeploymentBraided2016}. This study provides reference
results for the relation between the pitch angle~$\fdpitchgangle$ and the poloidal
angle~$\toruspoloidaldirection$ at the cross-section located at~$\qty{45}{\degree}$,
obtained both from a purely geometrical deployment model, which neglects the mechanics
of the braid, and from in-vitro deployments in corresponding toroidal vessel phantoms.
Only the first two stages, compression and bending of the~\gls{ac:MC}, are considered,
whereas the final expansion stage is omitted, since the desired configuration of
the~\gls{ac:FD} is already reached. The~\gls{ac:MC} has an initial length
of~$\lmcat=\qty{35}{\milli\meter}$, an initial inner diameter
of~$\dmcatzero=\qty{4}{\milli\meter}$ and a uniform thickness
of~$\mcatthickness=\qty{0.1}{\milli\meter} $. The target deployment path is a
semicircle with a radius of~$\rcosserattorus=\qty{5}{\milli\meter}$, whose
centerline~$\centerlinetorus$ is defined by:
\begin{equation}
  \centerlinetorus
  =
  \begin{cases}
    \begin{bmatrix}
      \rcosserattorus
      \sin\!\left(
      \dfrac{\cosseratlength}{\rcosserattorus}\parametert
      \right)
      \\[1ex]
      \rcosserattorus
      \left[
        \cos\!\left(
        \dfrac{\cosseratlength}{\rcosserattorus}\parametert
        \right)-1
        \right]
      \\
      0
    \end{bmatrix},
     &
    0\leq\parametert\leq
    \dfrac{\pi\rcosserattorus}{\cosseratlength},
    \\[5ex]
    \begin{bmatrix}
      -\left(
      \cosseratlength\parametert
      -\pi\rcosserattorus
      \right)
      \\
      -2\rcosserattorus
      \\
      0
    \end{bmatrix},
     &
    \dfrac{\pi\rcosserattorus}{\cosseratlength}
    <\parametert\leq1 .
  \end{cases}
\end{equation}
Since the initial length of the~\gls{ac:MC} exceeds the half torus,
the centerline~$\centerlinetorus$ is continued further by a straight line.
Within the first stage, the~\gls{ac:MC} is compressed to the desired inner radius of~$\qty{1.52}{\milli\meter}$.
The coefficients of~\cref{eq:load-step-funnelfunction} are
$\logisticsteepness = 31.25$,~$\loadstepshift = 0.1$
and~$\logisticaxialrate = \qty{0.39643}{\per\milli\meter}$.
The~\gls{ac:FD} has a length of~$\lfd=\qty{16}{\milli\meter}$
and a diameter of~$\dfd=\qty{3.75}{\milli\meter}$. The
braiding angle of the~\gls{ac:FD} is given by~$\fdbraidingangle=\qty{134.6}{\degree}$, which can
be related to the pitch or helix angle via~$\fdpitchgangle=\tfrac{\fdbraidingangle}{2}$.
The~\gls{ac:FD} consists of~$\nwire=48$ wires with a diameter
of~$\dfdwire=\qty{0.033}{\milli\meter}$, and the Young's modulus for the wire is assumed
as~$\youngsmodof{\beam}=\qty{81}{\giga\pascal}$.

Each wire of the~\gls{ac:FD} is discretized with~$532$ Simo--Reissner beam elements.
Due to the steep helix, a single wire has a length of
approximately~$\qty{41.5}{\milli\meter}$ and crosses the counter-wound wires about
every $\qty{0.27}{\milli\meter}$, such that approximately three elements are used
between two consecutive crossings to resolve the interwoven pattern and the contact
interactions. The~\gls{ac:MC} is considered as a fully prescribed solid, which is
discretized with first-order hexahedral elements, using~$50$ elements in
circumferential and~$100$ elements in axial direction to obtain a sufficiently smooth
surface. For the boundary conditions of the~\gls{ac:FD}, a local cylindrical coordinate
system is introduced at each wire end point, whose radial direction points
perpendicularly towards the axis of the~\gls{ac:FD}, while the axial direction is
aligned with its centerline and the circumferential direction completes the system.
Throughout the deployment, the axial and circumferential displacements of the wire end
points are constrained, such that the ends can only move radially. This prevents axial
sliding and twisting of the device ends while still allowing its radial compression and
expansion. A more detailed explanation can be found
in~\cite{frank2026mechanicalmodelingbraidedneurovascular}.

For the beam-to-beam contact, the transition angles between point and line contact are
set to~$\contactangleone = \qty{20}{\degree}$ and~$\contactangletwo =
\qty{30}{\degree}$. The angular tolerance for the beam segmentation used during contact
search and contact integration is defined by~$\segmentationangletol\leq
\qty{5}{\degree}$ to limit the angular change of the beam tangent within a contact
segment and therefore improve the geometric approximation of curved beam segments
during closest-point projection and line-contact integration. A quadratic penalty
potential is used, and both penalty parameters are gradually increased during the
simulation up to final values of~$\btbpointpenalty=\num{10000}$ for the point contact
and~$\btblinepenalty=\num{40000}$ for the line contact. This gradual increase of the
contact stiffness smooths the contact enforcement and ensures a stable compression
process.
\begin{figure}
  \centering
  \begin{minipage}[b]{0.5\textwidth}
    \centering
    \includegraphics[width=\linewidth]{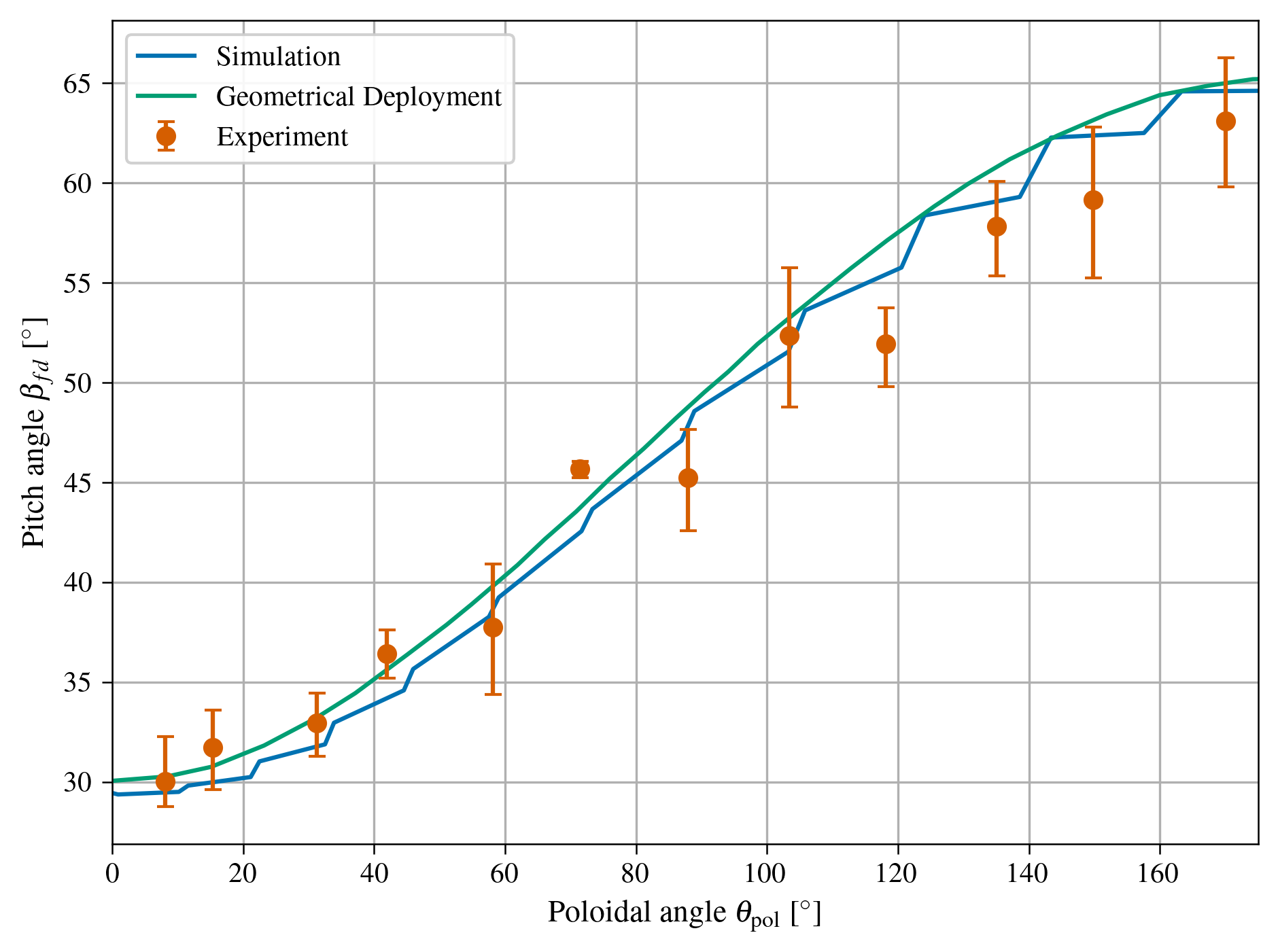}
  \end{minipage}
  \caption{Pitch angle~$\fdpitchgangle$ over the poloidal angle~$\toruspoloidaldirection$
    compared with the geometrical deployment and the experiment
    from~\cite{bouillotGeometricalDeploymentBraided2016}.}
  \label{fig:results-bending-helix-angle}
\end{figure}

First, to verify the correctness of the placement mapping, the inner diameter of the
bent~\gls{ac:MC} was measured and found to agree with the prescribed value. Second, for
the presented approach, the pitch angle is evaluated for the current configuration of
the deformed~\gls{ac:FD} with respect to the deployed centerline~$\centerlinetorus$ and
at the centerline of each individual wire of the~\gls{ac:FD} represented by beam
elements, as illustrated in~\cref{fig:results-bending-side}. The resulting pitch angles
over the poloidal angle are shown in~\cref{fig:results-bending-helix-angle}, together
with the geometrical and experimental reference results. Since the~\gls{ac:FD} consists
of two counter-wound wire families, neighboring wires can have similar poloidal
positions but slightly different pitch angles. Combining both families in a single
interpolation therefore produces the small steps visible
in~\cref{fig:results-bending-helix-angle}. Compared with the experimental and
geometrical reference results, the general trend of the pitch angle over the poloidal
angle agrees well with both reference results. The simulated pitch angles lie close to
the experimental measurements and are bounded by the predictions of the geometrical
deployment model.

In summary, this example verifies that the proposed deployment strategy behaves as
intended. The placement mapping reproduces the prescribed geometry of the
bent~\gls{ac:MC}, and the model captures the variation of the pitch angle within the
curved geometry in close agreement with the geometrical and experimental reference
results, which supports the geometrical validity of our newly proposed approach.

\subsection{Behavior of deployed flow diverters in an aneurysm geometry} \label{sec:aneurysm-behavior}
\begin{figure}
  \centering
  \begin{minipage}[b]{0.8\textwidth}
    \centering
    \includegraphics[width=\linewidth]{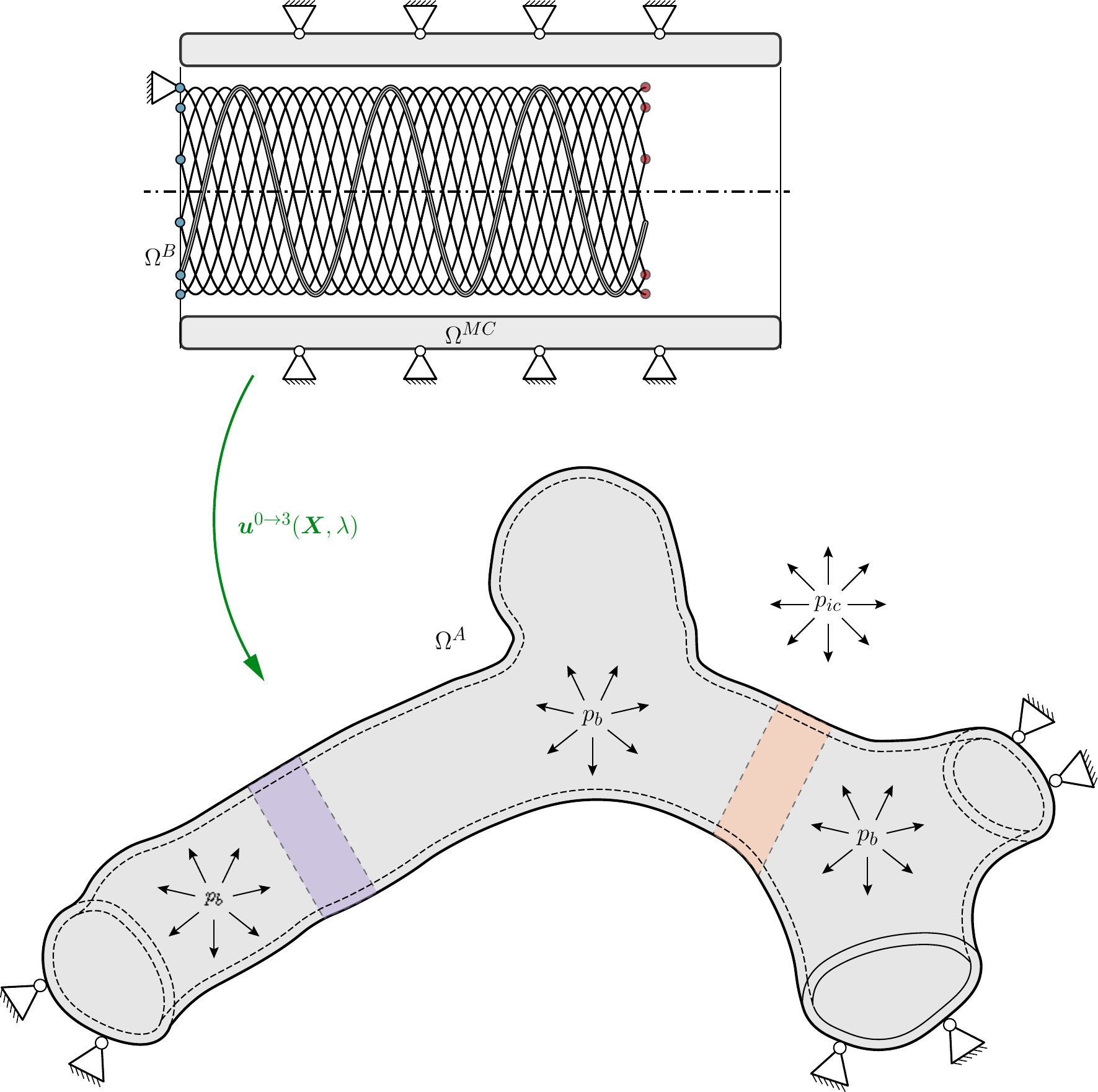}
  \end{minipage}
  \caption{Schematic drawing of the deployment of a general~\gls{ac:CA}
    including the boundary conditions.
    The orange and purple areas indicate the distal and the proximal landing zone of
    the~\gls{ac:FD}, respectively.} \label{fig:visualizsation-bc-mca45}
\end{figure}

\begin{figure*}
  \centering

  \begin{subfigure}{0.32\textwidth}
    \centering
    \includegraphics[width=\linewidth]{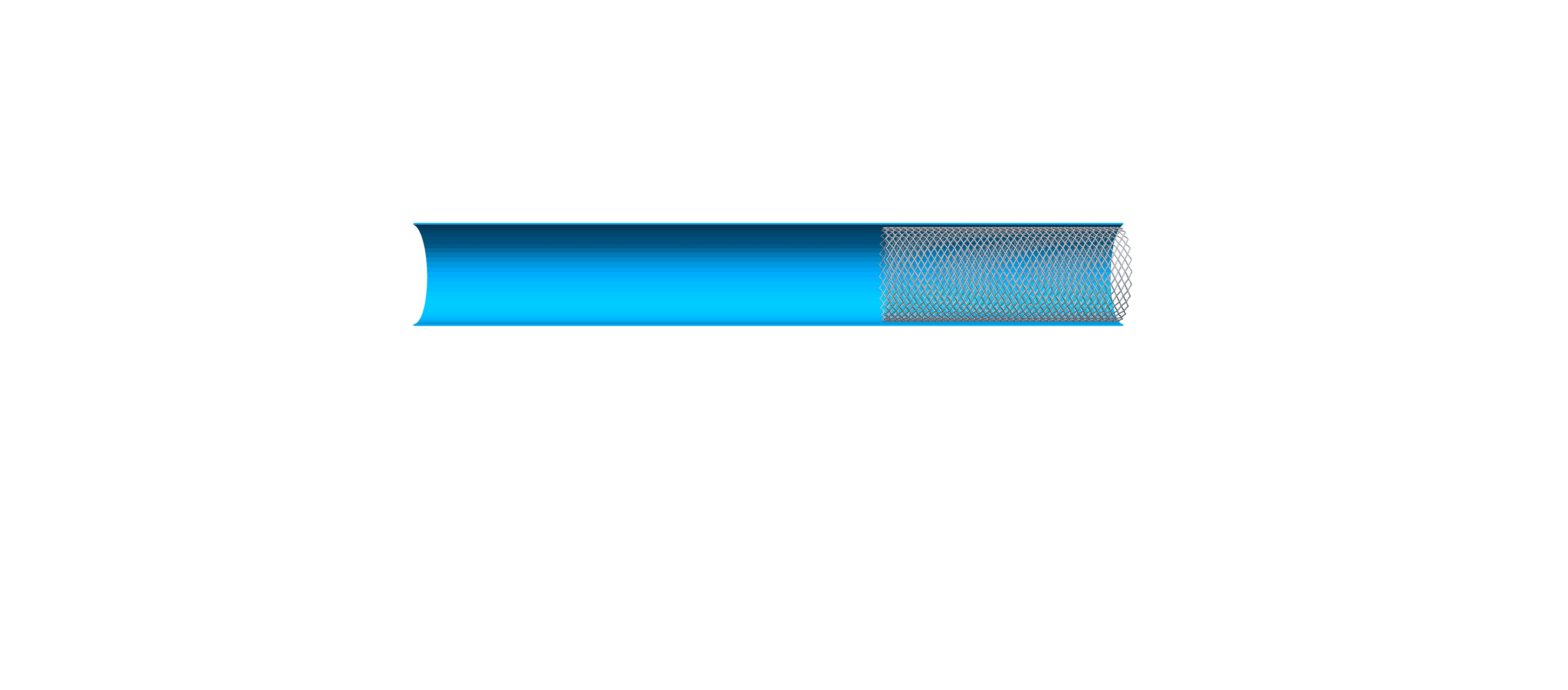}
    \caption{$\loadstepparameter=0.00$}\label{fig:mca45_t_0}
  \end{subfigure}
  \hfill
  \begin{subfigure}{0.32\textwidth}
    \centering
    \includegraphics[width=\linewidth]{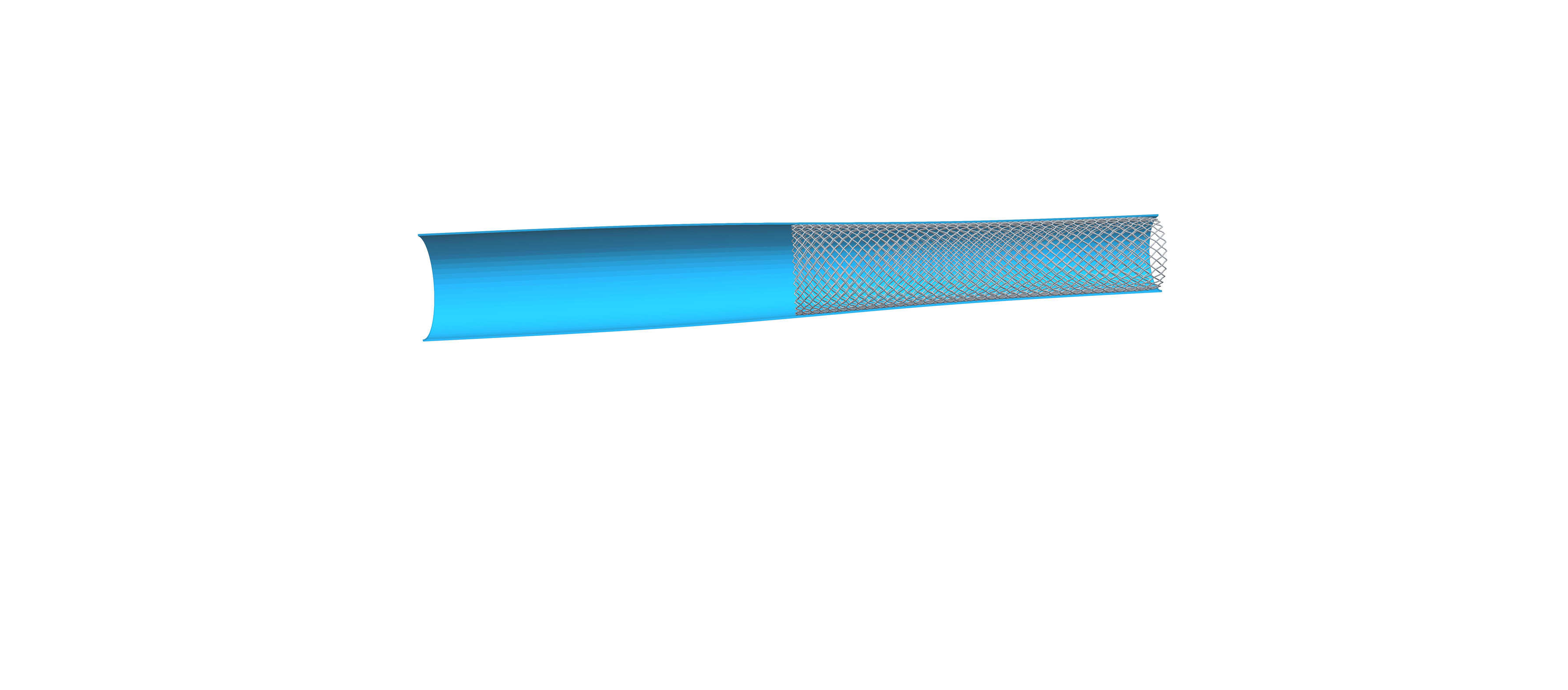}
    \caption{$\loadstepparameter=0.40$}
  \end{subfigure}
  \hfill
  \begin{subfigure}{0.32\textwidth}
    \centering
    \includegraphics[width=\linewidth]{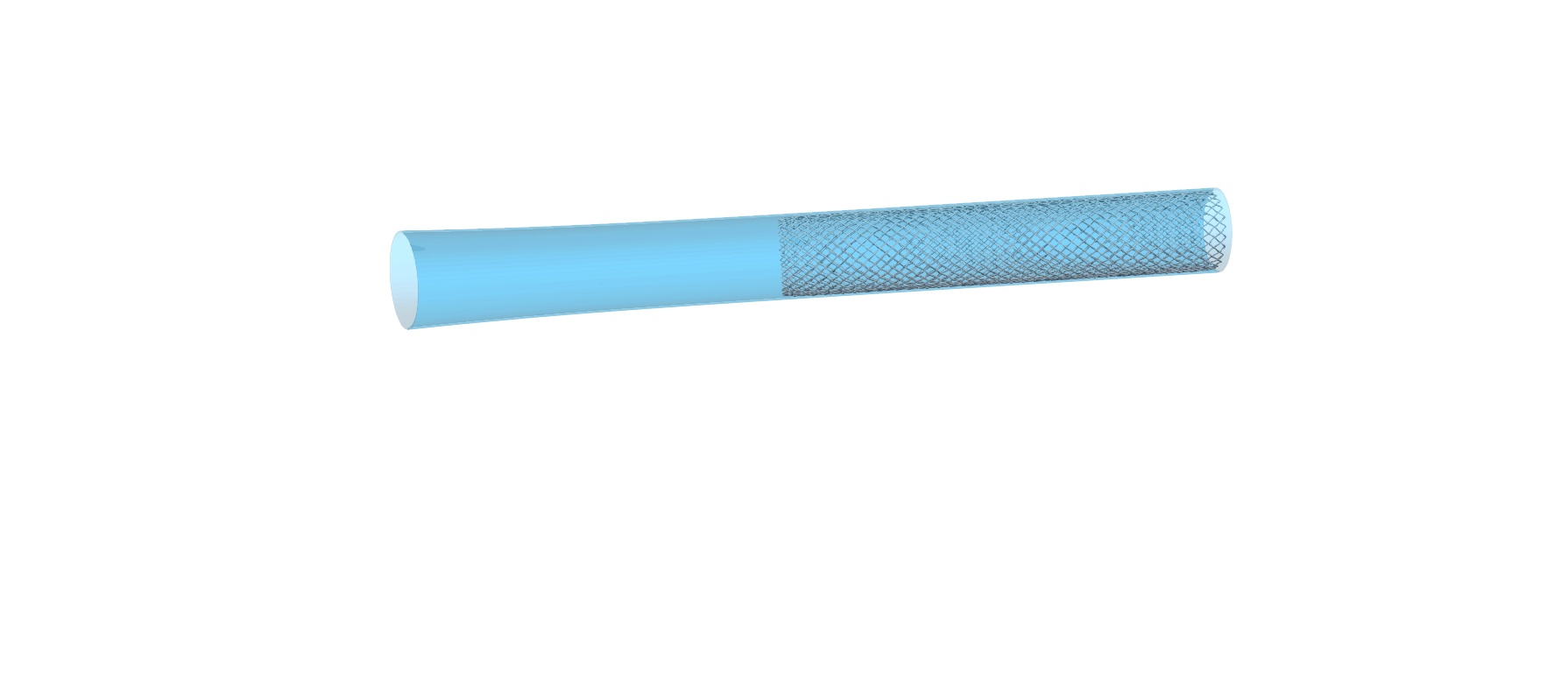}
    \caption{$\loadstepparameter=0.80$}
  \end{subfigure}

  \vspace{0.4em}

  \begin{subfigure}{0.32\textwidth}
    \centering
    \includegraphics[width=\linewidth]{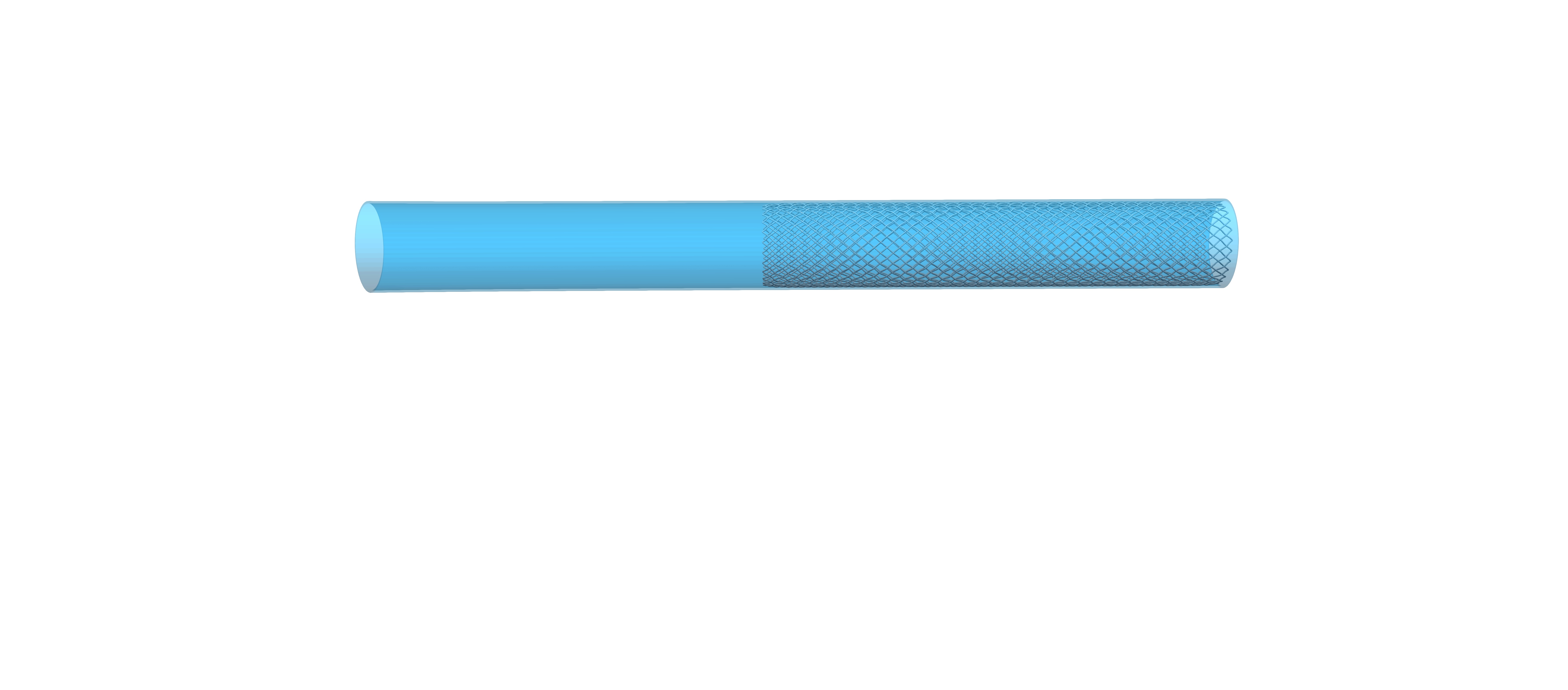}
    \caption{$\loadstepparameter=1.00$}\label{fig:mca45_t_1}
  \end{subfigure}
  \hfill
  \begin{subfigure}{0.32\textwidth}
    \centering
    \includegraphics[width=\linewidth]{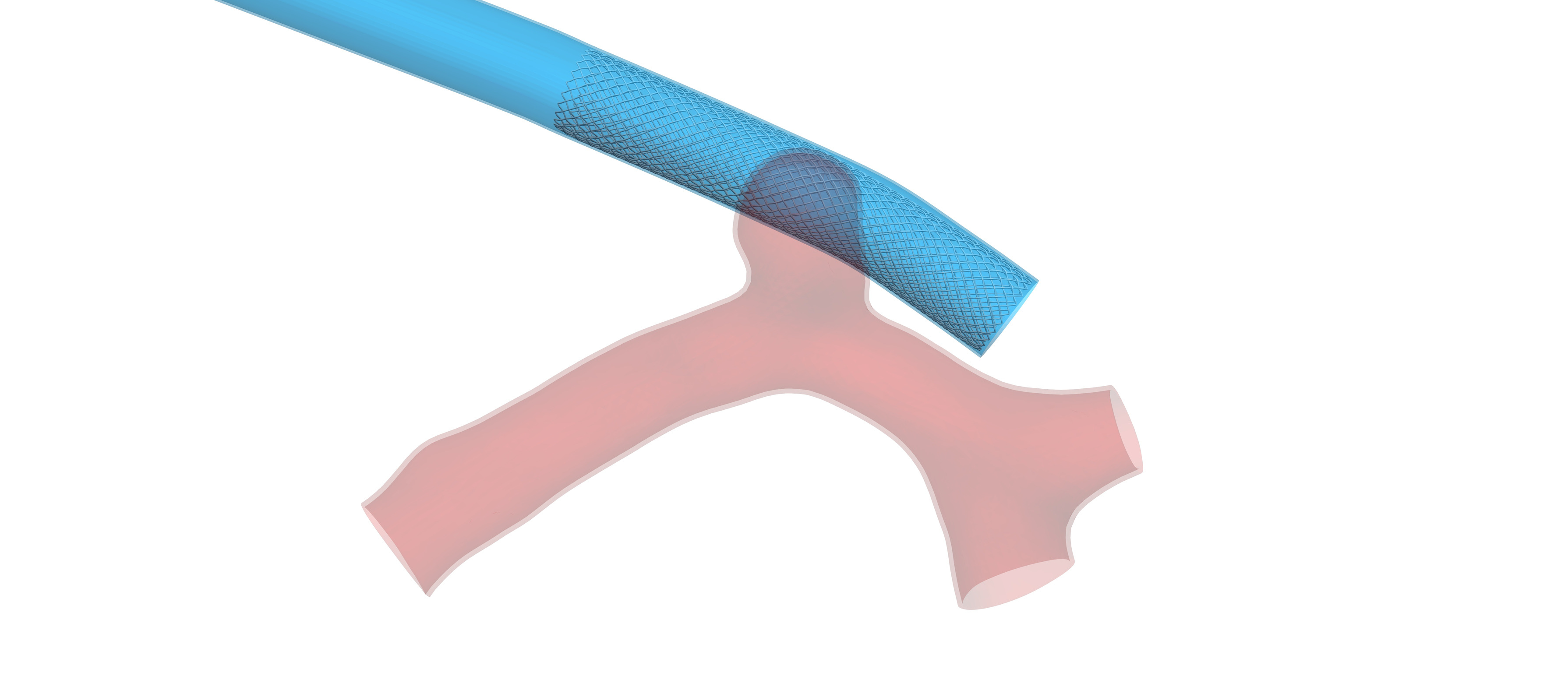}
    \caption{$\loadstepparameter=1.20$}\label{fig:mca45_t_1.2}
  \end{subfigure}
  \hfill
  \begin{subfigure}{0.32\textwidth}
    \centering
    \includegraphics[width=\linewidth]{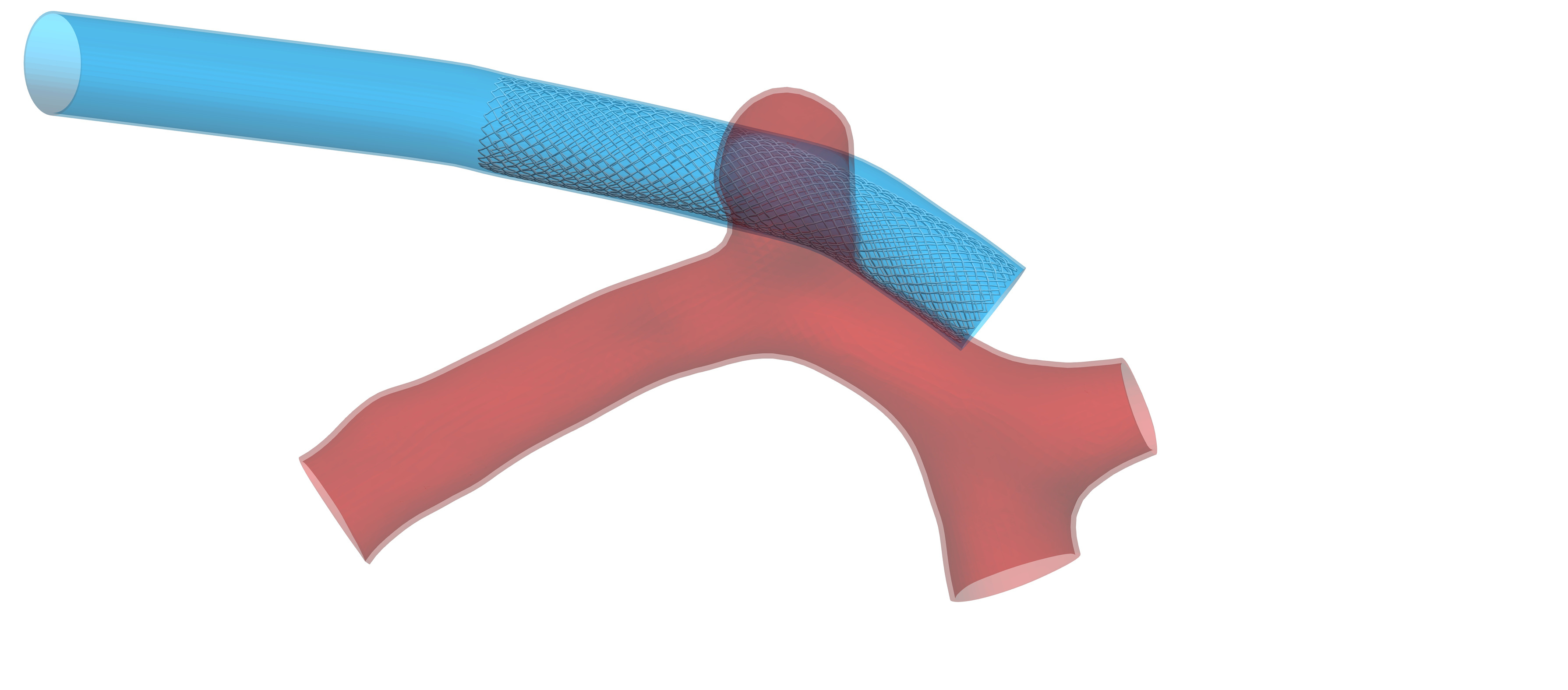}
    \caption{$\loadstepparameter=1.40$}
  \end{subfigure}

  \vspace{0.4em}

  \begin{subfigure}{0.32\textwidth}
    \centering
    \includegraphics[width=\linewidth]{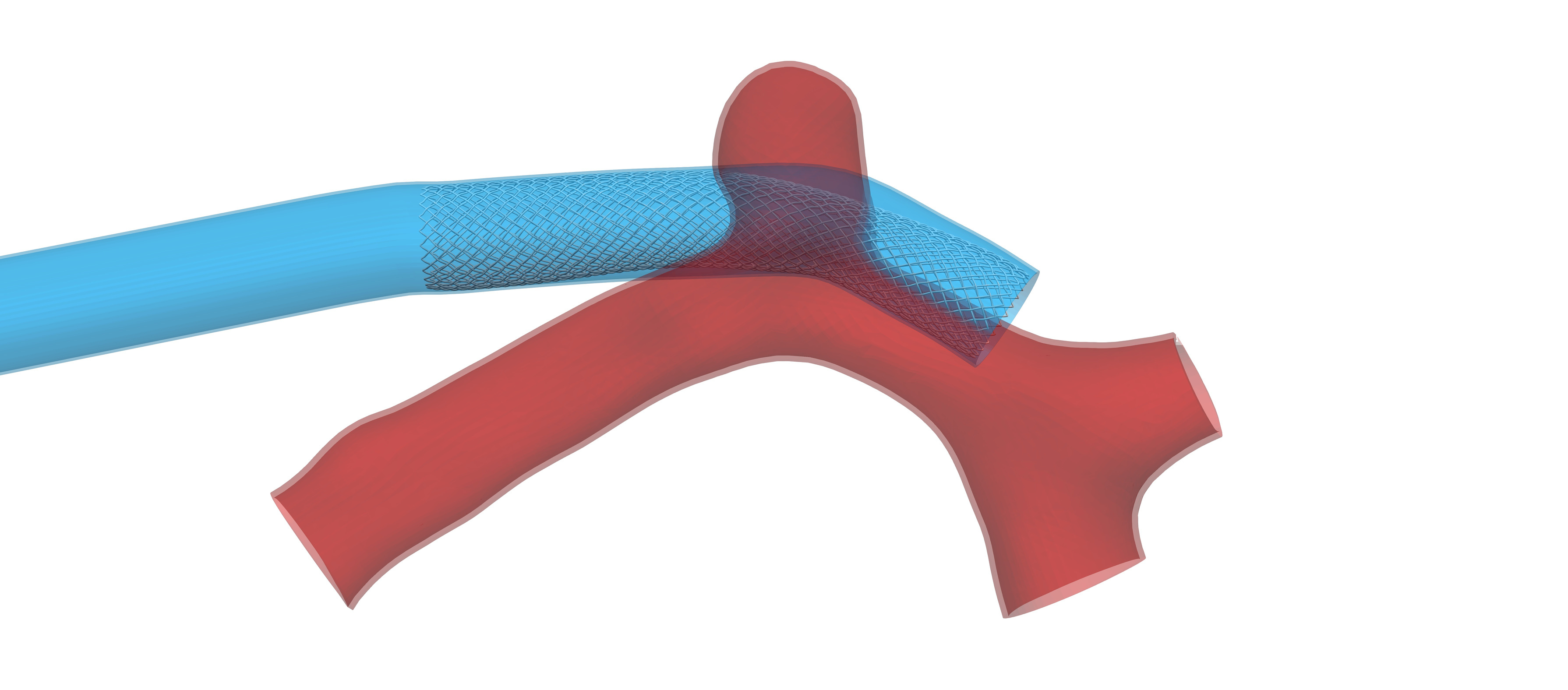}
    \caption{$\loadstepparameter=1.60$}
  \end{subfigure}
  \hfill
  \begin{subfigure}{0.32\textwidth}
    \centering
    \includegraphics[width=\linewidth]{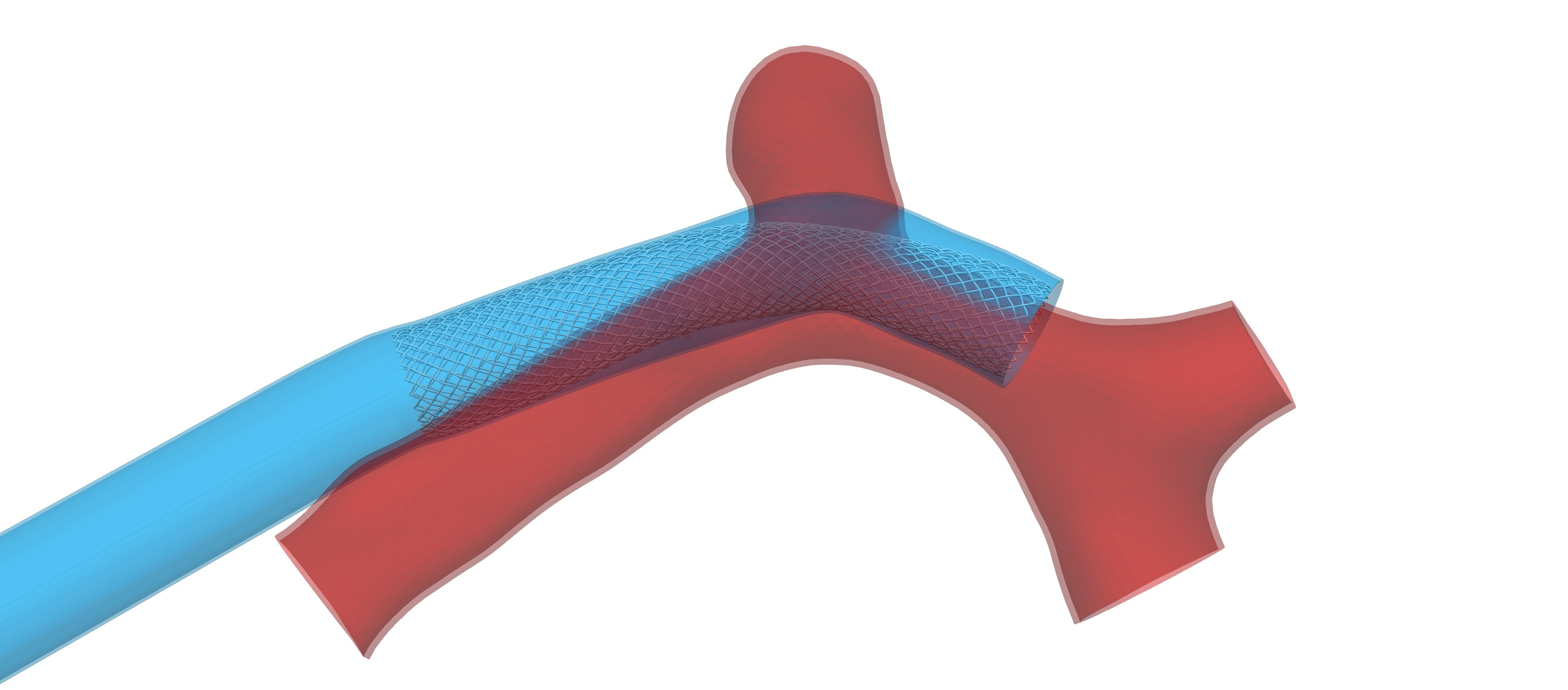}
    \caption{$\loadstepparameter=1.80$}
  \end{subfigure}
  \hfill
  \begin{subfigure}{0.32\textwidth}
    \centering
    \includegraphics[width=\linewidth]{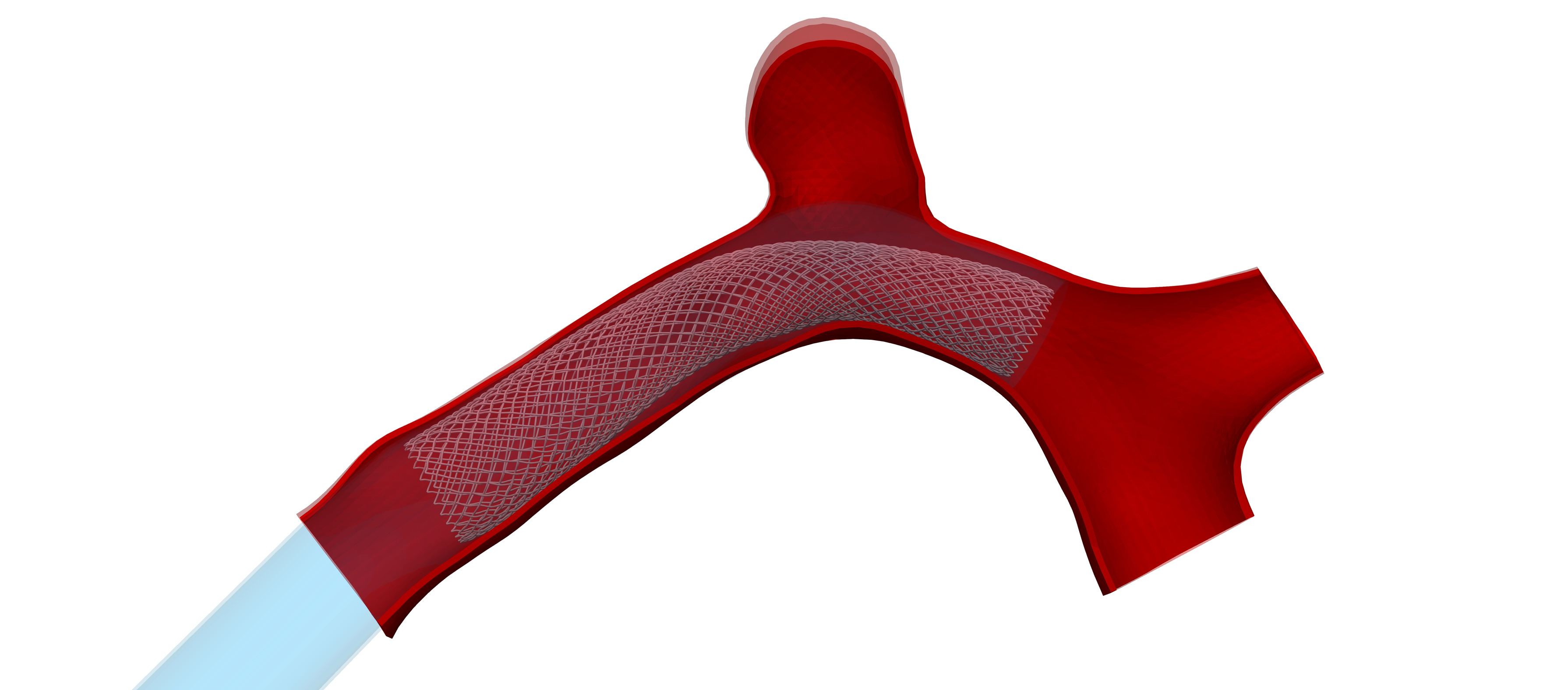}
    \caption{$\loadstepparameter=2.00$}\label{fig:mca45_t_2}
  \end{subfigure}

  \vspace{0.4em}

  \begin{subfigure}{0.32\textwidth}
    \centering
    \includegraphics[width=\linewidth]{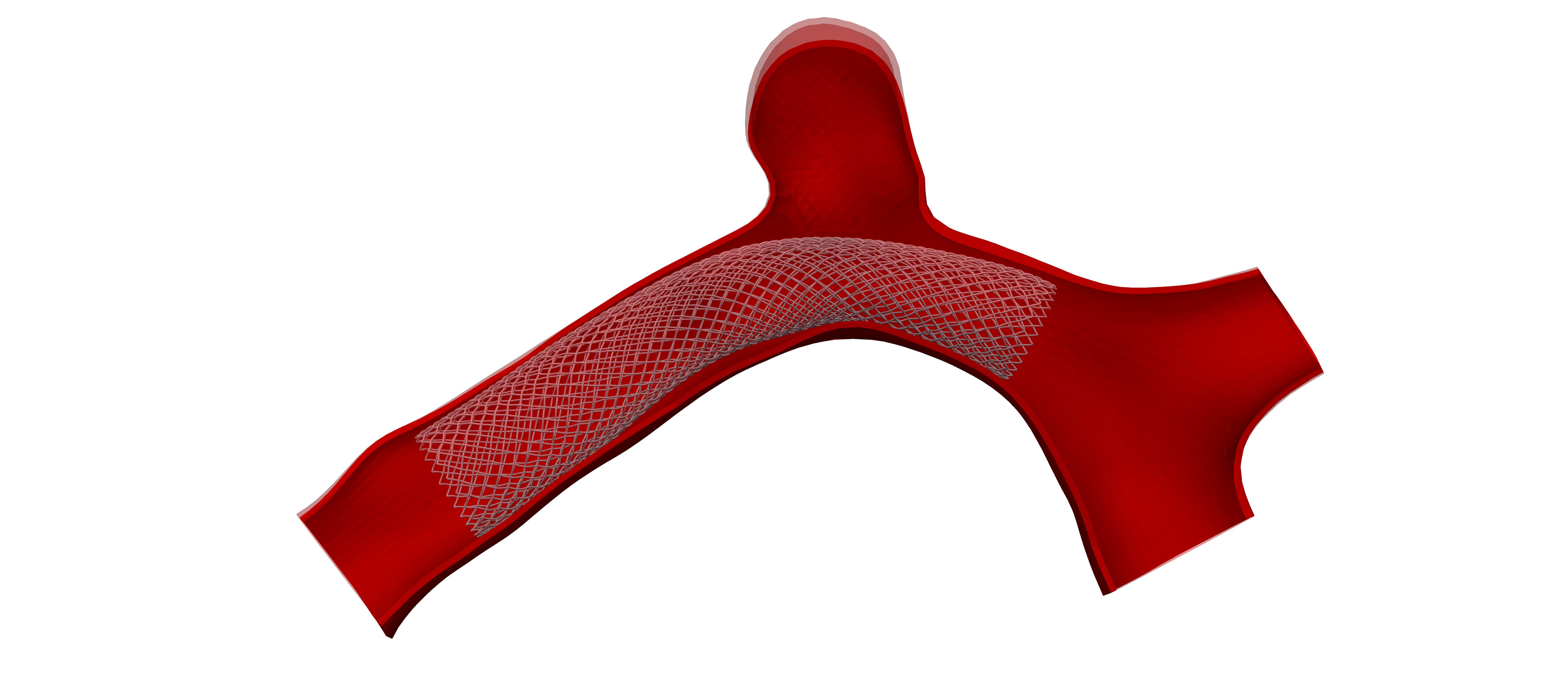}
    \caption{$\loadstepparameter=2.10$}
  \end{subfigure}
  \hfill
  \begin{subfigure}{0.32\textwidth}
    \centering
    \includegraphics[width=\linewidth]{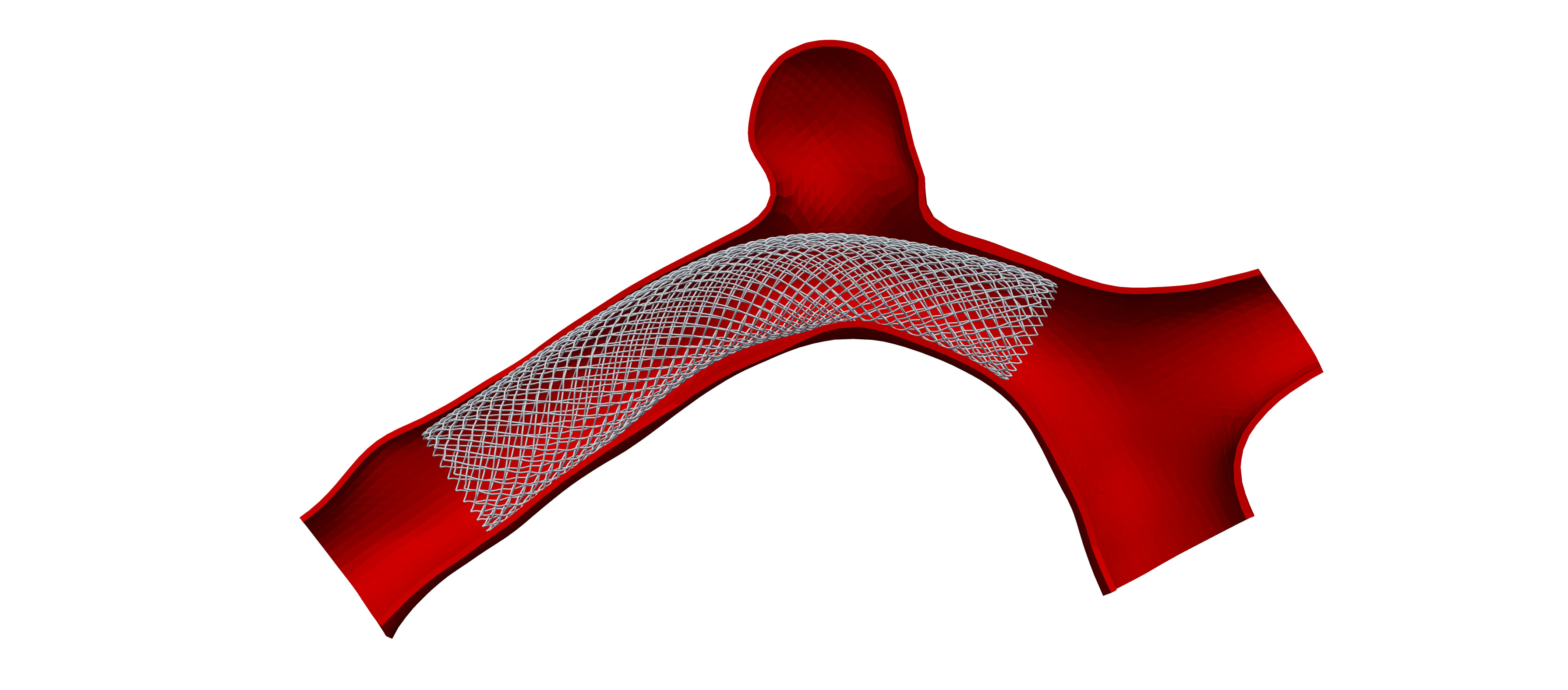}
    \caption{$\loadstepparameter=2.20$}
  \end{subfigure}
  \hfill
  \begin{subfigure}{0.32\textwidth}
    \centering
    \includegraphics[width=\linewidth]{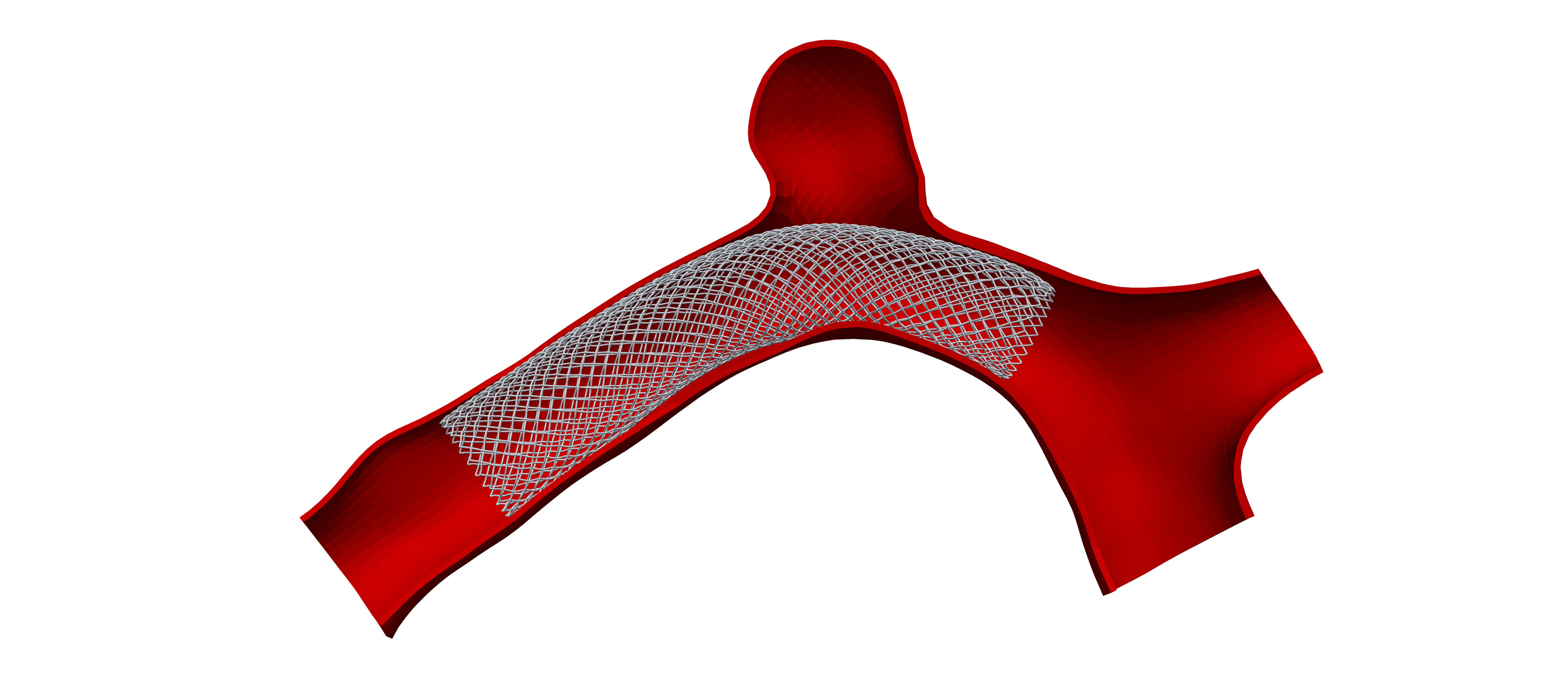}
    \caption{$\loadstepparameter=3.00$}\label{fig:mca45_t_3}
  \end{subfigure}

  \caption{Visualization of the computational deployment procedure at selected load-step parameters~$\loadstepparameter$.
    From~\cref{fig:mca45_t_0} to~\cref{fig:mca45_t_1}, the compression of the~\gls{ac:MC} can be
    seen.~\cref{fig:mca45_t_1.2} to~\cref{fig:mca45_t_2} indicate the deployment of the~\gls{ac:FD} by
    displacing the~\gls{ac:MC} to the desired location of the~\gls{ac:CA}.
    From~\cref{fig:mca45_t_2}, the~\gls{ac:FD} expands radially until it reaches the final
    virtual deployed position within the parent artery displayed in~\cref{fig:mca45_t_3}.}
  \label{fig:visualization_selected_timesteps}
\end{figure*}

To investigate the behavior of the modeled~\gls{ac:FD} in combination with the proposed
deployment strategy, a geometry based on the case~\textit{mca45} from the online
database~\cite{PozoSoler2017} is considered, which is shown
in~\cref{fig:overview-preprocessing}. Since its parent artery exhibits a nearly
constant diameter and only moderate variations in curvature, it serves as an
anatomically realistic benchmark for the proposed deployment strategy rather than as a
patient-specific treatment scenario. To allow the selection of a commercially
available~\gls{ac:FD} size, the geometry with an initial average parent-artery diameter
of~$\approx\qty{2.2}{\milli\meter}$ is uniformly scaled by a factor of~$\frac{4}{3}$,
resulting in an average diameter of~$\approx\qty{2.9}{\milli\meter}$. The geometry is
preprocessed as described in~\cref{sec:preprocessing}, and an artificial, uniform
thickness of~$\qty{0.3}{\milli\meter}$ is used to create the arterial wall. An assumed
blood pressure of~$\pressureblood=\qty{100}{\mmhg}$ is applied to the luminal surface,
whereas an intracranial pressure of~$ \pressureintracanial=\qty{10}{\mmhg}$,
representing the pressure exerted by the surrounding brain tissue, is applied to the
outer vessel surface. Both pressures represent a steady-state scenario and act
orthogonally to the respective surfaces, contributing as nonlinear follower loads. The
prestressing of the artery due to both pressures is performed simultaneously with the
compression stage. At each inlet or outlet of the vascular wall, the respective ends
are fully clamped to suppress any movement, see~\cref{fig:visualizsation-bc-mca45}. The
contact boundary condition between the vessel and the~\gls{ac:FD} beams is activated
only within the third deployment stage, right after the device is fully compressed and
inside the lumen, which can be seen in~\cref{fig:visualization_selected_timesteps}.

The~\gls{ac:MC} is modeled as a fully Dirichlet-prescribed solid with a
length~$\lmcat=\qty{40}{\milli\meter}$, an initial inner diameter
of~$\dmcatzero=\qty{5.0}{\milli\meter}$ and thickness
of~$\mcatthickness=\qty{0.1}{\milli\meter}$.
The displacement conditions~$\disfctzerotothree$ are applied on the whole~\gls{ac:MC}
domain to deploy it with the enclosed~\gls{ac:FD}. The coefficients of the funnel-like
compression are~$\logisticsteepness = 30$,~$\loadstepshift = 0.1$
and~$\logisticaxialrate = \qty{0.518}{\per\milli\meter}$. The overall virtual
deployment process for an~\gls{ac:FD} can be seen
in~\cref{fig:visualization_selected_timesteps}. Furthermore, the radial and axial
displacements of the wire end points at the distal end of the~\gls{ac:FD} are
prescribed in a local cylindrical coordinate system. During compression and placement,
they follow the placement mapping of the~\gls{ac:MC}. During expansion, the distal end
is expanded to the local inner radius of the artery. The proximal end of
the~\gls{ac:FD} is not constrained, allowing the device to elongate and foreshorten
freely.


To illustrate the capability of the proposed modeling framework to capture the
influence of selected device-design parameters, small variations in diameter and
braiding angle are considered. A baseline configuration of an~\gls{ac:FD}
with~$\nwire=48$ wires, a nominal diameter of~$\dfd=\qty{3.75}{\milli\meter}$ and an
initial braiding angle of~$\fdbraidingangle=\qty{140}{\degree}$ is considered, and the
diameter and the braiding angle are varied separately. The beam Young's
modulus,~$\beamyoungsmod$, is set to~$\qty{81}{\giga\pascal}$, with a shear modulus
of~$\beamshearsmod=\qty{40.5}{\giga\pascal}$. Since the wire length depends on the
braiding angle and diameter, the number of elements per wire is chosen such that all
configurations are discretized with the same element density of approximately \num{11}
elements per millimeter of wire length, similar to the considerations of the previous
example.

\begin{figure}
  \centering
  \begin{minipage}[b]{0.75\textwidth}
    \centering
    \includegraphics[width=\linewidth,trim=0cm 0cm 18cm 0cm,clip]{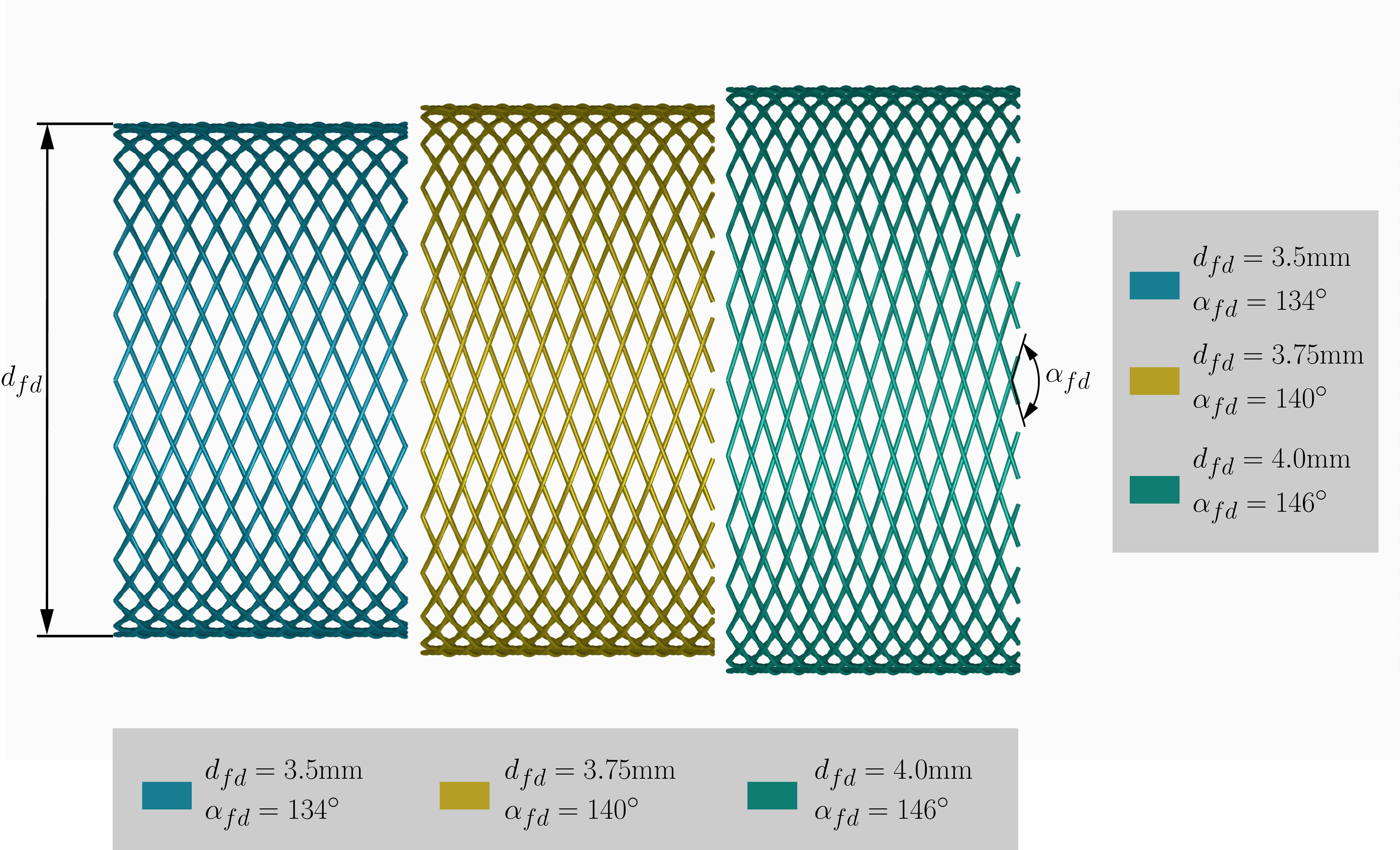}
  \end{minipage}
  \caption{Visualization of three different \gls{ac:FD} geometries with respect to the
    diameter~$\dfd$ and braiding angle~$\fdbraidingangle$.
  }\label{fig:overviewfds}
\end{figure}

This baseline configuration, whose parameters are based
on~\cite{bouillot_virtual_versus_real_2016}, corresponds to the central values of the
investigated parameter ranges and represents a conventional braiding angle. The
variations in the braiding angle towards a higher value reflect current developments
in~\gls{ac:FD} designs~\cite{gandhifirst2026}. To draw conclusions regarding the
deployed lengths, the initial length of the~\gls{ac:FD} is fixed
at~$\lfd=\qty{7}{\milli\meter}$, and each~\gls{ac:FD} is placed in the same landing
zone near the arterial bifurcation.~\cref{fig:overviewfds} shows three
different~\glspl{ac:FD} to illustrate the geometric differences.

\begin{figure}
  \centering
  \begin{minipage}[b]{0.6\textwidth}
    \centering
    \includegraphics[width=\linewidth,trim=0cm 0cm 0cm 0cm,clip]{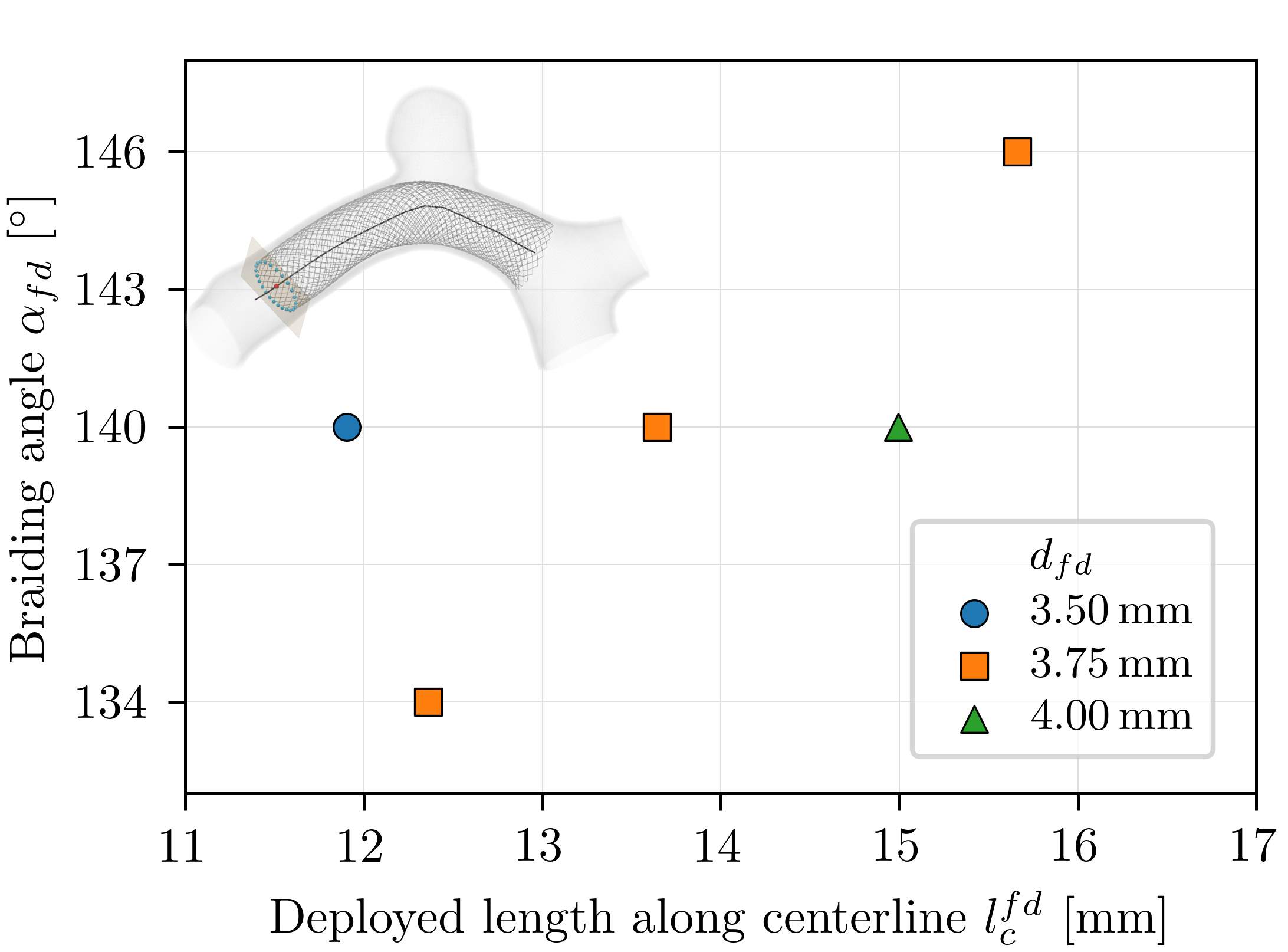}
  \end{minipage}
  \caption{Deployed lengths~$\lfdcenterline$ of the different~\glspl{ac:FD} measured along the
    vessel centerline. The picture inside illustrates the plane fitted to the proximal device
    end and its intersection with the centerline.}
  \label{fig:result-different-length}
\end{figure}

In the following, the deployed configurations are analyzed in terms of their axial end
position, vessel wall conformability, and local~\gls{ac:MCR}. As a first deployment
characteristic, the final deployed length of the~\gls{ac:FD} along the vessel
centerline~$\lfdcenterline$ is evaluated. Because the same distal landing position is
prescribed in all cases, differences in deployed length can be quantified from the
axial position of the proximal~\gls{ac:FD} end. A plane is created based on the end
points at the proximal end of the deployed device, as outlined
in~\cref{fig:result-different-length}. The intersection of this plane with the vessel
centerline defines the proximal end position, from which the deployed
length~$\lfdcenterline$ is calculated using the centerline arc-length coordinate. The
deployed lengths of the five configurations are shown
in~\cref{fig:result-different-length}, and the deployed configurations
in~\cref{fig:beams-distance-aneurysm-front-view,fig:beams-distance-aneurysm-top-view}.
Increasing the nominal device diameter at the reference braiding angle
of~$\qty{140}{\degree}$ increases the final deployed length~$\lfdcenterline$ with
respect to the centerline. A similar behavior can be observed when increasing the
initial braiding angle from~$\qty{134}{\degree}$ to~$\qty{146}{\degree}$ at the
constant diameter of~$\qty{3.75}{\milli\meter}$. Both trends are consistent with the
kinematics of braided structures, since a larger nominal diameter leads to a stronger
radial constraint by the vessel, and a larger braiding angle amplifies the axial
elongation associated with a given radial compression. For treatment planning, this
implies that the deployed length cannot be inferred from the nominal device length
alone, but has to be assessed together with the device diameter, the braiding angle,
and the local vessel diameter.

Another relevant deployment characteristic is the wall apposition of the~\gls{ac:FD}.
In the present study, wall apposition is assessed based on the distance or
gap~$\distancefdaneurysm$ between the deployed device and the inner surface of the
arterial vessel. For this purpose, the minimum distance from each discrete beam point
to the arterial surface is calculated during post-processing. The resulting distance
fields are shown from two different perspectives
in~\cref{fig:beams-distance-aneurysm-front-view,fig:beams-distance-aneurysm-top-view}.
As expected, the largest distance occurs at the aneurysm ostium. Since the~\gls{ac:FD}
bridges the aneurysm opening rather than conforming to the surface of the aneurysm sac,
this region should not be interpreted directly as device malapposition. Instead, the
assessment of wall apposition should primarily consider the regions in which the device
is expected to contact the parent-vessel wall.

In contrast, an actual malapposition can be seen towards the proximal end
in~\cref{fig:beams-distance-aneurysm-top-view}, which occurs for all three considered
braiding angles. This malapposition increases when the braiding angle is decreased
from~$\qty{146}{\degree}$ to~$\qty{134}{\degree}$, as shown
in~\cref{fig:front-angle-146} to~\cref{fig:front-angle-134} and indicated by the
number~$2$ in~\cref{fig:top-angle-134}.

\Cref{fig:front-diameter-350,fig:front-diameter-375,fig:front-diameter-400} show that,
for a constant braiding angle, a larger nominal device diameter leads to larger local
gaps between the device and the parent-vessel wall. This
tendency is particularly pronounced along the lower curved vessel segment and towards
the proximal end of the device, as highlighted in~\cref{fig:front-diameter-400} by the
label~$1$. This indicates a reduced local wall apposition for the larger diameters.

The second region of increased device--vessel separation, indicated by the label~$3$
in~\cref{fig:front-diameter-400}, extends from the aneurysm ostium toward the proximal
end of the~\gls{ac:FD}. Comparison of the top views
in~\cref{fig:top-diameter-350,fig:top-diameter-375,fig:top-diameter-400} shows that the
extent of this separation increases with increasing nominal device diameter, indicating
reduced wall apposition in the proximal curved vessel segment.

\newcommand{\figsTwentyFiveSubfig}[6][0cm 0cm 0cm 0cm]{%
  \begin{subfigure}[b]{0.31\textwidth}
    \centering
    \includegraphics[
      width=\linewidth,
      trim=#1,
      clip
    ]{pictures2/figs25/#2/#3}
    \caption{$\fdbraidingangle=\qty{#4}{\degree}$,~$\dfd=\qty{#5}{\milli\meter}$}%
    \label{#6}
  \end{subfigure}%
}

\begin{figure*}
  \centering

  \begin{minipage}[t]{0.89\textwidth}
    \vspace{0pt}
    \centering
    \captionsetup[subfigure]{font=scriptsize}

    \figsTwentyFiveSubfig[5cm 9cm 10cm 6cm]
    {D3p75_alpha67p0_L7}
    {beams_distance_to_aneurysm_front_view.png}{134}{3.75}{fig:front-angle-134}
    \hfill
    \figsTwentyFiveSubfig[5cm 9cm 10cm 6cm]
    {D3p75_alpha70p0_L7}
    {beams_distance_to_aneurysm_front_view.png}{140}{3.75}{fig:front-angle-140}
    \hfill
    \figsTwentyFiveSubfig[5cm 9cm 10cm 6cm]
    {D3p75_alpha73p0_L7}
    {beams_distance_to_aneurysm_front_view.png}{146}{3.75}{fig:front-angle-146}

    \par\smallskip

    \figsTwentyFiveSubfig[5cm 9cm 10cm 6cm]
    {D3p50_alpha70p0_L7}
    {beams_distance_to_aneurysm_front_view.png}{140}{3.50}{fig:front-diameter-350}
    \hfill
    \figsTwentyFiveSubfig[5cm 9cm 10cm 6cm]
    {D3p75_alpha70p0_L7}
    {beams_distance_to_aneurysm_front_view.png}{140}{3.75}{fig:front-diameter-375}
    \hfill
    \figsTwentyFiveSubfig[5cm 9cm 10cm 6cm]
    {D4p00_alpha70p0_L7}
    {beams_distance_to_aneurysm_front_view_annoted.png}{140}{4.00}{fig:front-diameter-400}
  \end{minipage}
  \hfill
  \begin{minipage}[t]{0.09\textwidth}
    \vspace{0pt}
    \centering
    \includegraphics[width=\textwidth]{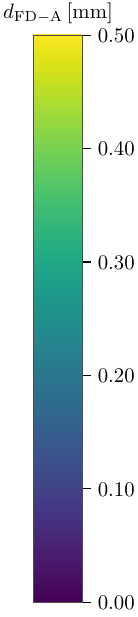}
  \end{minipage}

  \caption{Front-view comparison for the gap or distance~$\distancefdaneurysm$
    between the~\gls{ac:FD} and the aneurysm wall
    for the different~\glspl{ac:FD}.
    ~\cref{fig:front-angle-134,fig:front-angle-140,fig:front-angle-146}
    show the changes associated with the braiding angle~$\fdbraidingangle$, whereas
    ~\cref{fig:front-diameter-350,fig:front-diameter-375,fig:front-diameter-400}
    show the changes associated with the device diameter. The baseline configuration
    ~$\dfd=\qty{3.75}{\milli\meter}$,~$\fdbraidingangle=\qty{140}{\degree}$ is repeated
    in both rows to facilitate comparison.}
  \label{fig:beams-distance-aneurysm-front-view}
\end{figure*}

\begin{figure*}
  \centering
  \captionsetup[subfigure]{font=scriptsize}
  \begin{minipage}[c]{0.89\textwidth}

    \figsTwentyFiveSubfig[6cm 10cm 6cm 8.5cm]{D3p75_alpha67p0_L7}{beams_distance_to_aneurysm_top_view_annoted.png}{134}{3.75}{fig:top-angle-134}
    \hfill
    \figsTwentyFiveSubfig[6cm 10cm 6cm 8.5cm]{D3p75_alpha70p0_L7}{beams_distance_to_aneurysm_top_view.png}{140}{3.75}{fig:top-angle-140}
    \hfill
    \figsTwentyFiveSubfig[6cm 10cm 6cm 8.5cm]{D3p75_alpha73p0_L7}{beams_distance_to_aneurysm_top_view.png}{146}{3.75}{fig:top-angle-146}

    \vspace{0.15cm}

    \figsTwentyFiveSubfig[6cm 10cm 6cm 8.5cm]{D3p50_alpha70p0_L7}{beams_distance_to_aneurysm_top_view.png}{140}{3.50}{fig:top-diameter-350}
    \hfill
    \figsTwentyFiveSubfig[6cm 10cm 6cm 8.5cm]{D3p75_alpha70p0_L7}{beams_distance_to_aneurysm_top_view.png}{140}{3.75}{fig:top-diameter-375}
    \hfill
    \figsTwentyFiveSubfig[6cm 10cm 6cm 8.5cm]{D4p00_alpha70p0_L7}{beams_distance_to_aneurysm_top_view.png}{140}{4.00}{fig:top-diameter-400}

  \end{minipage}
  \hfill
  \begin{minipage}[c]{0.09\textwidth}
    \centering
    \includegraphics[width=\textwidth]{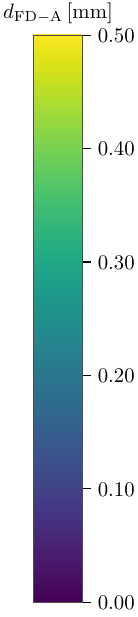}
  \end{minipage}

  \caption{Top-view comparison of the beam distance to the aneurysm
    for the different~\glspl{ac:FD}.~\cref{fig:top-angle-134,fig:top-angle-140,fig:top-angle-146}
    show the changes associated with the braiding angle~$\fdbraidingangle$, whereas
    ~\cref{fig:top-diameter-350,fig:top-diameter-375,fig:top-diameter-400}
    show the changes associated with the device diameter. The baseline configuration
    ~$\dfd=\qty{3.75}{\milli\meter}$,~$\fdbraidingangle=\qty{140}{\degree}$ is repeated
    in both rows to facilitate comparison.}
  \label{fig:beams-distance-aneurysm-top-view}
\end{figure*}

\begin{figure*}
  \captionsetup[subfigure]{font=scriptsize}
  \begin{minipage}[c]{0.89\textwidth}

    \figsTwentyFiveSubfig[5cm 9cm 10cm 6cm]{D3p75_alpha67p0_L7}{all_fibers_mcr_front_view.png}{134}{3.75}{fig:mcr-front-angle-134}
    \hfill
    \figsTwentyFiveSubfig[5cm 9cm 10cm 6cm]{D3p75_alpha70p0_L7}{all_fibers_mcr_front_view.png}{140}{3.75}{fig:mcr-front-angle-140}
    \hfill
    \figsTwentyFiveSubfig[5cm 9cm 10cm 6cm]{D3p75_alpha73p0_L7}{all_fibers_mcr_front_view.png}{146}{3.75}{fig:mcr-front-angle-146}

    \vspace{0.15cm}

    \figsTwentyFiveSubfig[5cm 9cm 10cm 6cm]{D3p50_alpha70p0_L7}{all_fibers_mcr_front_view.png}{140}{3.50}{fig:mcr-front-diameter-350}
    \hfill
    \figsTwentyFiveSubfig[5cm 9cm 10cm 6cm]{D3p75_alpha70p0_L7}{all_fibers_mcr_front_view.png}{140}{3.75}{fig:mcr-front-diameter-375}
    \hfill
    \figsTwentyFiveSubfig[5cm 9cm 10cm 6cm]{D4p00_alpha70p0_L7}{all_fibers_mcr_front_view.png}{140}{4.00}{fig:mcr-front-diameter-400}
    \caption{Front-view comparison of the~\gls{ac:MCR} for the different \glspl{ac:FD}. Subfigures
      \subref{fig:mcr-front-angle-134}--\subref{fig:mcr-front-angle-146}
      show the changes associated with the braiding angle~$\fdbraidingangle$, whereas
      subfigures \subref{fig:mcr-front-diameter-350}--\subref{fig:mcr-front-diameter-400}
      show the changes associated with the device diameter. The baseline configuration~$\dfd=\qty{3.75}{\milli\meter}$,~$\fdbraidingangle=\qty{140}{\degree}$ is repeated
      in both rows to facilitate comparison.}   \label{fig:mcr-front-view}
  \end{minipage}
  \hfill
  \begin{minipage}[c]{0.09\textwidth}
    \centering
    \includegraphics[
      width=\linewidth,
      trim=0cm 0cm 0cm 0cm,
      clip
    ]{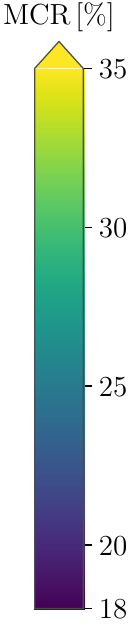}
  \end{minipage}

\end{figure*}

Furthermore, the resulting~\gls{ac:MCR} is evaluated as an application-relevant
geometric measure that combines the local braid angle and the spacing between adjacent
wires~\cite{beppuComputationalFluidDynamics2020,
dholakiaHemodynamicsFlowDiverters2017}. Following previously proposed geometric
formulations~\cite{shapiroVariablePorosityPipeline2014,
jeken-ricoVirtualFlowDiverter2024, bouillotGeometricalDeploymentBraided2016}, the
local~\gls{ac:MCR} is recalculated at the discrete points of the deformed device based
on the local pitch angle~$\fdpitchgangle$, the inter-wire distance~$\fdw$, and the wire
radius~$\rfdwire$~\cite{frank2026mechanicalmodelingbraidedneurovascular}. Accordingly,
the local~\gls{ac:MCR} is defined as
\begin{equation}
  \mcr
  =
  100\left[1-\klr{1 -
      \frac{2\rfdwire}{\fdw \sin\!\left(2\fdpitchgangle\right)}}^2\right] \text{.}
  \label{eq:mcr2}
\end{equation}
The~\gls{ac:MCR} therefore represents the local fraction of the projected area covered
by the device wires. Higher values indicate a denser braided structure, whereas lower
values correspond to a more open configuration.
The spatial distribution of the~\gls{ac:MCR} is shown in~\cref{fig:mcr-front-view}, and
the corresponding minimum, median, and maximum values are summarized
in~\cref{tab:mcr-values}.


\begin{table}[htbp]
  \centering
  \begin{tabular}{ccccc}
    \hline
                                        &                              & \multicolumn{3}{c}{\gls{ac:MCR} [\unit{\percent}]}                 \\
    $\fdbraidingangle$ [\unit{\degree}] & $\dfd$ [\unit{\milli\meter}] & min.                                               & median & max. \\
    \hline
    134                                 & 3.75                         & 20.0                                               & 22.3   & 27.5 \\
    140                                 & 3.75                         & 20.3                                               & 22.5   & 29.9 \\
    146                                 & 3.75                         & 20.8                                               & 22.8   & 32.9 \\
    140                                 & 3.50                         & 21.6                                               & 23.9   & 39.9 \\
    140                                 & 4.00                         & 18.9                                               & 21.4   & 27.0 \\
    \hline
  \end{tabular}
  \caption{Minimum, median, and maximum~\gls{ac:MCR} of the deployed~\glspl{ac:FD} within
    the deployed configurations.}
  \label{tab:mcr-values}
\end{table}

For the five investigated configurations displayed in~\cref{fig:mcr-front-view}
and~\cref{tab:mcr-values}, the median~\gls{ac:MCR} values remain within a comparatively
narrow range of approximately~$21$--$\qty{24}{\percent}$. Despite these similar median
values, distinct differences are observed in the spatial distribution of
the~\gls{ac:MCR}. In particular, a local increase occurs along the inner curvature of
the parent artery on the side opposite the aneurysm ostium. Within the investigated
parameter range, this local increase becomes more pronounced when the initial braiding
angle is increased at the reference diameter of~$\dfd=\qty{3.75}{\milli\meter}$ or when
the nominal device diameter is decreased at the reference braiding angle
of~$\fdbraidingangle=\qty{140}{\degree}$. Thus, although the median~\gls{ac:MCR} is
relatively insensitive to the considered parameter variations, its local spatial
distribution is noticeably affected.
%

In summary, the deployed configurations follow the expected behavior of
braided~\glspl{ac:FD}. Larger nominal diameters and braiding angles increase the
deployed length, as expected from the kinematics of braided structures, while larger
nominal diameters additionally lead to larger local gaps in the curved vessel segments.
The~\gls{ac:MCR} remains within a plausible range for all configurations, whereas its
local magnitude and spatial distribution are noticeably affected by the initial device
geometry. Hence, the proposed framework enables a quantitative assessment of
deployed~\glspl{ac:FD} in aneurysm geometries, including their axial placement,
deployed length, local wall apposition, deployed device geometry, and local
\gls{ac:MCR}.

\subsection{Flow diverter deployment in a patient-specific case}
\label{sec:patient-specific-deployment} 
\begin{figure*}
  \centering
  \begin{subfigure}[b]{0.31\textwidth}
    \centering
    \includegraphics[
      width=\linewidth,
      trim=0cm 0cm 0cm 0cm,
      clip
    ]{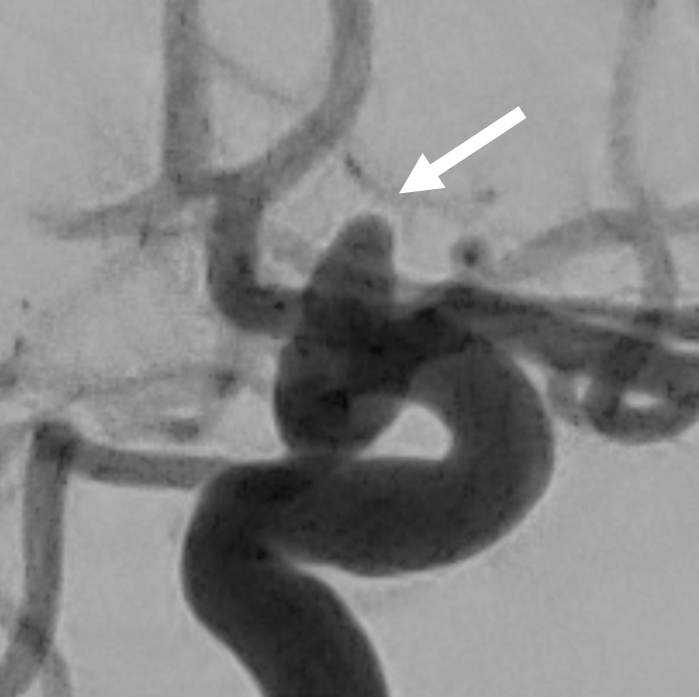}\caption{~}
    \label{subfig:pat-spec-angio-a}
  \end{subfigure}
  \begin{subfigure}[b]{0.31\textwidth}
    \centering
    \includegraphics[
      width=\linewidth,
      trim=0cm 0cm 0cm 0cm,
      clip
    ]{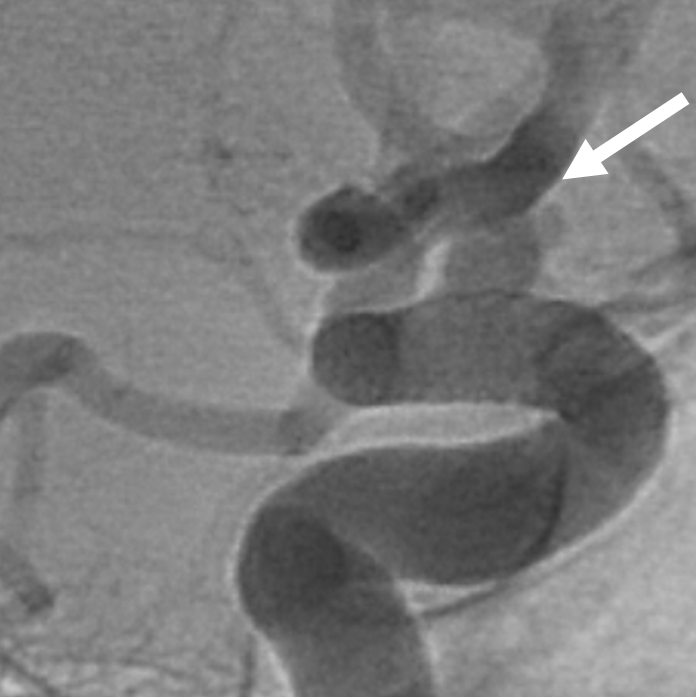}\caption{~}
    \label{subfig:pat-spec-angio-b}
  \end{subfigure}
  \begin{subfigure}[b]{0.31\textwidth}
    \centering
    \includegraphics[
      width=\linewidth,
      trim=0cm 0cm 0cm 0cm,
      clip
    ]{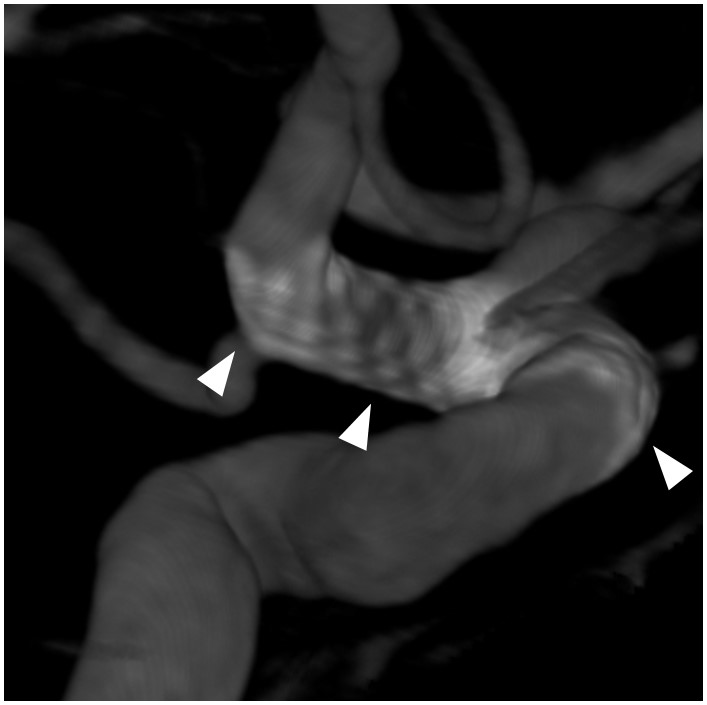}\caption{~}
    \label{subfig:pat-spec-angio-c}
  \end{subfigure}
  \caption{Angiographic images of the patient-specific case. \Cref{subfig:pat-spec-angio-a,subfig:pat-spec-angio-b}
    show the morphology of the~\gls{ac:CA}, and its position is highlighted with white arrows.
    For the intervention a \textit{Surpass Elite Flow
      Diverter} with dimensions~$\dfd=\qty{4.5}{\milli\meter}$ and
    ~$\lfd=\qty{12}{\milli\meter}$ was used.
    In~\cref{subfig:pat-spec-angio-c} the final position of the deployed~\gls{ac:FD}
    can be observed. The covered side branch remains perfused, although the contrast
    agent is mainly visible within the~\gls{ac:FD}.}\label{fig:pat-spec-angio}
\end{figure*}

\begin{figure*}
  \centering
  \begin{minipage}[b]{0.3\textwidth}
    \centering
    \includegraphics[width=\linewidth,trim=20cm 0cm 20cm 0cm,clip]{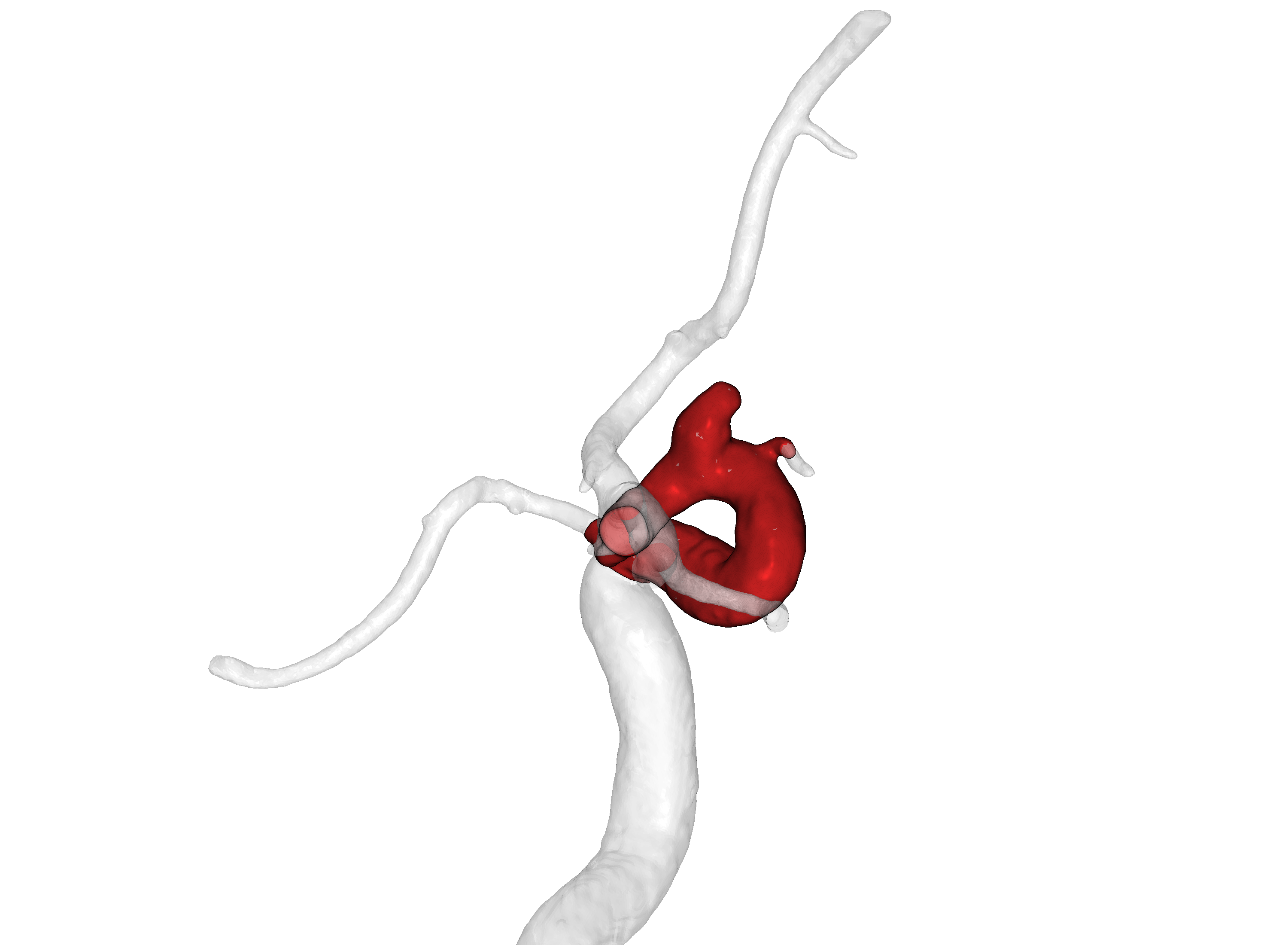}
  \end{minipage}
  \begin{minipage}[b]{0.3\textwidth}
    \centering
    \includegraphics[width=\linewidth,trim=20cm 0cm 20cm 0cm,clip]{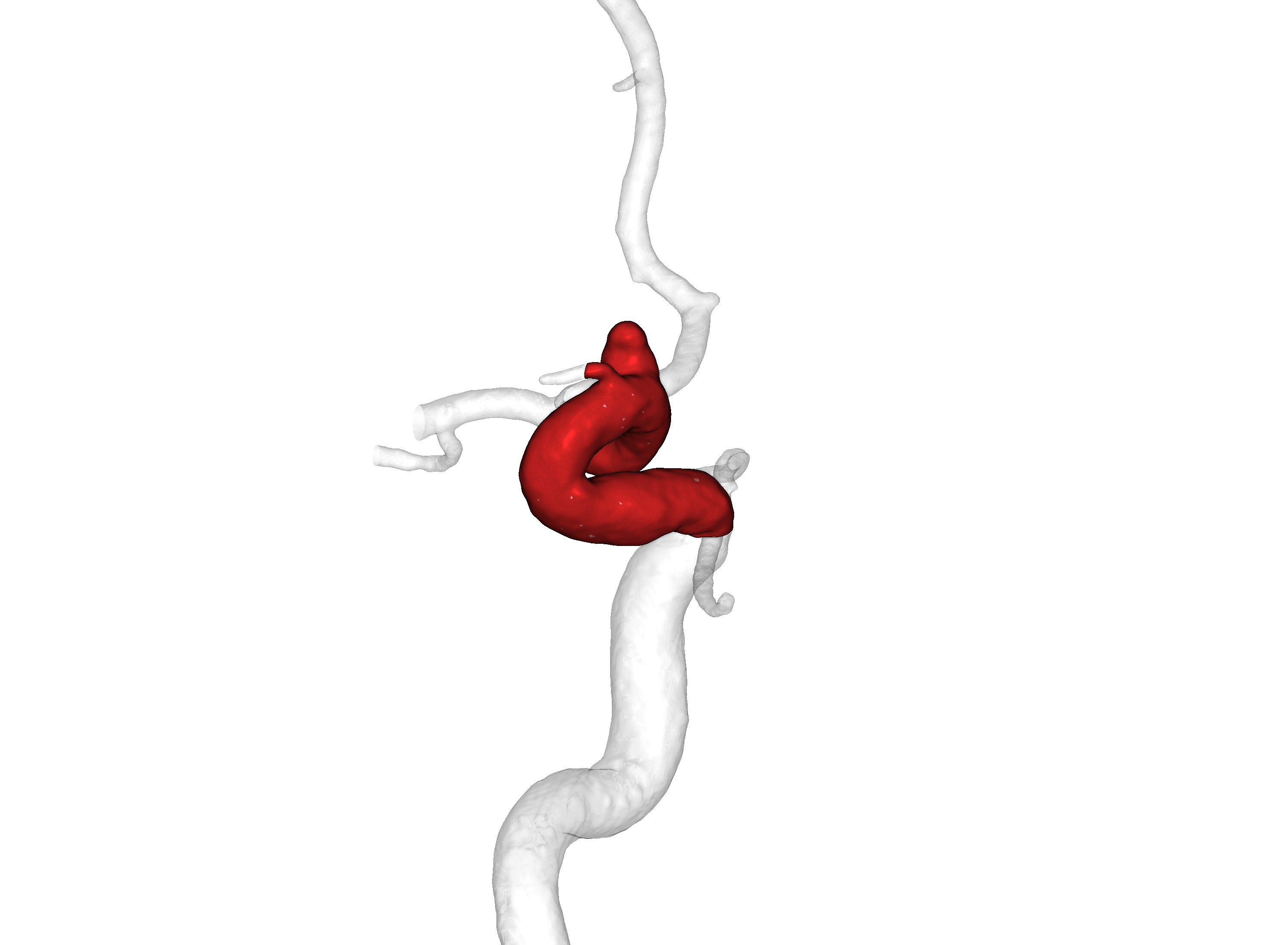}
  \end{minipage}
  \begin{minipage}[b]{0.3\textwidth}
    \centering
    \includegraphics[width=\linewidth,trim=20cm 7cm 15cm 10cm,clip]{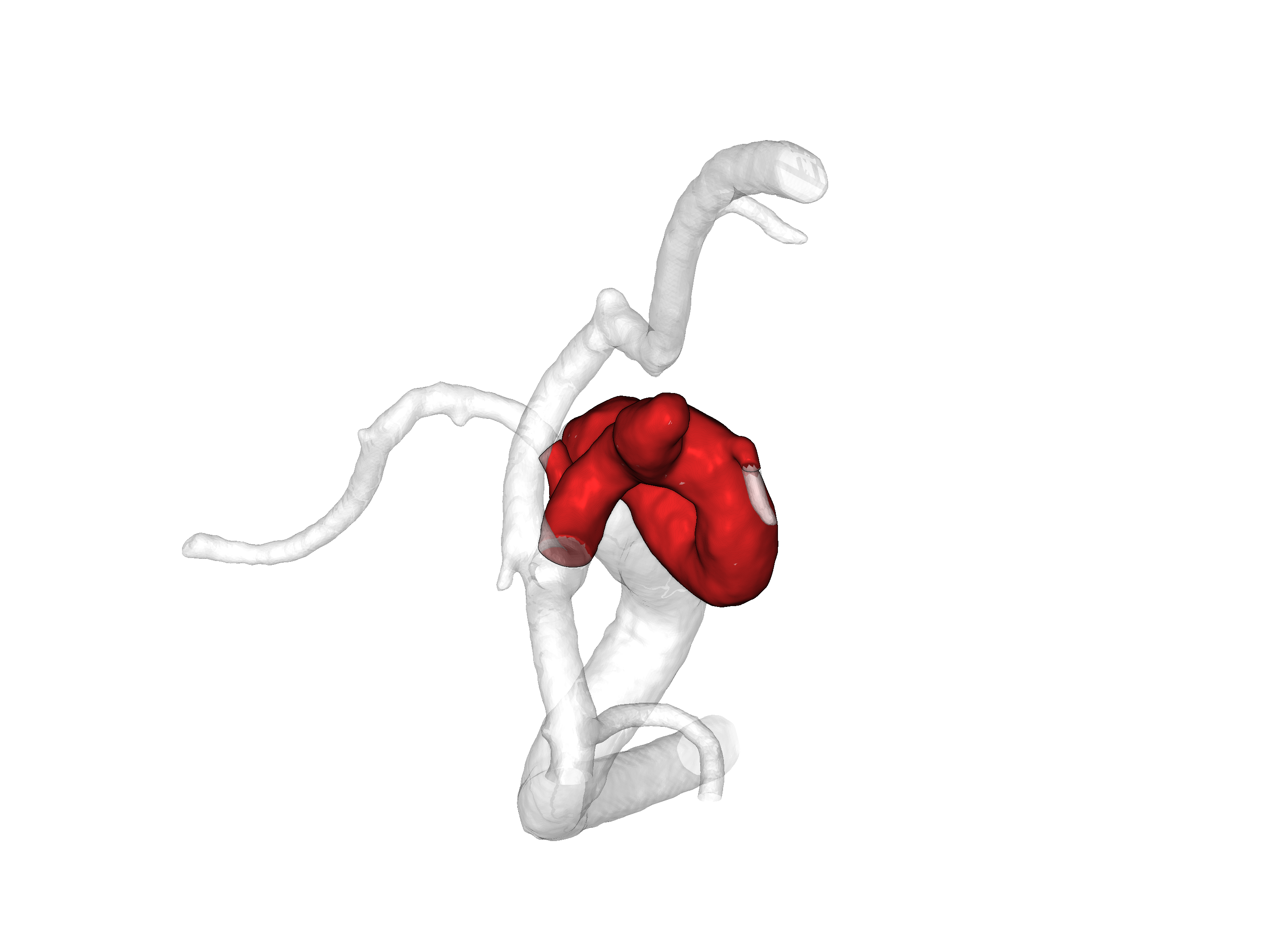}
  \end{minipage}
  \caption{Visualization of the patient-specific case including the selected computational domain in red.}\label{fig:pat-spec-computational-domain}
\end{figure*}

\begin{figure*}
  \centering
  \begin{subfigure}[b]{0.45\textwidth}
    \includegraphics[width=\linewidth]{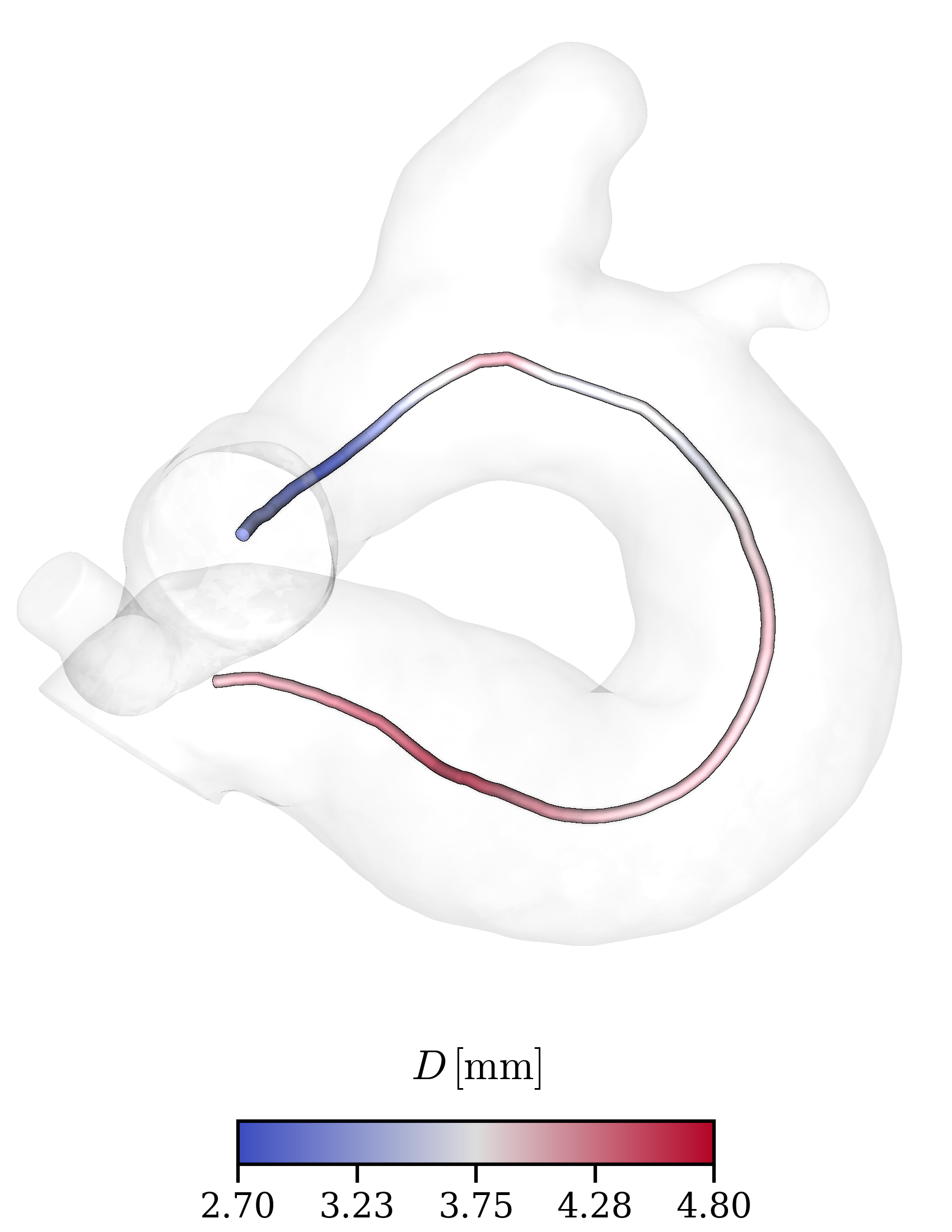}
    \caption{~}
    \label{fig:diameter-along-pat-spec}
  \end{subfigure}
  \begin{subfigure}[b]{0.45\textwidth}
    \centering
    \includegraphics[
      width=\linewidth,
      trim=0cm 0cm 0cm 0cm,
      clip
    ]{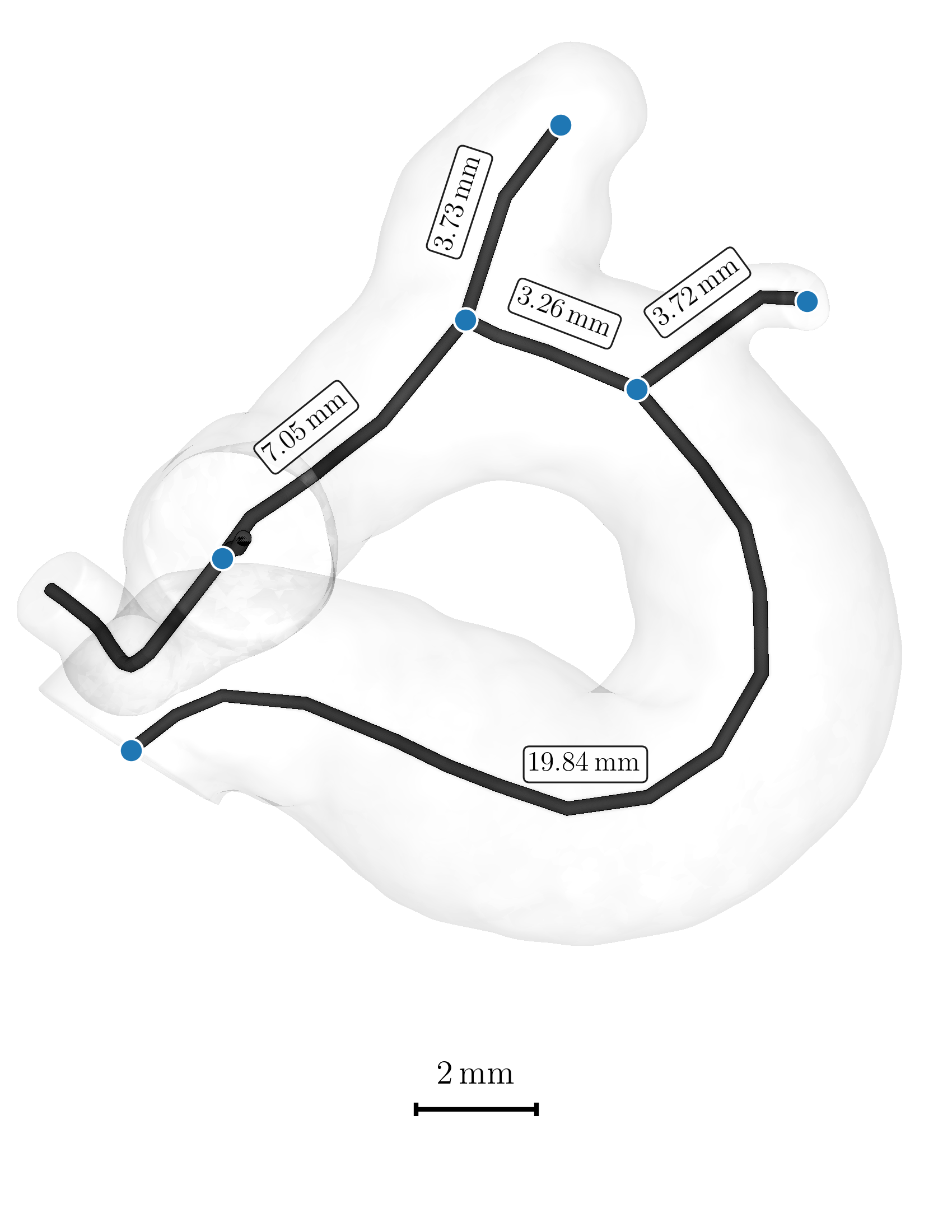}\caption{~}
    \label{subfig:pat-spec-network}
  \end{subfigure}
  \begin{subfigure}[b]{0.45\textwidth}
    \centering
    \includegraphics[
      width=\linewidth,
      trim=0cm 0cm 0cm 0cm,
      clip
    ]{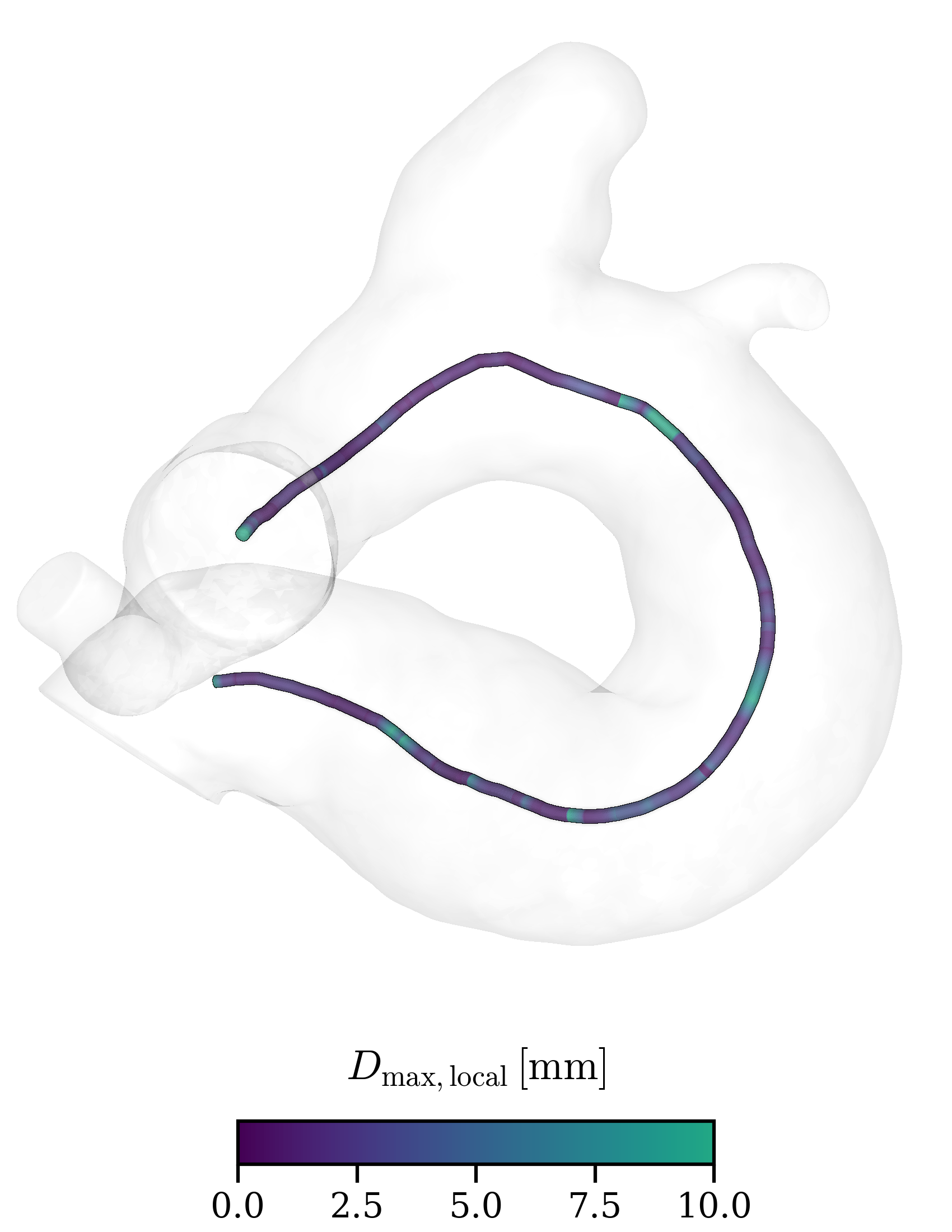}\caption{~}
    \label{subfig:pat-spec-centerline-unoptimized}
  \end{subfigure}
  \begin{subfigure}[b]{0.45\textwidth}
    \centering
    \includegraphics[
      width=\linewidth,
      trim=0cm 0cm 0cm 0cm,
      clip
    ]{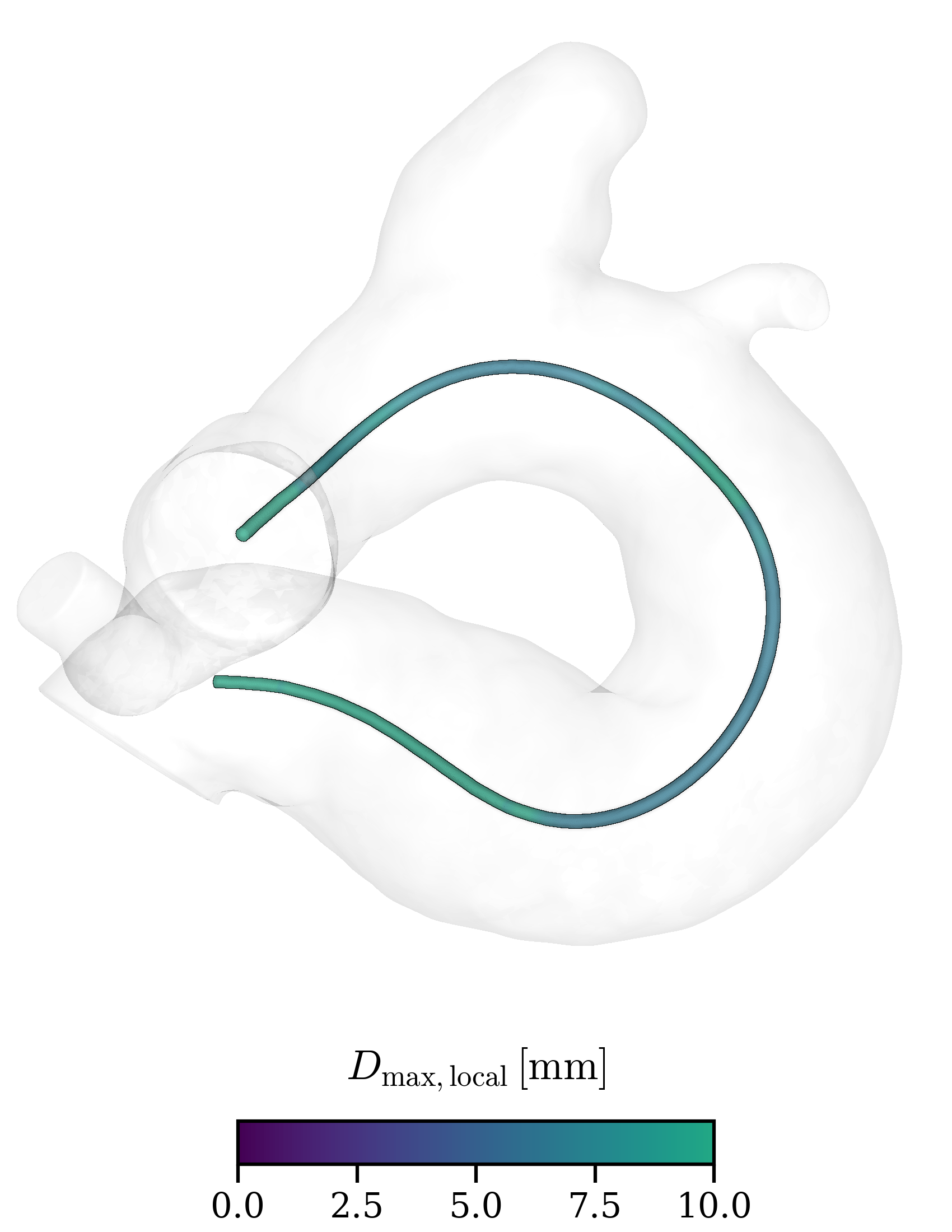}\caption{~}
    \label{subfig:pat-spec-centerline-optimized}
  \end{subfigure}

  \caption{Overview of different centerline networks.
    The~\cref{fig:diameter-along-pat-spec} shows the changing diameter along the extracted centerline of the parent artery.
    In~\cref{subfig:pat-spec-network} the extracted centerline network visualizes
    the length of each branch segment, neglecting the two segments after the bifurcation.
    The end points of each branch segment are highlighted by blue dots.
    By comparing~\cref{subfig:pat-spec-centerline-unoptimized} with \cref{subfig:pat-spec-centerline-optimized},
    the limitations of the extracted centerline due to the maximal possible expanded diameter can be seen.
    Within~\cref{subfig:pat-spec-centerline-optimized} the initial centerline is adjusted to provide a smoother path, allowing for a
    bigger expanded, local diameter.}
  \label{fig:centerline-optimization-result}
\end{figure*}

As a final example, the previously
introduced methodology is applied to a patient-specific case as a proof of concept.
This case is of particular interest since it presents relevant challenges for the virtual deployment of
an~\gls{ac:FD}. The patient was a 65-year-old woman without relevant pre-existing
conditions or vascular risk factors. An unruptured, wide-necked saccular~\gls{ac:CA}
was located in the left internal carotid artery. The patient-specific vascular geometry
was reconstructed from three-dimensional rotational angiography data as shown
in~\cref{fig:pat-spec-angio} and its reconstruction is visualized
in~\cref{fig:pat-spec-computational-domain}. From a treatment perspective, stand-alone
coiling was considered unsuitable because of the wide-necked aneurysm configuration.
Although stent-assisted coiling represented a possible alternative, treatment with
an~\gls{ac:FD} was expected to provide a more favorable outcome given the location and
morphology of the aneurysm. This treatment decision additionally accounted for the
patient’s preference to avoid open surgical treatment.
In the present case, the identification of suitable landing zones is particularly
challenging. At the distal landing zone, a vessel bifurcation is located close to the
intended distal end of the device, as shown
in~\cref{fig:pat-spec-computational-domain}. During the clinical intervention,
the~\gls{ac:FD} was deployed across the bifurcation, thereby intentionally covering the
origin of the branch vessel. Despite the flow-diverting effect, the covered branch
remains perfused, see~\cref{subfig:pat-spec-angio-c}. The proximal end position depends
on the deployed device length and its conformation to the vessel geometry. Since the
deployed device length depends on the vessel diameter, and the vessel diameter
increases from the distal to the proximal landing zone, as shown
in~\cref{fig:diameter-along-pat-spec}, the proximal end position is difficult to
predict. Furthermore, the centerline curvature varies considerably,
see~\cref{subfig:pat-spec-centerline-unoptimized}, which locally limits the admissible
device diameter according to~\cref{eq:definition_dmax}. Within zones of high curvature,
the device may not align well with the arterial wall, such that malapposition or
braiding defects may occur~\cite{OrtegaGutierrez2023}. These factors make the present
case complex from both a medical and a mechanical perspective. Selecting an
appropriate~\gls{ac:FD} and deploying it such that it provides sufficient neck coverage
and adequate wall apposition at both landing zones is therefore challenging.


In the clinical intervention, a Surpass Elite~\gls{ac:FD} (Stryker
Neurovascular)~\cite{surpasselite} with $\dfd=\qty{4.5}{\milli\meter}$
and~$\lfd=\qty{12}{\milli\meter}$ was deployed across the bifurcation, thereby covering
the origin of the branch vessel. The virtual deployment instead investigates an
alternative strategy, in which the distal end is placed as close as possible to, but
before, the bifurcation, so that the origin of the branch vessel remains uncovered.
This positioning should provide sufficient wall apposition while ensuring complete
coverage of the aneurysm neck. With this distal position, a device of the clinically
used length would end in a segment of high vessel curvature, which is unfavorable as a
proximal landing zone~\cite{OrtegaGutierrez2023}. Therefore, a longer device
with~$\lfd=\qty{16}{\milli\meter}$ is considered, such that the proximal end reaches a
less curved vessel segment. Since the material and braid parameters of the clinically
used device are not publicly available, a generic~\gls{ac:FD} with a diameter
of~$\dfd=\qty{4.5}{\milli\meter}$,~$\nwire=48$ wires, a wire diameter
of~$\dfdwire=\qty{0.03}{\milli\meter}$, and a braiding angle
of~$\fdbraidingangle=\qty{140}{\degree}$ is assumed. For the wires, a Young's modulus
of~$\beamyoungsmod=\qty{60}{\giga\pascal}$ and a shear modulus
of~$\beamshearsmod=\qty{30}{\giga\pascal}$ are assumed. The~\gls{ac:FD} is generated
based on the parametric description introduced in~\cref{sec:fd-model}, and each wire is
discretized with~$500$ beam elements.

The geometry of the \gls{ac:CA} is segmented and reconstructed with an artificial wall
thickness of~$\qty{0.2}{\milli\meter}$ by using the previously described approach
from~\cref{sec:preprocessing}. The final discretization consists of~$\num{121728}$
hexahedral elements. The centerline of the parent artery and its diameter,
see~\cref{fig:diameter-along-pat-spec}, were extracted from the centerline network
in~\cref{subfig:pat-spec-network}, which additionally indicates the length of each
segment. The final deployment path was optimized as outlined
in~\cref{sec:optimized-centerline} for a compressed diameter
of~$\dcompressed=\qty{2.5}{\milli\meter}$ and an expanded diameter
of~$\ddecompressed=\qty{6.0}{\milli\meter}$ of the~\gls{ac:MC}, and the differences
between the unoptimized centerline and the final deployment path are shown
in~\cref{subfig:pat-spec-centerline-unoptimized,subfig:pat-spec-centerline-optimized}.
Regarding the contact parameters, the penalty parameters for point and line contact are
gradually increased with the load-step parameter~$\loadstepparameter$ up to final values
of~$\btbpointpenalty=\num{10000}$ and~$\btblinepenalty=\num{40000}$, respectively, which
ensures that the contact problem can be solved in an algorithmically robust manner
during the virtual deployment.


The transition angles between the point and line contact formulation are selected
as~$\contactangleone = \qty{20}{\degree}$ and~$\contactangletwo = \qty{30}{\degree}$
and the angular tolerance for the beam segmentation is defined
by~$\segmentationangletol\leq \qty{1}{\degree}$. The~\gls{ac:MC} has a
length~$\lmcat=\qty{50}{\milli\meter}$, which is compressed using the
coefficients~$\logisticsteepness = 12.5$,~$\loadstepshift = 0.1$
and~$\logisticaxialrate=\qty{0.14097}{\per\milli\meter}$ from an initial inner diameter
of~$\dmcatzero=\qty{6.0}{\milli\meter}$ and thickness
of~$\mcatthickness=\qty{0.1}{\milli\meter}$ to a compressed diameter
of~$\dmcatone=\qty{2.5}{\milli\meter}$. All remaining boundary conditions, pressures,
and the prestressing are identical to~\cref{sec:aneurysm-behavior}.
\begin{figure*}
  \centering
  \begin{minipage}[b]{0.45\textwidth}
    \centering
    \includegraphics[width=\linewidth,trim=10cm 10cm 10cm 8cm,clip]{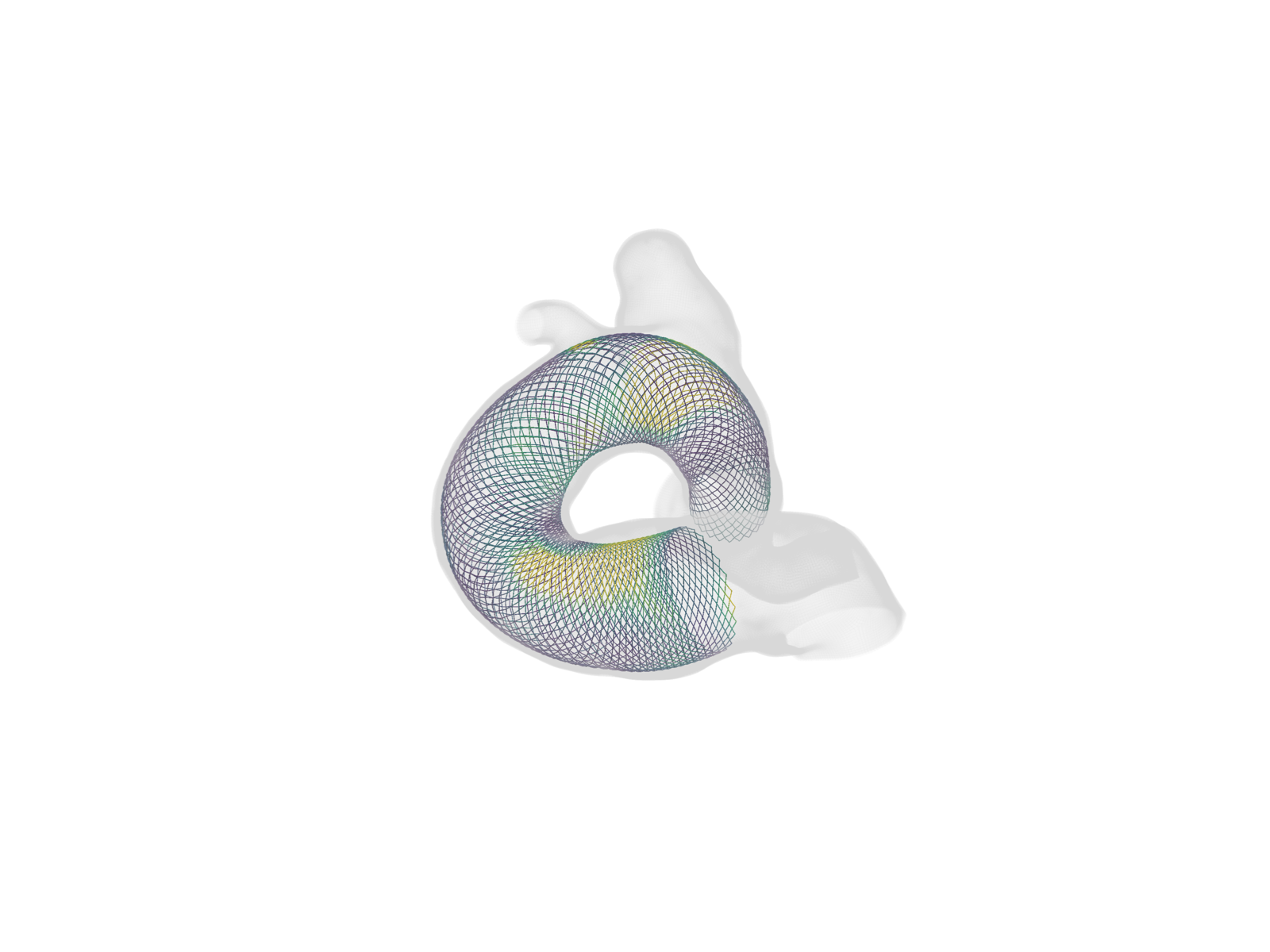}
  \end{minipage}
  \begin{minipage}[b]{0.45\textwidth}
    \centering
    \includegraphics[width=\linewidth,trim=10cm 10cm 10cm 8cm,clip]{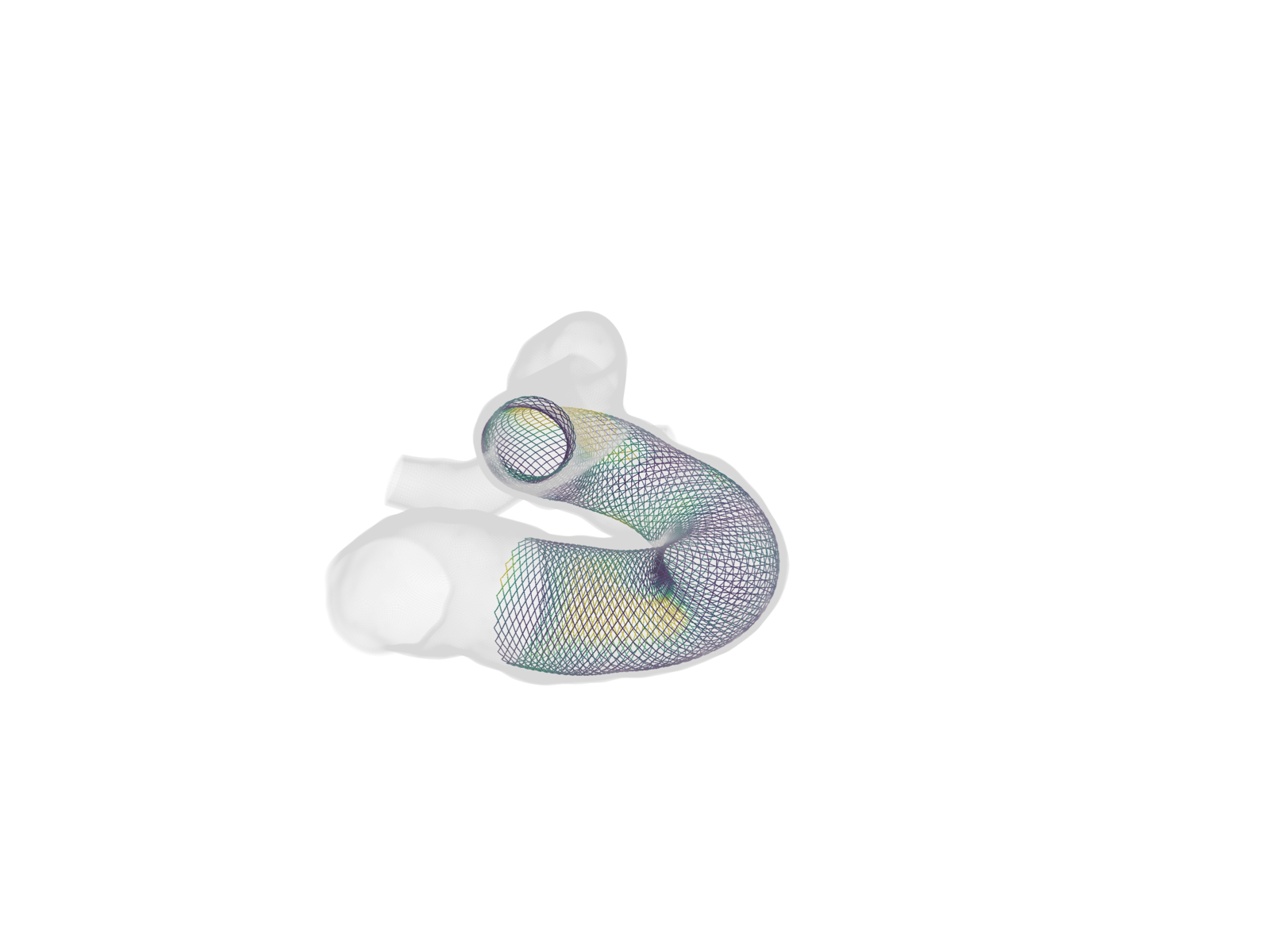}
  \end{minipage}
  \begin{minipage}[b]{0.45\textwidth}
    \centering
    \includegraphics[width=\linewidth,trim=10cm 10cm 10cm 8cm,clip]{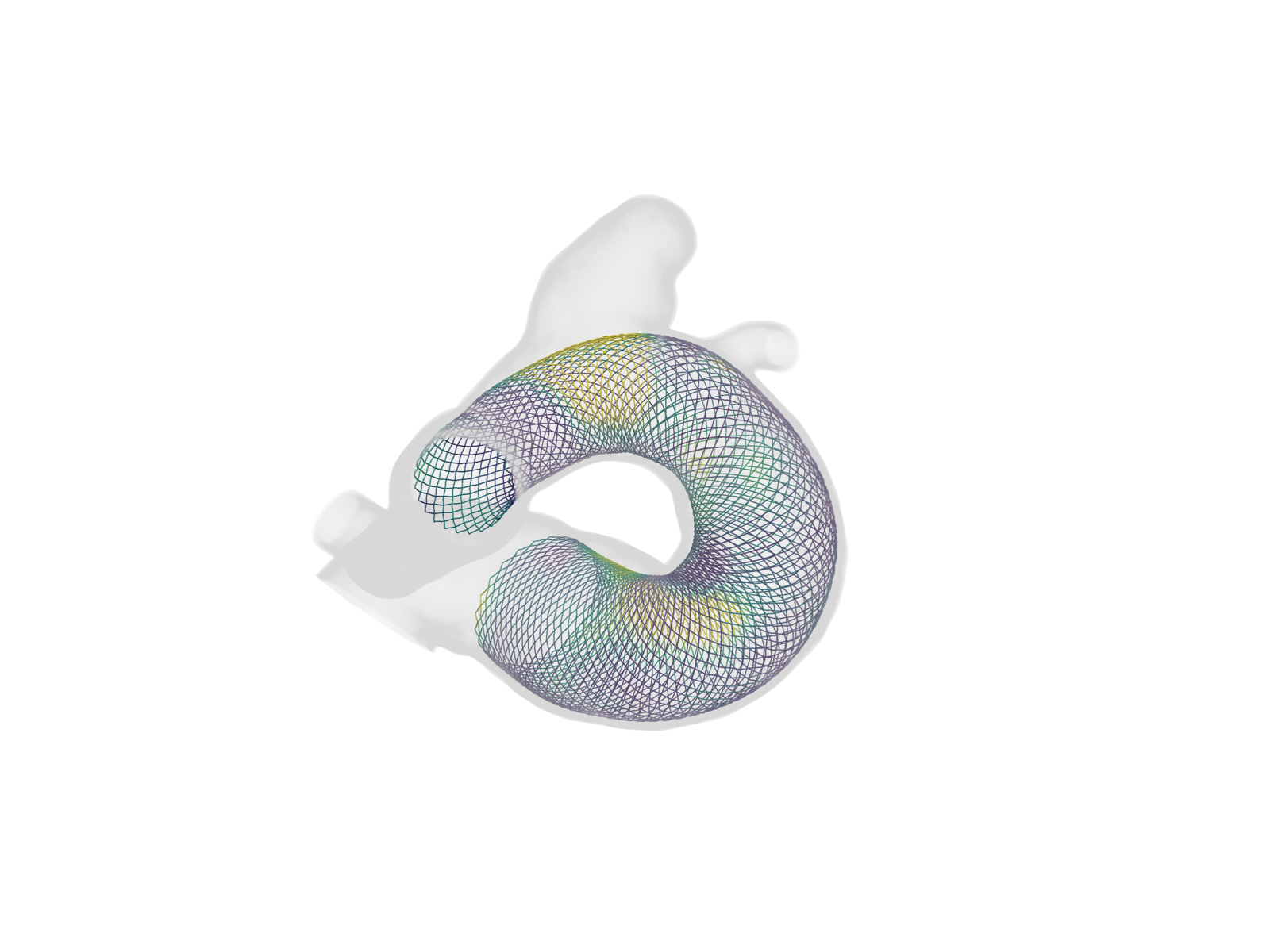}
  \end{minipage}
  \begin{minipage}[b]{0.055\textwidth}
    \centering
    \includegraphics[width=\textwidth]{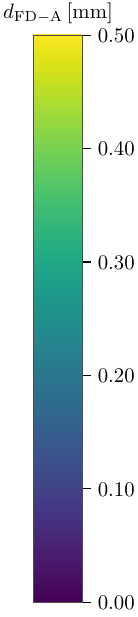}
  \end{minipage}
  \caption{Resulting gap~$\distancefdaneurysm$ between the~\gls{ac:CA} and the~\gls{ac:FD}.}\label{fig:patient-specific-gap}
\end{figure*}

As shown in~\cref{fig:patient-specific-gap}, the~\gls{ac:FD} conforms well to the
vessel wall, apart from the expected gap at the ostium of the~\gls{ac:CA}. At the
distal landing zone, the device is in full contact with the wall and is compressed by
the decreasing vessel diameter between the aneurysm ostium and the bifurcation. Towards
the proximal end, however, a pronounced malapposition occurs, which reflects a common
problem in clinical practice~\cite{Rothe2026}. Since the vessel diameter increases from
the distal to the proximal landing zone, see~\cref{fig:diameter-along-pat-spec},
the~\gls{ac:FD} is strongly oversized distally but only marginally oversized
proximally. Combined with the local vessel curvature, the device therefore does not
establish full contact at the inner side of the bend near its proximal end. Together
with the blood flow, such an incompletely apposed device end may promote
fishmouthing~\cite{Rothe2026}.


\begin{figure*}
  \centering
  \begin{minipage}[b]{0.45\textwidth}
    \centering
    \includegraphics[width=\linewidth,trim=10cm 1cm 3cm 1cm,clip]{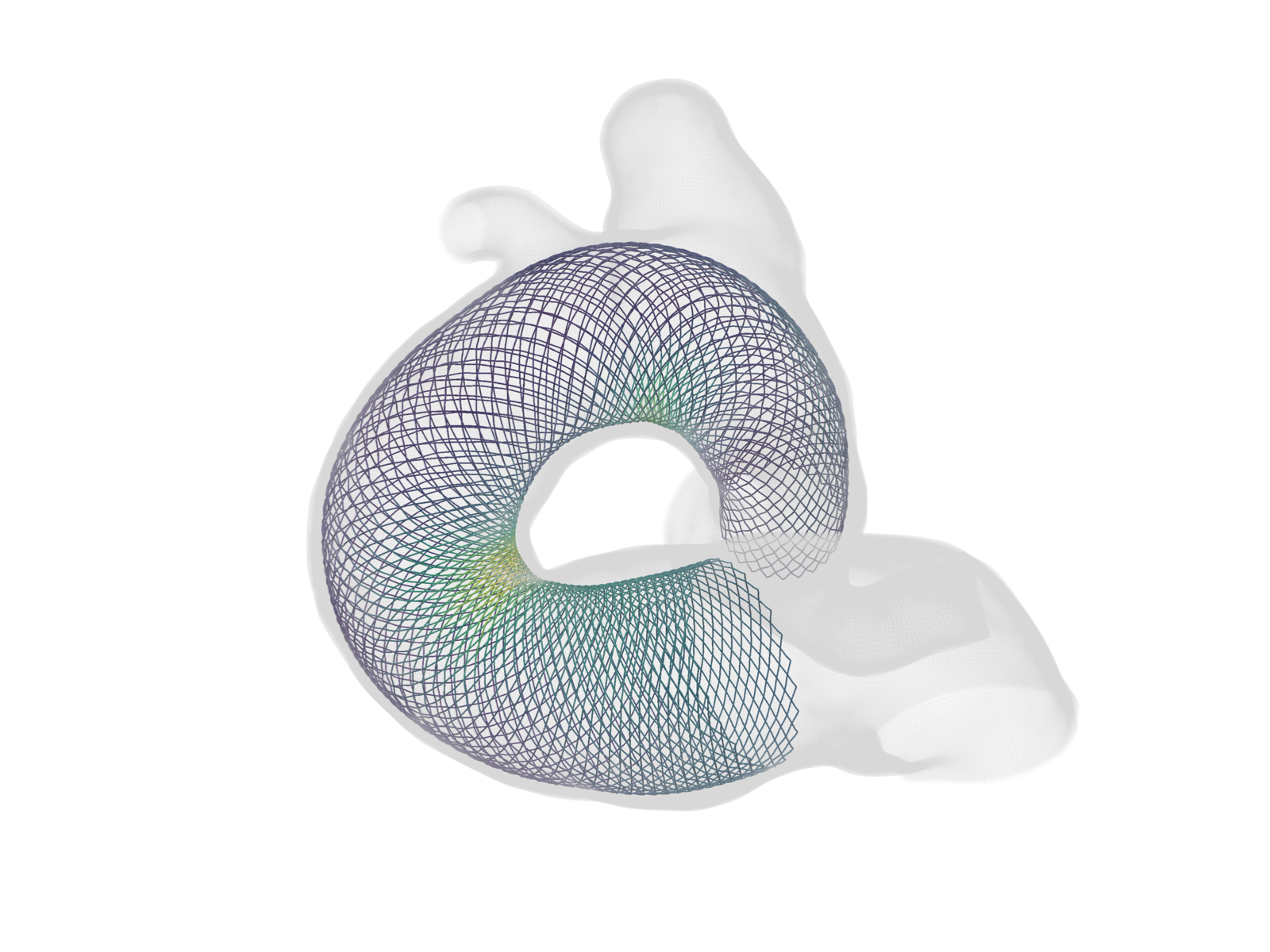}
  \end{minipage}
  \begin{minipage}[b]{0.45\textwidth}
    \centering
    \includegraphics[width=\linewidth,trim=1cm 2cm 10cm 2cm,clip]{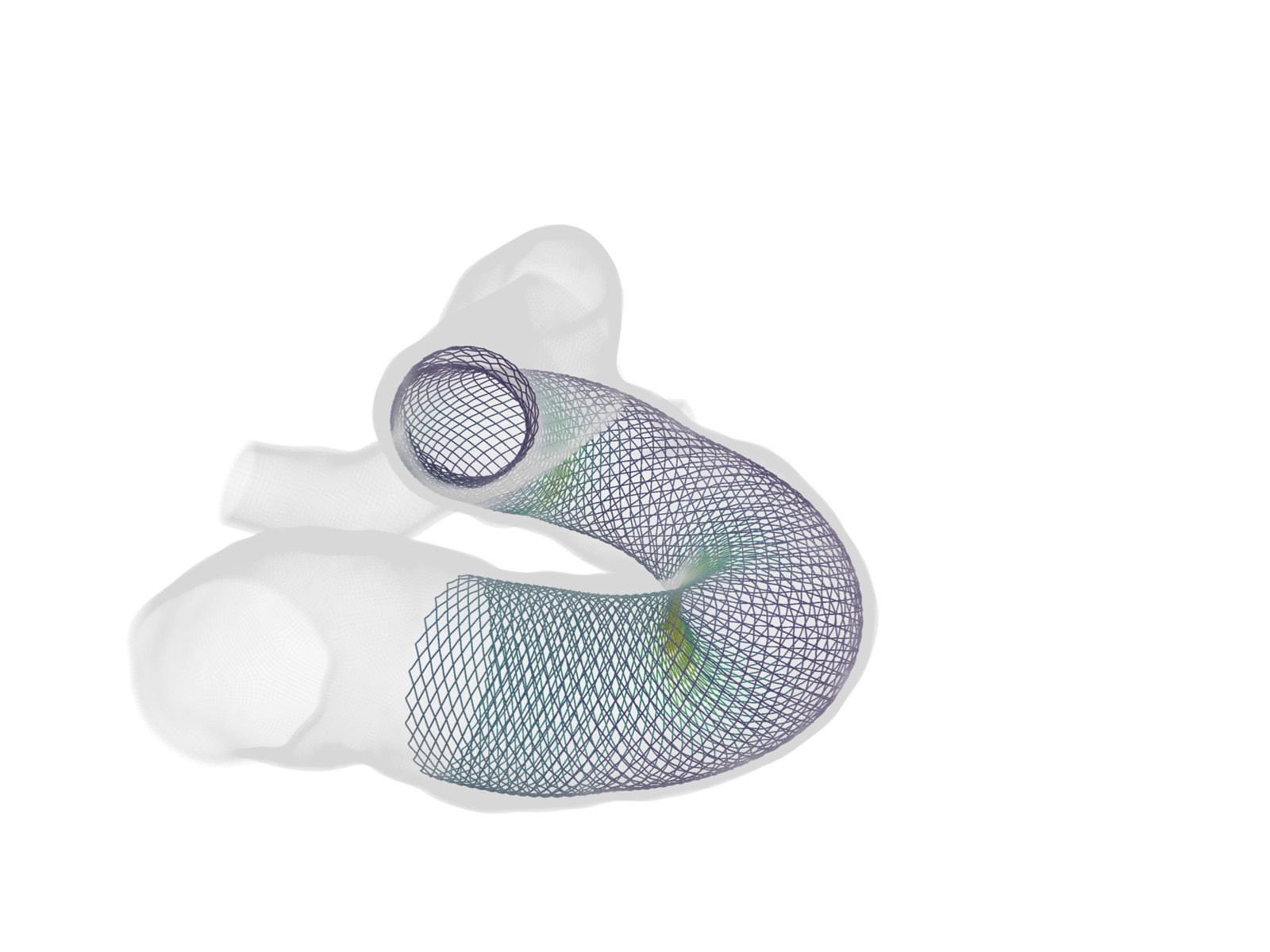}
  \end{minipage}
  \begin{minipage}[b]{0.45\textwidth}
    \centering
    \includegraphics[width=\linewidth,trim=0cm 1cm 4cm 1cm,clip]{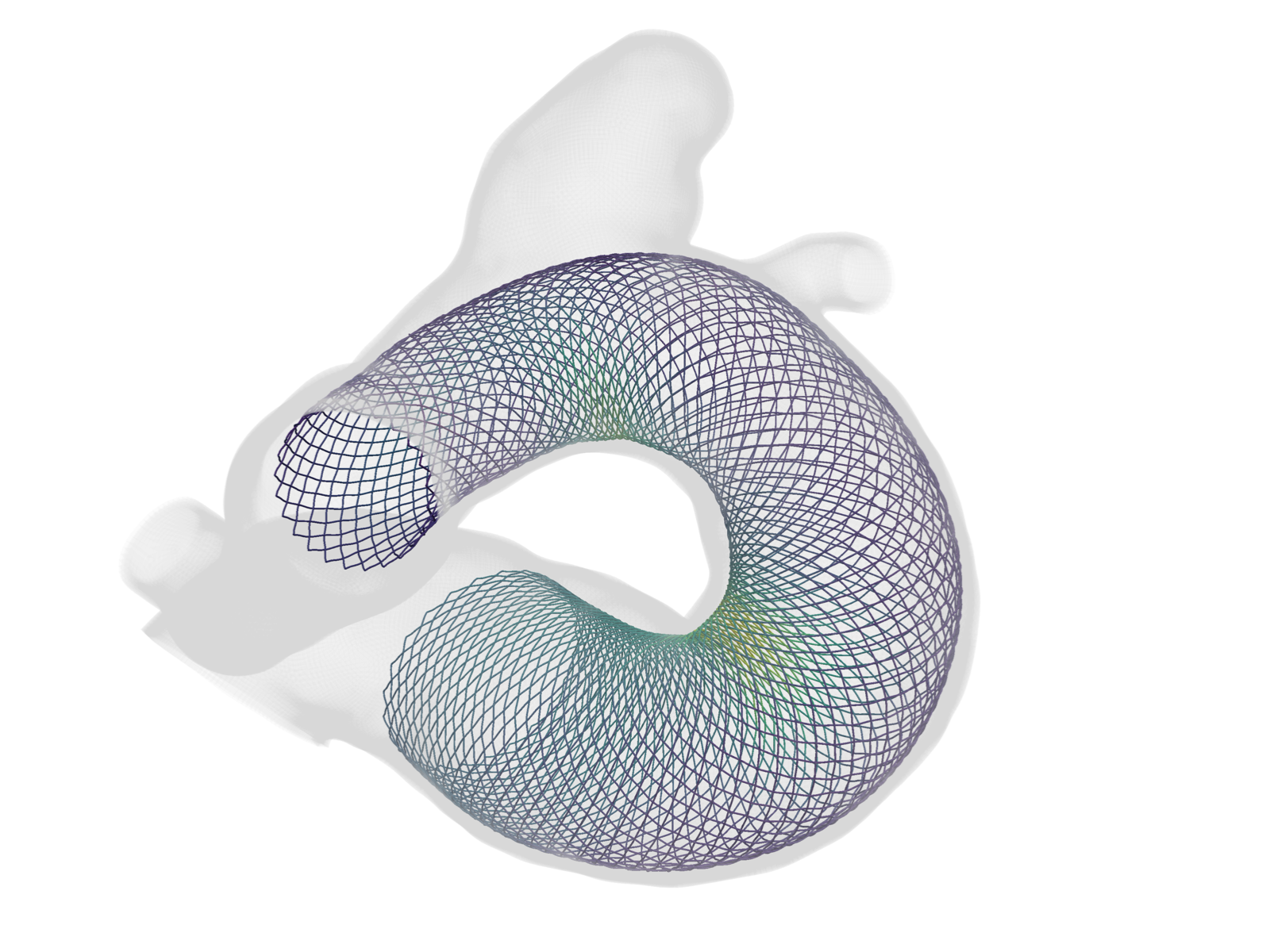}
  \end{minipage}
  \begin{minipage}[b]{0.45\textwidth}
    \centering
    \includegraphics[width=\linewidth,trim=0cm 1cm 4cm 1cm,clip]{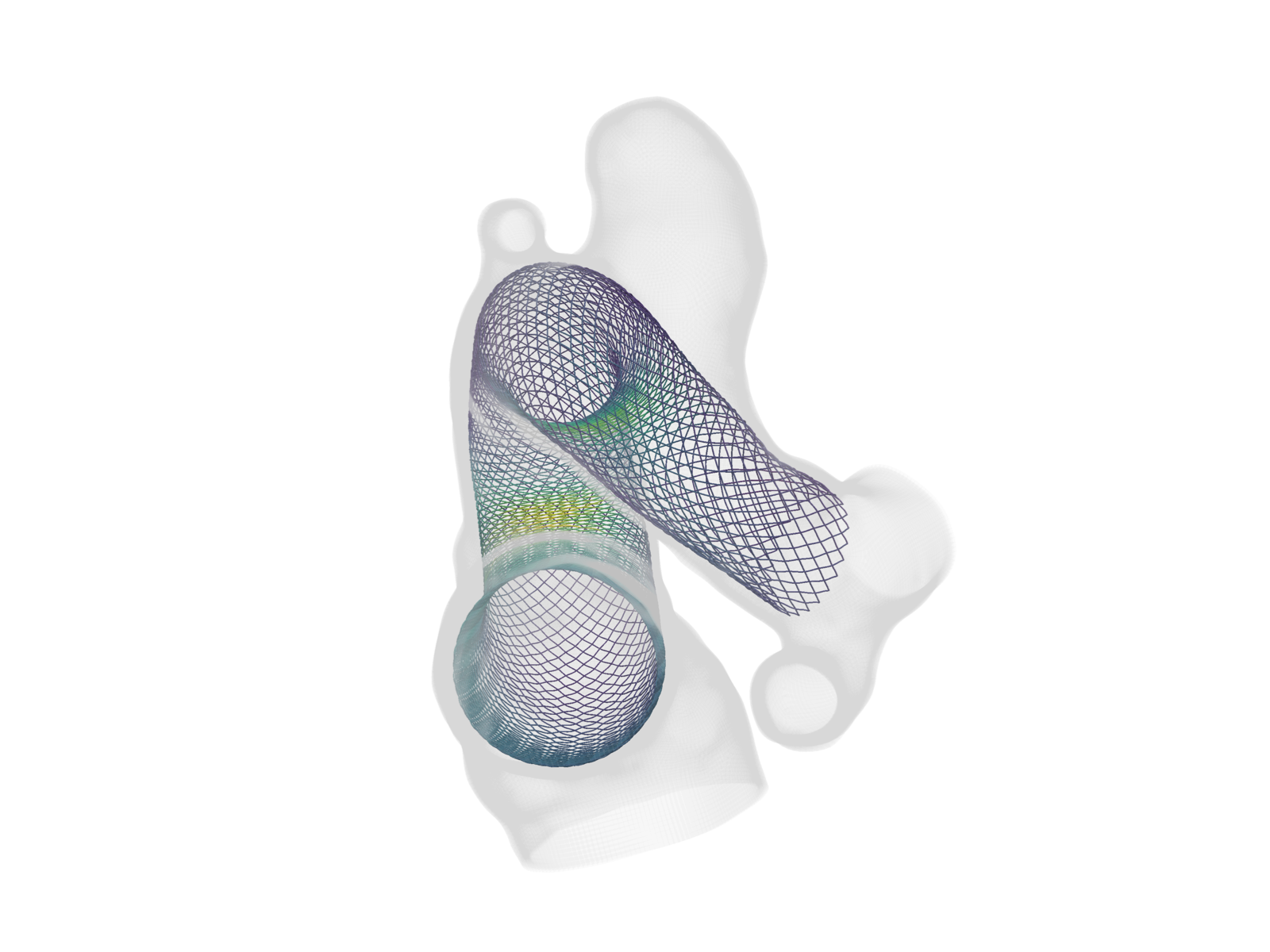}
  \end{minipage}
  \begin{minipage}[b]{0.055\textwidth}
    \centering
    \includegraphics[width=\textwidth]{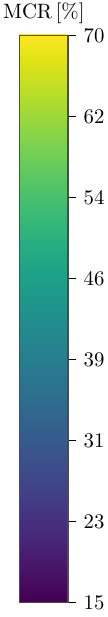}
  \end{minipage}
  \caption{Overview of the obtained results for the~\gls{ac:MCR} of the~\gls{ac:FD} in four different views.}  \label{fig:patient-specific-mcr}
\end{figure*}

\begin{figure*}
  \begin{subfigure}[b]{0.40\textwidth}
    \centering
    \includegraphics[width=\linewidth,trim=0cm 0cm 0cm 0cm,clip]{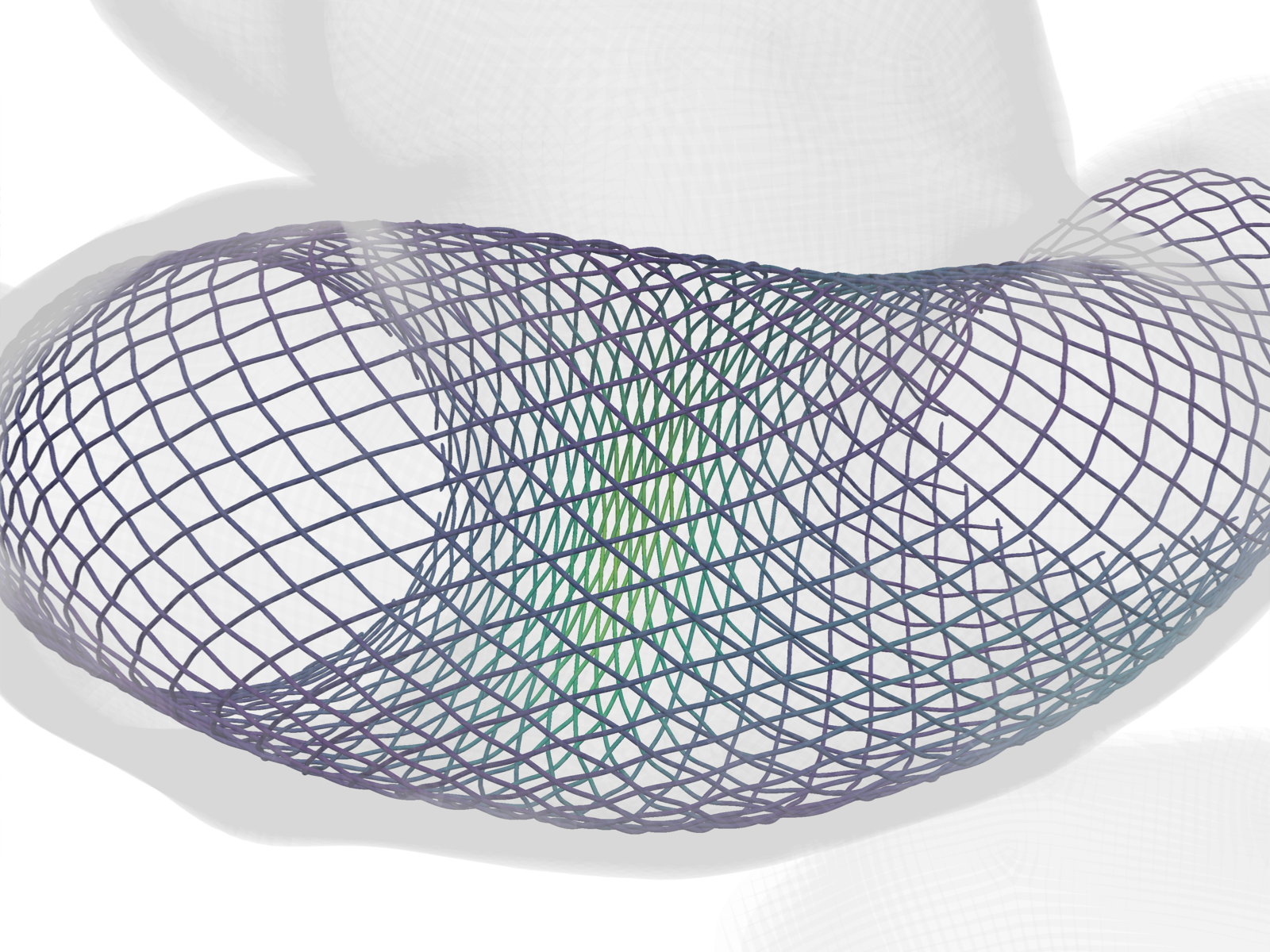}
    \caption{~} \label{subfig:mcr-aneurysm-top}
  \end{subfigure}  \hspace{2em}
  \begin{subfigure}[b]{0.35\textwidth}
    \centering
    \includegraphics[width=\linewidth,trim=0cm 0cm 0cm 0cm,clip]{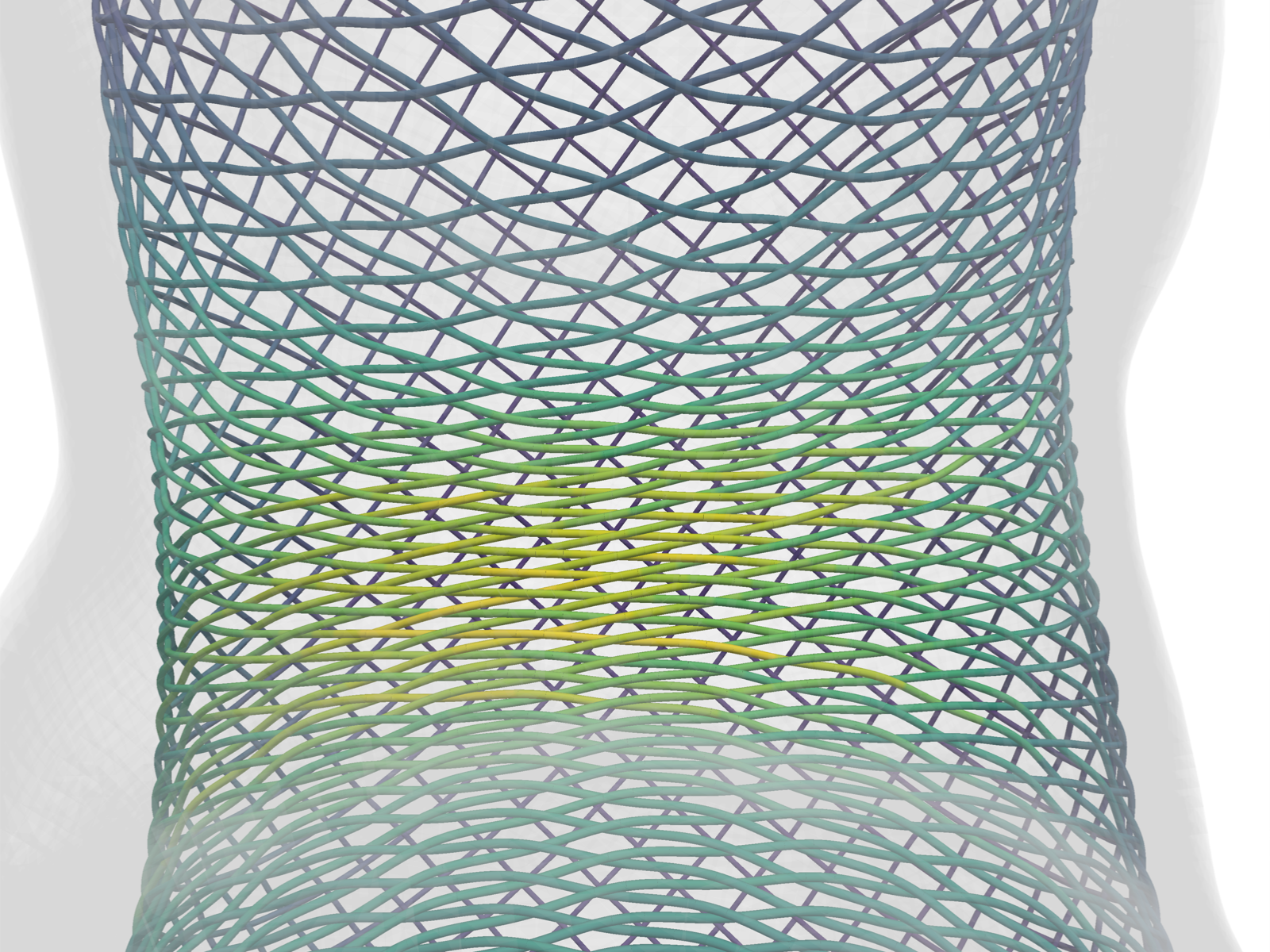}
    \caption{~} \label{subfig:mcr-parent-artery-curvature}
  \end{subfigure} \hspace{3em}
  \begin{subfigure}[b]{0.055\textwidth}
    \centering
    \includegraphics[width=\textwidth]{pictures2/pat-spec/simulation_fine_longer_r2_D4p50_alpha70_L_16.0/scalar-fields/simulation_step_5/all_fibers_mcr_time_3.993200_aneurysm_detail_view_lin_colorbar.pdf}
  \end{subfigure}
  \caption{Detailed view of the deformed \gls{ac:FD} including the~\gls{ac:MCR}. The two detailed views highlight the wires resulting in a high~\gls{ac:MCR}.
    The view in~\cref{subfig:mcr-aneurysm-top} shows the device from
    the aneurysm towards the ostium, where the lower part of the \gls{ac:FD} is not visualized.
    The~\cref{subfig:mcr-parent-artery-curvature} shows the deformed \gls{ac:FD} in the parent artery located
    at the highest curvature between the aneurysm and the distal end.}\label{fig:mcr-detail}
\end{figure*}

The deployed device length along the deployment path amounts
to~$\qty{24.53}{\milli\meter}$. The~\gls{ac:MCR} distribution is shown
in~\cref{fig:patient-specific-mcr}. While the median~\gls{ac:MCR}
is~$\qty{22.2}{\percent}$, it increases considerably in two zones where the~\gls{ac:FD}
is strongly compressed. The first zone is located at the inner side of the parent
artery close to the aneurysm, see~\cref{subfig:mcr-aneurysm-top}, where
the~\gls{ac:MCR} reaches approximately~$\qty{60}{\percent}$. In contrast, the wires
spanning the ostium of the~\gls{ac:CA} exhibit a lower~\gls{ac:MCR}. These wires are of
particular interest, since they mainly redirect the blood flow away from the aneurysm
sac.

The second zone is located in the strongly curved segment between the aneurysm and the
distal end of the~\gls{ac:FD}, see~\cref{subfig:mcr-parent-artery-curvature}. Here, the
wires are packed tightly and become nearly parallel, which results in high~\gls{ac:MCR}
values and in line contact between the wires. Such configurations are challenging from
a computational contact perspective and are robustly resolved by the~\gls{ac:abc}
formulation, which consistently captures the transition from point to line contact.

\begin{figure*}
  \centering
  \begin{subfigure}[b]{0.45\textwidth}
    \centering
    \includegraphics[width=\linewidth,trim=10cm 10cm 10cm 5cm,clip]{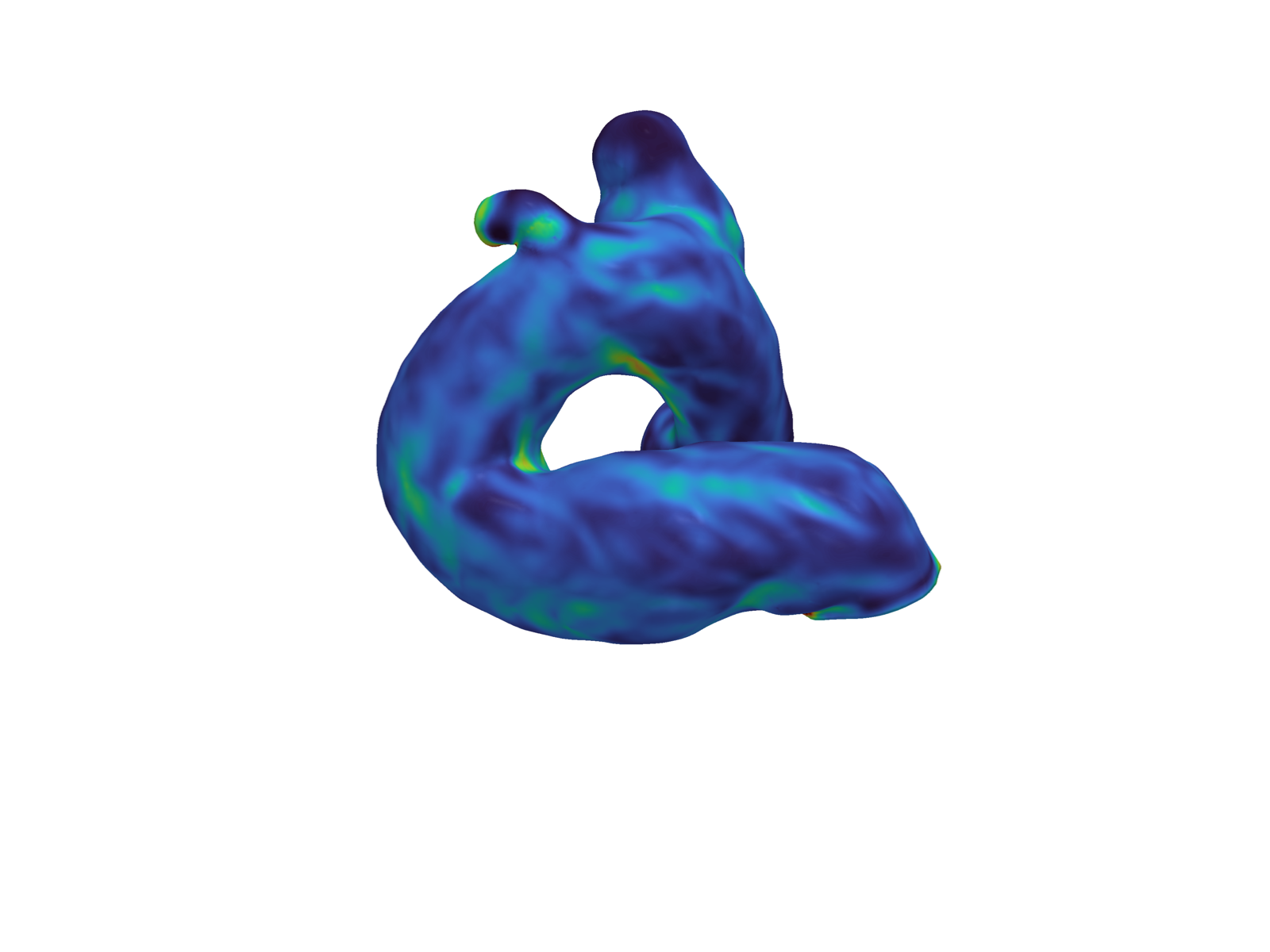}
    \caption{Back view} \label{fig:patient-specific-stress-fields-back}
  \end{subfigure}
  \hfill
  \begin{subfigure}[b]{0.45\textwidth}
    \centering
    \includegraphics[width=\linewidth,trim=10cm 10cm 10cm 5cm,clip]{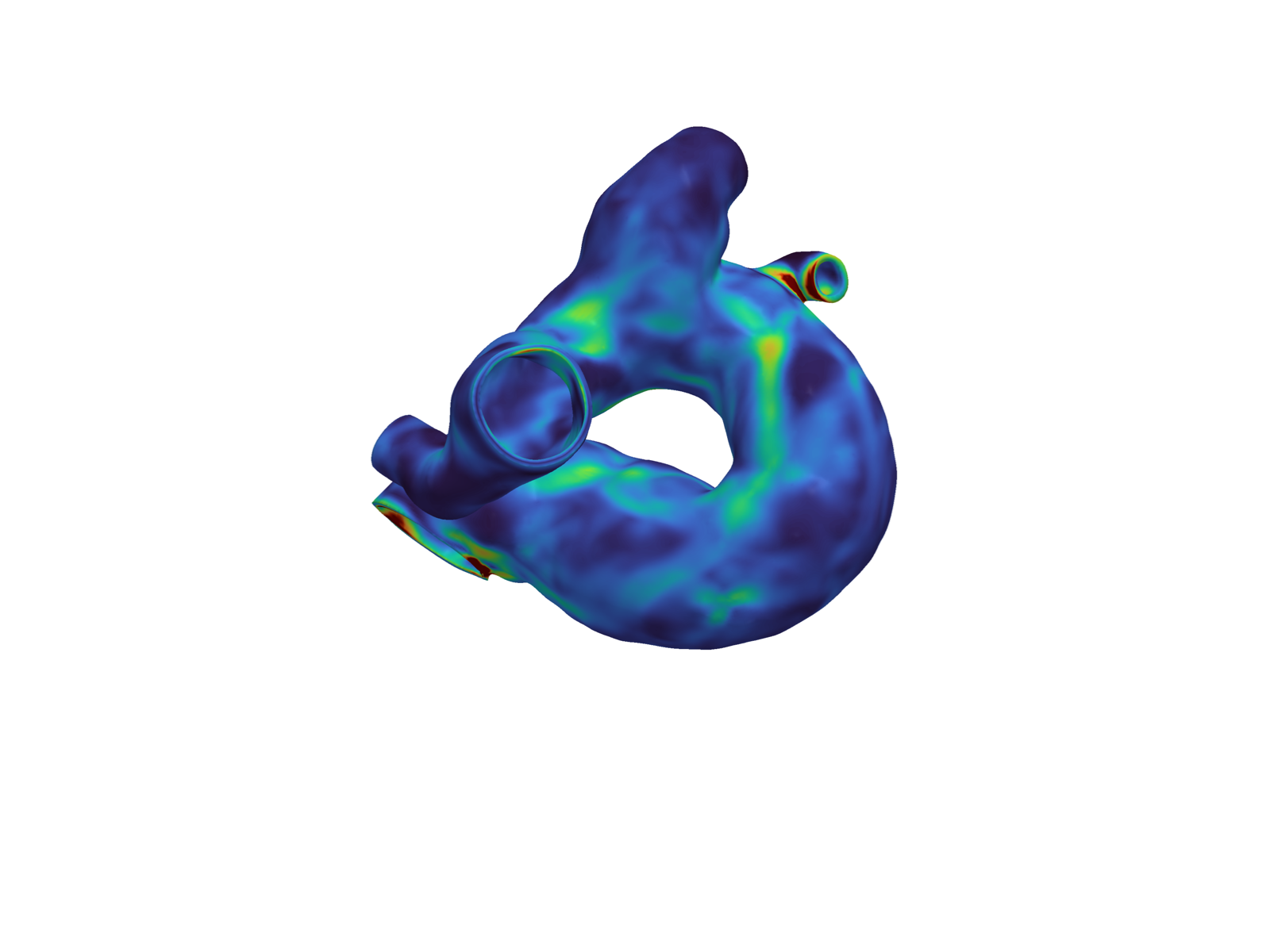}
    \caption{Front view} \label{fig:patient-specific-stress-fields-front}
  \end{subfigure}
  \hfill
  \begin{subfigure}[b]{0.06\textwidth}
    \centering
    \includegraphics[width=\textwidth,trim=0cm 0cm 0cm 0cm,clip]{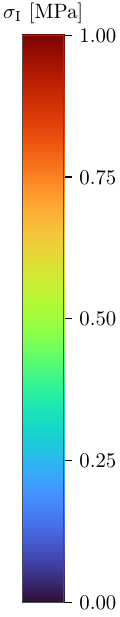}
    \caption*{~}
  \end{subfigure}
  \caption{Maximum principal Cauchy stress~$\cauchystress_I$ in the arterial wall after
    the deployment of the~\gls{ac:FD}.}
  \label{fig:patient-specific-stress-fields}
\end{figure*}

Finally, the resulting maximum principal Cauchy stress~$\cauchystress_I$ within the
arterial wall is shown in~\cref{fig:patient-specific-stress-fields}. In large parts of
the parent artery,~$\cauchystress_I$ remains below
approximately~$\qty{0.4}{\mega\pascal}$, which lies within a reasonable
range~\cite{demeerssemanExperimentalInvestigationMicrostructure2026}. Local peaks of up
to approximately~$\qty{0.8}{\mega\pascal}$ occur along the inner side of the strongly
curved segment and at transitions between vessel segments, whereas the aneurysm sac
exhibits comparatively low stresses. These peaks are already present in the prestressed
state before deployment. Excluding the prescribed arterial ends, the deployment
increases~$\cauchystress_I$ by only~\qty{0.006}{\mega\pascal} on average, and the
largest increase of~\qty{0.46}{\mega\pascal} is confined to individual wire contact
points. In conclusion, for the presented modeling approach, the wall stress seems to be
mainly governed by the prescribed blood pressure in combination with the vessel
geometry, and the~\gls{ac:FD} may cause local stress increases due to contact.

In summary, the patient-specific case demonstrates that the framework provides
clinically relevant information on the device--vessel conformability, the
local~\gls{ac:MCR}, and the arterial-wall stress, which may also serve as a basis for
subsequent hemodynamic analyses of the aneurysm and the deployed~\gls{ac:FD}.

\section{Conclusion}\label{sec:conclusion}
\glsresetall
This work presented a virtual deployment strategy based on fully resolved mechanics for
braided~\glspl{ac:FD} in~\glspl{ac:CA}.
The approach comprises all steps from the reconstruction of the vascular wall and its
centerline from medical images to the generation, mechanical deployment, and
post-processing of an explicitly braided~\gls{ac:FD}. In contrast to purely geometrical
approaches and models with simplified mechanics or rigid vessel walls, the strategy
resolves the individual wires and their interaction with the vessel. Each wire is
represented by geometrically exact Simo--Reissner beam elements, the all-angle
beam-to-beam contact formulation captures the interactions between neighboring wires,
including the transition from point to line contact, and beam-to-solid contact
couples the device to a deformable, prestressed arterial wall. These components are
complemented by a newly developed placement procedure based on a prescribed Cosserat
curve for the~\gls{ac:MC}, which translates the clinical intervention into a
kinematically consistent sequence of compression, placement along the deployment path,
and radial expansion. The procedure is made applicable to strongly curved vessels by a
centerline optimization that ensures geometrically admissible deployment paths. The methodological contribution lies in the
combination of all components within one consistent framework, which enables the
coupled analysis of the deployed device and the vessel in patient-specific geometries.

The approach was assessed and demonstrated in three examples of increasing complexity.
First, in a toroidal bending scenario, the variation of the pitch angle along the
curved centerline showed good quantitative agreement with established geometrical and
experimental reference results. This confirms that the deployment strategy, in
combination with the~\gls{ac:FD} model, captures the essential geometric changes of the
braid during bending.

Second, a parameter study in an aneurysm geometry demonstrated that the framework
resolves device-specific effects. At fixed initial length and landing zone, larger
nominal diameters and larger initial braiding angles both increased the deployed
length. Larger nominal diameters additionally led to larger local device--vessel gaps,
whereas larger braiding angles increased the local~\gls{ac:MCR} along the inner vessel
curvature. While the median~\gls{ac:MCR} remained within a plausible range for all
configurations, its local maximum varied considerably, which highlights the relevance
of spatially resolved evaluations for device selection.

Finally, the approach was applied to a patient-specific aneurysm. The~\gls{ac:FD}
conformed well to the vessel wall over most of its length, whereas the increasing
vessel diameter towards the proximal landing zone, combined with the local curvature,
led to a malapposition at the proximal device end that may promote fishmouthing. In
addition, the simulation revealed localized zones of high~\gls{ac:MCR} where the wires
are tightly packed, while the arterial-wall stresses remained within a reasonable range
for the parent artery. In particular, the device--vessel gaps and the wall stresses are
not accessible to purely geometrical approaches.

By deliberately omitting friction, the contact interactions associated with the
physical release, and the operator-dependent push--pull maneuver, the present
deployment strategy yields a reproducible, operator-independent reference state, which
enables the comparison of different devices under identical conditions. Future work
should include the incorporation of push--pull maneuvers and friction, the
investigation of a broader range of aneurysm and vessel morphologies, as well as the
quantification and reduction of the uncertainties involved in the process, for instance
regarding the constitutive behavior of the vessel wall. In addition, a quantitative
validation against post-interventional imaging and phantom experiments would allow the
predictive accuracy for individual patients to be assessed. Nevertheless, the presented
combination of fully resolved device--vessel mechanics and application-oriented
post-processing establishes a methodological foundation for the systematic comparison
of devices and for future patient-specific virtual treatment planning.

\bibliographystyle{abbrv}   
\bibliography{bibliography,bibliographypaper2}           

\begin{thebibliography}{100}

\bibitem{4C}
4C.
\newblock 4{C}: A {C}omprehensive {M}ultiphysics {S}imulation {F}ramework.
\newblock \url{https://www.4c-multiphysics.org}, 2026.
\newblock Accessed: 2026-10-01.

\bibitem{ABRAHAM2016901}
M.~K. Abraham and W.-T.~W. Chang.
\newblock Subarachnoid hemorrhage.
\newblock {\em Emergency Medicine Clinics of North America}, 34(4):901--916,
  2016.
\newblock Neurologic Emergencies.

\bibitem{aguirreImplicit3DCorotational2020}
M.~Aguirre and S.~Avril.
\newblock An implicit {3D} corotational formulation for frictional contact
  dynamics of beams against rigid surfaces using discrete signed distance
  fields.
\newblock {\em Computer Methods in Applied Mechanics and Engineering},
  371:113275, Nov. 2020.

\bibitem{Alderazi2014}
Y.~J. Alderazi, D.~Shastri, T.~Kass-Hout, C.~J. Prestigiacomo, and C.~D.
  Gandhi.
\newblock Flow diverters for intracranial aneurysms.
\newblock {\em Stroke Research and Treatment}, 2014(1):415653, 2014.

\bibitem{Antiga2008}
L.~Antiga, M.~Piccinelli, L.~Botti, B.~Ene-Iordache, A.~Remuzzi, and D.~A.
  Steinman.
\newblock An image-based modeling framework for patient-specific computational
  hemodynamics.
\newblock {\em Medical \& Biological Engineering \& Computing},
  46(11):1097--1112, Nov. 2008.

\bibitem{Antman2005fem}
S.~S. Antman.
\newblock {\em Nonlinear {Problems} of {Elasticity}}, volume 107 of {\em
  Applied {Mathematical} {Sciences}}.
\newblock Springer-Verlag, New York, 2005.

\bibitem{beppuComputationalFluidDynamics2020}
M.~Beppu, M.~Tsuji, F.~Ishida, M.~Shirakawa, H.~Suzuki, and S.~Yoshimura.
\newblock Computational {Fluid} {Dynamics} {Using} a {Porous} {Media} {Setting}
  {Predicts} {Outcome} after {Flow}-{Diverter} {Treatment}.
\newblock {\em American Journal of Neuroradiology}, 41(11):2107--2113, Nov.
  2020.

\bibitem{berg_virtual_2018}
P.~Berg, S.~Saalfeld, G.~Janiga, O.~Brina, N.~M. Cancelliere, P.~Machi, and
  V.~M. Pereira.
\newblock Virtual stenting of intracranial aneurysms: {A} pilot study for the
  prediction of treatment success based on hemodynamic simulations.
\newblock {\em The International Journal of Artificial Organs},
  41(11):698--705, Nov. 2018.

\bibitem{bernardiniDeploymentSelfexpandableStents2012}
A.~Bernardini, I.~Larrabide, L.~Petrini, G.~Pennati, E.~Flore, M.~Kim, and
  A.~F. Frangi.
\newblock Deployment of self-expandable stents in aneurysmatic cerebral
  vessels: comparison of different computational approaches for interventional
  planning.
\newblock {\em Computer Methods in Biomechanics and Biomedical Engineering},
  15(3):303--311, Mar. 2012.

\bibitem{queens}
J.~Biehler, J.~Nitzler, S.~Brandstaeter, M.~Dinkel, V.~Gravemeier, L.~J.
  Haeusel, G.~R. Rei, H.~Willmann, B.~Wirthl, and W.~A. Wall.
\newblock {QUEENS}: An open-source {Python} framework for solver-independent
  analyses of large-scale computational models, 2025.
\newblock Jonas Biehler, Jonas Nitzler, and Sebastian Brandstaeter contributed
  equally.

\bibitem{Bishop1975}
R.~L. Bishop.
\newblock There is more than one way to frame a curve.
\newblock {\em The American Mathematical Monthly}, 82(3):246--251, 1975.

\bibitem{bisighiniEndoBeamsjlJuliaFinite2022}
B.~Bisighini, M.~Aguirre, B.~Pierrat, D.~Perrin, and S.~Avril.
\newblock {EndoBeams}.jl: {A} {Julia} finite element package for
  beam-to-surface contact problems in cardiovascular mechanics.
\newblock {\em Advances in Engineering Software}, 171:103173, Sept. 2022.

\bibitem{bouillotGeometricalDeploymentBraided2016}
P.~Bouillot, O.~Brina, R.~Ouared, H.~Yilmaz, M.~Farhat, G.~Erceg, K.-O.
  Lovblad, M.~I. Vargas, Z.~Kulcsar, and V.~M. Pereira.
\newblock Geometrical deployment for braided stent.
\newblock {\em Medical Image Analysis}, 30:85--94, 2016.

\bibitem{bouillot_virtual_versus_real_2016}
P.~Bouillot, O.~Brina, H.~Yilmaz, M.~Farhat, G.~Erceg, K.-O. Lovblad, M.~I.
  Vargas, Z.~Kulcsar, and V.~M. Pereira.
\newblock Virtual-versus-{Real} {Implantation} of {Flow} {Diverters}:
  {Clinical} {Potential} and {Influence} of {Vascular} {Geometry}.
\newblock {\em American Journal of Neuroradiology}, 37(11):2079--2086, Nov.
  2016.

\bibitem{Boyle2017}
M.~Boyle.
\newblock The integration of angular velocity.
\newblock {\em Advances in Applied Clifford Algebras}, 27(3):2345–2374, May
  2017.

\bibitem{Briganti2015}
F.~Briganti, G.~Leone, M.~Marseglia, G.~Mariniello, F.~Caranci, A.~Brunetti,
  and F.~Maiuri.
\newblock Endovascular treatment of cerebral aneurysms using flow-diverter
  devices: A systematic review.
\newblock {\em The Neuroradiology Journal}, 28(4):365–375, Aug. 2015.

\bibitem{Brilstra1999}
E.~H. Brilstra, G.~J.~E. Rinkel, Y.~van~der Graaf, W.~J.~J. van Rooij, and
  A.~Algra.
\newblock Treatment of intracranial aneurysms by embolization with coils: A
  systematic review.
\newblock {\em Stroke}, 30(2):470–476, Feb. 1999.

\bibitem{Britz2004}
G.~W. Britz, L.~Salem, D.~W. Newell, J.~Eskridge, and D.~R. Flum.
\newblock Impact of surgical clipping on survival in unruptured and ruptured
  cerebral aneurysms: A population-based study.
\newblock {\em Stroke}, 35(6):1399–1403, June 2004.

\bibitem{chalouhi_review_2013}
N.~Chalouhi, B.~L. Hoh, and D.~Hasan.
\newblock Review of {Cerebral} {Aneurysm} {Formation}, {Growth}, and {Rupture}.
\newblock {\em Stroke}, 44(12):3613--3622, Dec. 2013.

\bibitem{cubit}
{Coreform LLC}.
\newblock Coreform cubit, version 2015.2.
\newblock [Computer software], 2015.
\newblock Orem, UT. Available at \url{http://coreform.com}.

\bibitem{crisfieldObjectivityStrainMeasures1999}
M.~A. Crisfield and G.~Jelenić.
\newblock Objectivity of strain measures in the geometrically exact
  three-dimensional beam theory and its finite-element implementation.
\newblock {\em Proceedings of the Royal Society A: Mathematical, Physical and
  Engineering Sciences}, 455(1983):1125--1147, Mar. 1999.

\bibitem{damianoCompactingSingleFlow2017}
R.~Damiano, V.~Tutino, N.~Paliwal, D.~Ma, J.~Davies, A.~Siddiqui, and H.~Meng.
\newblock Compacting a {{Single Flow Diverter}} versus {{Overlapping Flow
  Diverters}} for {{Intracranial Aneurysms}}: {{A Computational Study}}.
\newblock {\em American Journal of Neuroradiology}, 38(3):603--610, Mar. 2017.

\bibitem{Datz2026}
J.~C. Datz, I.~Steinbrecher, J.~Krefting, L.-C. Engel, A.~Popp, M.~R. Pfaller,
  H.~Schunkert, and W.~A. Wall.
\newblock Influence of coronary plaque morphology on local mechanical states
  and associated in-stent restenosis.
\newblock {\em Journal of Biomechanical Engineering}, 148(4), Mar. 2026.

\bibitem{Datz2025}
J.~C. Datz, I.~Steinbrecher, C.~Meier, N.~Hagmeyer, L.-C. Engel, A.~Popp, M.~R.
  Pfaller, H.~Schunkert, and W.~A. Wall.
\newblock Patient-specific coronary angioplasty simulations — a
  mixed-dimensional finite element modeling approach.
\newblock {\em Computers in Biology and Medicine}, 189:109914, May 2025.

\bibitem{demeerssemanExperimentalInvestigationMicrostructure2026}
N.~Demeersseman, D.~Nolan, A.~Glynn, F.~Digeronimo, Y.~Guendouz, N.~Famaey, and
  C.~Lally.
\newblock Experimental investigation of the microstructure and mechanics of
  human middle cerebral arteries.
\newblock {\em Journal of the Mechanical Behavior of Biomedical Materials},
  176:107333, Apr. 2026.

\bibitem{desai_adenosine_2017}
V.~R. Desai, A.~L. Rosas, and G.~W. Britz.
\newblock Adenosine to facilitate the clipping of cerebral aneurysms:
  literature review.
\newblock {\em Stroke and Vascular Neurology}, 2(4), Dec. 2017.

\bibitem{dhar_morphology_2008}
S.~Dhar, M.~Tremmel, J.~Mocco, M.~Kim, J.~Yamamoto, A.~H. Siddiqui, L.~N.
  Hopkins, and H.~Meng.
\newblock {Morphology} {parameters} {for} {intracranial} {aneurysm} {rupture}
  {risk} {assessment}.
\newblock {\em Neurosurgery}, 63(2):185--197, Aug. 2008.

\bibitem{dholakiaHemodynamicsFlowDiverters2017}
R.~Dholakia, C.~Sadasivan, D.~J. Fiorella, H.~H. Woo, and B.~B. Lieber.
\newblock Hemodynamics of {Flow} {Diverters}.
\newblock {\em Journal of Biomechanical Engineering}, 139(021002), Jan. 2017.

\bibitem{DUrso2011}
P.~I. D’Urso, G.~Lanzino, H.~J. Cloft, and D.~F. Kallmes.
\newblock Flow diversion for intracranial aneurysms: A review.
\newblock {\em Stroke}, 42(8):2363–2368, Aug. 2011.

\bibitem{eddleman_endovascular_2013}
C.~S. Eddleman, B.~G. Welch, A.~Z. Vance, K.~L. Rickert, J.~A. White, G.~L.
  Pride, and P.~D. Purdy.
\newblock Endovascular coils: properties, technical complications and salvage
  techniques.
\newblock {\em Journal of NeuroInterventional Surgery}, 5(2):104--109, Mar.
  2013.

\bibitem{Fedorov2012MRI}
A.~Fedorov, R.~Beichel, J.~Kalpathy-Cramer, J.~Finet, J.-C. Fillion-Robin,
  S.~Pujol, C.~Bauer, D.~Jennings, F.~M. Fennessy, M.~Sonka, J.~Buatti, S.~R.
  Aylward, J.~V. Miller, S.~Pieper, and R.~Kikinis.
\newblock {3D Slicer} as an image computing platform for the quantitative
  imaging network.
\newblock {\em Magnetic Resonance Imaging}, 30(9):1323--1341, Nov. 2012.

\bibitem{fernandezComputationChangeLength2015}
H.~Fernandez, J.~M. Macho, J.~Blasco, L.~S. Roman, W.~Mailaender, L.~Serra, and
  I.~Larrabide.
\newblock Computation of the change in length of a braided device when deployed
  in realistic vessel models.
\newblock {\em International Journal of Computer Assisted Radiology and
  Surgery}, 10(10):1659--1665, Oct. 2015.

\bibitem{Fiehler2024}
J.~Fiehler, S.~Ortega-Gutierrez, V.~Anagnostakou, J.~Cortese, H.~S. Cekirge,
  D.~Fiorella, R.~Hanel, Z.~Kulcsar, S.~Lamin, J.~Liu, P.~Lylyk, F.~A. Marden,
  V.~M. Pereira, M.-N. Psychogios, H.~Rice, A.~Rouchaud, I.~Saatci, A.~H.
  Siddiqui, L.~Spelle, P.~Yang, A.~Grams, and M.~J. Gounis.
\newblock Evaluation of flow diverters for cerebral aneurysm therapy:
  recommendations for imaging analyses in clinical studies, endorsed by
  {ESMINT}, {ESNR}, {OCIN}, {SILAN}, {SNIS}, and {WFITN}.
\newblock {\em Journal of NeuroInterventional Surgery}, 17(6):632–639, June
  2024.

\bibitem{findlay_causes_1998}
J.~M. Findlay and G.~M. Deagle.
\newblock Causes of {Morbidity} and {Mortality} {Following} {Intracranial}
  {Aneurysm} {Rupture}.
\newblock {\em Canadian Journal of Neurological Sciences}, 25(3):209--215, Aug.
  1998.

\bibitem{frankNumericalSimulationEndovascular2024}
M.~Frank, F.~Holzberger, M.~Horvat, J.~Kirschke, M.~Mayr, M.~Muhr,
  N.~Nebulishvili, A.~Popp, J.~Schwarting, and B.~Wohlmuth.
\newblock Numerical simulation of endovascular treatment options for cerebral
  aneurysms.
\newblock {\em GAMM-Mitteilungen}, 47(3):e202370007, 2024.

\bibitem{frank2026mechanicalmodelingbraidedneurovascular}
M.~Frank, I.~Steinbrecher, M.~Mayr, and A.~Popp.
\newblock Mechanical modeling of braided neurovascular flow diverters using a
  beam-to-beam and beam-to-surface contact formulation, 2026.

\bibitem{gandhifirst2026}
O.~H. Gandhi, S.~Almasri, W.~Ahmed, S.~R. Dumasia, N.~Yu, M.~S. Rashad, L.~J.
  Bagley, M.~Fiesta, and O.~A. Choudhri.
\newblock First clinical experience with the surpass elite flow diverter in the
  treatment of intracranial aneurysms.
\newblock {\em Neuroradiology}, 68(6):1575--1592, June 2026.

\bibitem{gasparotti_intracranial_2005}
R.~Gasparotti and R.~Liserre.
\newblock Intracranial aneurysms.
\newblock {\em European Radiology}, 15(3):441--447, Mar. 2005.

\bibitem{Gasser2010}
T.~Gasser, M.~Auer, F.~Labruto, J.~Swedenborg, and J.~Roy.
\newblock Biomechanical rupture risk assessment of abdominal aortic aneurysms:
  Model complexity versus predictability of finite element simulations.
\newblock {\em European Journal of Vascular and Endovascular Surgery},
  40(2):176–185, Aug. 2010.

\bibitem{gebauerHomogenizedConstrainedMixture2023}
A.~M. Gebauer, M.~R. Pfaller, F.~A. Braeu, C.~J. Cyron, and W.~A. Wall.
\newblock A homogenized constrained mixture model of cardiac growth and
  remodeling: Analyzing mechanobiological stability and reversal.
\newblock {\em Biomechanics and Modeling in Mechanobiology}, 22(6):1983--2002,
  Dec. 2023.

\bibitem{Guglielmi1991b}
G.~Guglielmi, F.~Vi\~{n}uela, J.~Dion, and G.~Duckwiler.
\newblock {Electrothrombosis of saccular aneurysms via endovascular approach
  --- Part 2: Preliminary clinical experience}.
\newblock {\em Journal of Neurosurgery}, 75(1):8--14, 1991.

\bibitem{Guglielmi1991a}
G.~Guglielmi, F.~Vi\~{n}uela, I.~Sepetka, and V.~Macellari.
\newblock {Electrothrombosis of saccular aneurysms via endovascular approach
  --- Part 1: Electrochemical basis, technique, and experimental results}.
\newblock {\em Journal of Neurosurgery}, 75:1--7, 1991.

\bibitem{hecker_comparison_2023}
C.~Hecker, E.~Broussalis, J.~A.~R. Pfaff, S.~Pikija, C.~J. Griessenauer, and
  M.~Killer-Oberpfalzer.
\newblock Comparison of the {Contour} {Neurovascular} {System} and {Woven}
  {EndoBridge} device for treatment of wide-necked cerebral aneurysms at a
  bifurcation or sidewall.
\newblock {\em Journal of Neurosurgery}, 139(2):563--572, Jan. 2023.

\bibitem{Higashida1997}
R.~T. Higashida, W.~Smith, D.~Gress, R.~Urwin, C.~F. Dowd, P.~A. Balousek, and
  V.~V. Halbach.
\newblock Intravascular stent and endovascular coil placement for a ruptured
  fusiform aneurysm of the basilar artery: Case report and review of the
  literature.
\newblock {\em Journal of Neurosurgery}, 87(6):944–949, Dec. 1997.

\bibitem{holzapfel_nonlinear_2002}
G.~A. Holzapfel.
\newblock {\em Nonlinear Solid Mechanics: A Continuum Approach for
  Engineering}.
\newblock John Wiley \& Sons, Chichester, 2000.

\bibitem{vmtk}
R.~Izzo, D.~Steinman, S.~Manini, and L.~Antiga.
\newblock The vascular modeling toolkit: A {Python} library for the analysis of
  tubular structures in medical images.
\newblock {\em Journal of Open Source Software}, 3(25):745, May 2018.

\bibitem{janiga_realistic_2013}
G.~Janiga, C.~Rössl, M.~Skalej, and D.~Thévenin.
\newblock Realistic virtual intracranial stenting and computational fluid
  dynamics for treatment analysis.
\newblock {\em Journal of Biomechanics}, 46(1):7--12, Jan. 2013.

\bibitem{jedwabStudyGeometricalMechanical1993}
M.~R. Jedwab and C.~O. Clerc.
\newblock A study of the geometrical and mechanical properties of a
  self-expanding metallic stent—theory and experiment.
\newblock {\em Journal of Applied Biomaterials}, 4(1):77--85, Mar. 1993.

\bibitem{jeken-ricoVirtualFlowDiverter2024}
P.~Jeken-Rico, Y.~Chau, A.~Goetz, V.~Lannelongue, J.~Sédat, and E.~Hachem.
\newblock Virtual flow diverter deployment and embedding for hemodynamic
  simulations.
\newblock {\em Computers in Biology and Medicine}, 180:109023, 2024.

\bibitem{keedy_overview_2006}
A.~Keedy.
\newblock An overview of intracranial aneurysms.
\newblock {\em McGill Journal of Medicine : MJM}, 9(2):141--146, July 2006.

\bibitem{Korja2017}
M.~Korja, R.~Kivisaari, B.~Rezai~Jahromi, and H.~Lehto.
\newblock Size and location of ruptured intracranial aneurysms: consecutive
  series of 1993 hospital-admitted patients.
\newblock {\em Journal of Neurosurgery}, 127(4):748–753, Oct. 2017.

\bibitem{lee_evolution_2022}
K.~S. Lee, J.~J.~Y. Zhang, V.~Nguyen, J.~Han, J.~N. Johnson, R.~Kirollos, and
  M.~Teo.
\newblock The evolution of intracranial aneurysm treatment techniques and
  future directions.
\newblock {\em Neurosurgical Review}, 45(1):1--25, Feb. 2022.

\bibitem{Li2020}
Y.~Li, S.~H. Chen, A.~M. Spiotta, P.~Jabbour, M.~R. Levitt, P.~Kan, C.~J.
  Griessenauer, A.~S. Arthur, J.~W. Osbun, M.~S. Park, N.~Chalouhi, A.~Sweid,
  S.~Q. Wolfe, K.~M. Fargen, A.~S. Dumont, T.~M. Dumont, M.-C. Brunet, S.~Sur,
  E.~Luther, A.~Strickland, D.~R. Yavagal, E.~C. Peterson, C.~M. Schirmer,
  O.~Goren, S.~Dalal, G.~Weiner, A.~Rosengart, D.~Raper, C.-J. Chen, P.~Amenta,
  T.~Scullen, C.~M. Kelly, C.~Young, M.~Nahhas, E.~Almallouhi, A.~Gunasekaran,
  S.~Pai, G.~Lanzino, W.~Brinjikji, M.~Abbasi, D.~Dornbos~III, N.~Goyal,
  J.~Peterson, M.~H. El-Ghanem, and R.~M. Starke.
\newblock Lower complication rates associated with transradial versus
  transfemoral flow diverting stent placement.
\newblock {\em Journal of NeuroInterventional Surgery}, 13(1):91–95, June
  2020.

\bibitem{liebig_intrasaccular_2015}
T.~Liebig, C.~Kabbasch, C.~Strasilla, A.~Berlis, W.~Weber, L.~Pierot,
  T.~Patankar, X.~Barreau, J.~Dervin, A.~Kuršumović, S.~Rath, B.~Lubicz, and
  J.~Klisch.
\newblock Intrasaccular {Flow} {Disruption} in {Acutely} {Ruptured}
  {Aneurysms}: {A} {Multicenter} {Retrospective} {Review} of the {Use} of the
  {WEB}.
\newblock {\em American Journal of Neuroradiology}, 36(9):1721--1727, Sept.
  2015.

\bibitem{Lubicz2010}
B.~Lubicz, L.~Collignon, G.~Raphaeli, J.-P. Pruvo, M.~Bruneau, O.~De~Witte, and
  X.~Leclerc.
\newblock Flow-diverter stent for the endovascular treatment of intracranial
  aneurysms: A prospective study in 29 patients with 34 aneurysms.
\newblock {\em Stroke}, 41(10):2247–2253, Oct. 2010.

\bibitem{lv_aneuguide_2024}
B.~Lv, M.~Sun, Y.~Shan, X.~Cao, Z.~Du, X.~Liu, R.~Zhang, X.~Leng, J.~Fiehler,
  A.~H. Siddiqui, J.~Xiang, and J.~Wang.
\newblock {AneuGuide}™ software-assisted vs. manual measurements in sizing
  for pipeline embolization device: {An} agreement study.
\newblock {\em Computers in Biology and Medicine}, 168:107715, Jan. 2024.

\bibitem{maComputerModelingDeployment2012}
D.~Ma, G.~F. Dargush, S.~K. Natarajan, E.~I. Levy, A.~H. Siddiqui, and H.~Meng.
\newblock Computer modeling of deployment and mechanical expansion of
  neurovascular flow diverter in patient-specific intracranial aneurysms.
\newblock {\em Journal of Biomechanics}, 45(13):2256--2263, Aug. 2012.

\bibitem{maHighFidelityVirtual2013}
D.~Ma, T.~M. Dumont, H.~Kosukegawa, M.~Ohta, X.~Yang, A.~H. Siddiqui, and
  H.~Meng.
\newblock High {{Fidelity Virtual Stenting}} ({{HiFiVS}}) for {{Intracranial
  Aneurysm Flow Diversion}}: {{In Vitro}} and {{In Silico}}.
\newblock {\em Annals of Biomedical Engineering}, 41(10):2143--2156, Oct. 2013.

\bibitem{Maier2010}
A.~Maier, M.~W. Gee, C.~Reeps, J.~Pongratz, H.-H. Eckstein, and W.~A. Wall.
\newblock A comparison of diameter, wall stress, and rupture potential index
  for abdominal aortic aneurysm rupture risk prediction.
\newblock {\em Annals of Biomedical Engineering}, 38(10):3124–3134, May 2010.

\bibitem{mantilla_clinical_2023}
D.~Mantilla, C.~A. Ferreira-Prada, M.~Galvis, O.~Vargas, C.~Valenzuela-Santos,
  P.~Canci, M.~Ochoa, F.~Nicoud, and V.~Costalat.
\newblock Clinical impact of {Sim}\&{Size}® simulation software in the
  treatment of patients with cerebral aneurysms with flow-diverter {Pipeline}
  stents.
\newblock {\em Interventional Neuroradiology}, 29(1):47--55, Feb. 2023.

\bibitem{maragkosOverviewDifferentFlow2020}
G.~A. Maragkos, A.~A. Dmytriw, M.~M. Salem, V.~M. Tutino, H.~Meng, C.~Cognard,
  P.~Machi, T.~Krings, and V.~Mendes~Pereira.
\newblock Overview of {Different} {Flow} {Diverters} and {Flow} {Dynamics}.
\newblock {\em Neurosurgery}, 86(Supplement\_1):S21--S34, Jan. 2020.

\bibitem{meierGeometricallyExactFinite2019a}
C.~Meier, A.~Popp, and W.~A. Wall.
\newblock Geometrically {Exact} {Finite} {Element} {Formulations} for {Slender}
  {Beams}: {Kirchhoff}–{Love} {Theory} {Versus} {Simo}–{Reissner} {Theory}.
\newblock {\em Archives of Computational Methods in Engineering},
  26(1):163--243, Jan. 2019.

\bibitem{meierUnifiedApproachBeamtobeam2017}
C.~Meier, W.~A. Wall, and A.~Popp.
\newblock A unified approach for beam-to-beam contact.
\newblock {\em Computer Methods in Applied Mechanics and Engineering},
  315:972--1010, Mar. 2017.

\bibitem{mousaviPatientspecificStressAnalyses2017}
S.~J. Mousavi and S.~Avril.
\newblock Patient-specific stress analyses in the ascending thoracic aorta
  using a finite-element implementation of the constrained mixture theory.
\newblock {\em Biomechanics and Modeling in Mechanobiology}, 16(5):1765--1777,
  Oct. 2017.

\bibitem{mutEffectsFlowDivertingDevice2012}
F.~Mut and J.~Cebral.
\newblock Effects of {Flow}-{Diverting} {Device} {Oversizing} on {Hemodynamics}
  {Alteration} in {Cerebral} {Aneurysms}.
\newblock {\em AJNR: American Journal of Neuroradiology}, 33(10):2010--2016,
  Nov. 2012.

\bibitem{ngo_virtual_2023}
N.~T. Ngo, F.~Flottmann, F.~Iori, M.~Bonfanti, A.~Mandaltsi, J.~Fiehler, and
  M.~Bester.
\newblock Virtual implantation of {Derivo} {Embolization} {Devices} using
  {PreSize} {Neurovascular} software: {Accuracy} evaluation and size selection
  comparison study.
\newblock {\em Interventional Neuroradiology}, Oct. 2023.

\bibitem{OrtegaGutierrez2023}
S.~Ortega-Gutierrez, A.~Rodriguez-Calienes, J.~Vivanco-Suarez, H.~S. Cekirge,
  R.~A. Hanel, M.~Dibas, S.~Lamin, H.~Rice, I.~Saatci, D.~Fiorella, P.~Lylyk,
  F.~Baltacioglu, I.~Lylyk, V.~Mendes~Pereira, M.~J. Gounis, and J.~Fiehler.
\newblock Braid stability after flow diverter treatment of intracranial
  aneurysms: a systematic review and meta-analysis.
\newblock {\em Journal of NeuroInterventional Surgery}, 17(3):298–303, Dec.
  2023.

\bibitem{ospelComparisonPipelineEmbolization2019}
J.~Ospel, G.~Gascou, V.~Costalat, L.~Piergallini, K.~Blackham, and D.~Zumofen.
\newblock Comparison of {{Pipeline Embolization Device Sizing Based}} on
  {{Conventional 2D Measurements}} and {{Virtual Simulation Using}} the
  {{Sim}}\&{{Size Software}}: {{An Agreement Study}}.
\newblock {\em American Journal of Neuroradiology}, Feb. 2019.

\bibitem{patankar_how_2022}
T.~Patankar, J.~Madigan, J.~Downer, H.~Sonwalkar, P.~Cowley, and F.~Iori.
\newblock How precise is {PreSize} {Neurovascular}? {Accuracy} evaluation of
  flow diverter deployed-length prediction.
\newblock {\em Journal of Neurosurgery}, 137(4):1072--1080, Feb. 2022.

\bibitem{piergallini_virtual_2020}
L.~Piergallini, F.~Cagnazzo, G.~Conte, C.~Dargazanli, I.~Derraz, P.-H. Lefevre,
  G.~Gascou, D.~Mantilla, C.~Riquelme, A.~Bonafe, and V.~Costalat.
\newblock Virtual simulation with {Sim}\&{Size} software for {Pipeline} {Flex}
  {Embolization}: evaluation of the technical and clinical impact.
\newblock {\em Journal of NeuroInterventional Surgery}, 12(10):968--973, Oct.
  2020.

\bibitem{Pierot_2013}
L.~Pierot and A.~K. Wakhloo.
\newblock Endovascular treatment of intracranial aneurysms.
\newblock {\em Stroke}, 44(7):2046--2054, 2013.

\bibitem{PozoSoler2017}
J.~Pozo~Soler, A.~F. Frangi, and {The @neurIST Consortium}.
\newblock {Database of Cerebral Artery Geometries including Aneurysms at the
  Middle Cerebral Artery Bifurcation}.
\newblock Dataset, The University of Sheffield, May 2017.

\bibitem{raghavanBiomechanicalToolEvaluate2000}
M.~L. Raghavan and D.~A. Vorp.
\newblock Toward a biomechanical tool to evaluate rupture potential of
  abdominal aortic aneurysm: Identification of a finite strain constitutive
  model and evaluation of its applicability.
\newblock {\em Journal of Biomechanics}, 33(4):475--482, Apr. 2000.

\bibitem{Rai2023}
A.~T. Rai, S.~Boo, J.~Downer, J.~DuPlessis, R.~Rautio, M.~Sinisalo, J.~Pekkola,
  V.~Carraro~do Nascimento, C.~Given, and T.~Patankar.
\newblock High variability in physician estimations of flow-diverting stent
  deployment versus presize neurovascular software simulation: a comparison
  study.
\newblock {\em Journal of NeuroInterventional Surgery}, 16(6):559–566, June
  2023.

\bibitem{Ravindran2019}
K.~Ravindran, M.~Salem, A.~Alturki, A.~Thomas, C.~Ogilvy, and J.~Moore.
\newblock Endothelialization following flow diversion for intracranial
  aneurysms: A systematic review.
\newblock {\em American Journal of Neuroradiology}, 40(2):295–301, Jan. 2019.

\bibitem{reissnerOnedimensionalFinitestrainBeam1972}
E.~Reissner.
\newblock On one-dimensional finite-strain beam theory: {The} plane problem.
\newblock {\em Zeitschrift für angewandte Mathematik und Physik ZAMP},
  23(5):795--804, Sept. 1972.

\bibitem{rice_canetto_review_2025}
T.~E. Rice-Canetto, A.~Ueno, E.~Whitney, L.~Reier, R.~Houston, and J.~Siddiqi.
\newblock A {Review} of the {Current} {Literature} on {Cerebral} {Aneurysms}.
\newblock {\em Cureus}, Mar. 2025.

\bibitem{Rothe2026}
M.~Rothe, T.~Liebig, M.~Renz, M.~T. Berndt-M\"{u}ck, D.~M. Hedderich, D.~Sepp,
  B.~Meyer, C.~Negwer, J.~Bodden, F.~Schoeberl, J.~Rueckel, J.~S. Kirschke,
  S.~Wunderlich, T.~Boeckh-Behrens, and C.~Maegerlein.
\newblock Virtual simulation accurately predicts in vivo flow diverter length
  for intracranial aneurysm treatment: a multicenter validation study.
\newblock {\em Journal of NeuroInterventional Surgery}, page
  jnis–2025–024781, Jan. 2026.

\bibitem{sanders_software_based_2025}
J.~V. Sanders, M.~Oliver, L.~Obradó, N.~Montes, K.~Joshi, and D.~Lopes.
\newblock Software-based simulation for pipeline vantage flow diverter
  preprocedural assessment: {Method} and validation study.
\newblock {\em Interventional Neuroradiology}, July 2025.

\bibitem{shapiroVariablePorosityPipeline2014}
M.~Shapiro, E.~Raz, T.~Becske, and P.~K. Nelson.
\newblock Variable {{Porosity}} of the {{Pipeline Embolization Device}} in
  {{Straight}} and {{Curved Vessels}}: {{A Guide}} for {{Optimal Deployment
  Strategy}}.
\newblock {\em American Journal of Neuroradiology}, 35(4):727--733, Apr. 2014.

\bibitem{Shehata2022}
M.~A. Shehata, M.~K. Ibrahim, S.~Ghozy, C.~Bilgin, M.~S. Jabal, R.~Kadirvel,
  and D.~F. Kallmes.
\newblock Long-term outcomes of flow diversion for unruptured intracranial
  aneurysms: a systematic review and meta-analysis.
\newblock {\em Journal of NeuroInterventional Surgery}, 15(9):898–902, Sept.
  2022.

\bibitem{shiozakiComputationalModelingBraidedstent2021}
S.~Shiozaki, T.~Otani, S.~Fujimura, H.~Takao, and S.~Wada.
\newblock Computational modeling of braided-stent deployment for interpreting
  the mechanism of stent flattening.
\newblock {\em International Journal for Numerical Methods in Biomedical
  Engineering}, 37(12):e3335, Dec. 2021.

\bibitem{simoDynamicsSpaceRods1988}
J.~C. Simo and L.~Vu-Quoc.
\newblock On the dynamics in space of rods undergoing large motions — {A}
  geometrically exact approach.
\newblock {\em Computer Methods in Applied Mechanics and Engineering},
  66(2):125--161, Feb. 1988.

\bibitem{abaqus2009}
M.~Smith.
\newblock {\em ABAQUS/Standard User's Manual, Version 6.9}.
\newblock Dassault Syst{\`e}mes Simulia Corp, United States, 2009.

\bibitem{stahlAssessmentFlowdiverterEfficacy2023}
J.~Stahl, L.~M.~M. Marsh, M.~Thormann, A.~Ding, S.~Saalfeld, D.~Behme, and
  P.~Berg.
\newblock Assessment of the flow-diverter efficacy for intracranial aneurysm
  treatment considering pre- and post-interventional hemodynamics.
\newblock {\em Computers in Biology and Medicine}, 156:106720, Apr. 2023.

\bibitem{Steinbrecher2025}
I.~Steinbrecher, N.~Hagmeyer, C.~Meier, and A.~Popp.
\newblock A consistent mixed-dimensional coupling approach for {1D} {Cosserat}
  beams and {2D} surfaces in {3D} space.
\newblock {\em Computational Mechanics}, 76(5):1233–1260, June 2025.

\bibitem{Steinbrecher2026}
I.~Steinbrecher, N.~Hagmeyer, C.~Meier, and A.~Popp.
\newblock A variationally consistent beam-to-beam point coupling formulation
  for geometrically exact beam theories.
\newblock {\em Acta Mechanica}, Aug. 2026.

\bibitem{ivodissertion}
I.~S. Steinbrecher.
\newblock {\em Mixed-dimensional finite element formulations for beam-to-solid
  interaction}.
\newblock PhD thesis, Universität der Bundeswehr München, 2022.

\bibitem{BeamMe}
{Steinbrecher, Ivo and Rudlstorfer,David}.
\newblock {B}eam{M}e -- {A} general purpose {3D} beam finite element input
  generator.
\newblock \url{https://beamme-py.github.io/beamme}, 2025.
\newblock Accessed: 2026-10-01.

\bibitem{surpasselite}
{Stryker Neurovascular}.
\newblock Surpass {E}lite {F}low {D}iverter.
\newblock
  \url{https://www.stryker.com/us/en/neurovascular/products/surpass-elite.html},
  2026.
\newblock Accessed: 2026-10-28.

\bibitem{Taubinsmoother}
G.~Taubin.
\newblock A signal processing approach to fair surface design.
\newblock In {\em Proceedings of the 22nd annual conference on Computer
  graphics and interactive techniques}, pages 351--358, New York, NY, USA,
  1995. Association for Computing Machinery.

\bibitem{thormann_computational_2024}
M.~Thormann, J.~Stahl, L.~Marsh, S.~Saalfeld, N.~Sillis, A.~Ding, A.~Mpotsaris,
  P.~Berg, and D.~Behme.
\newblock Computational {Flow} {Diverter} {Implantation}—{A} {Comparative}
  {Study} on {Pre}-{Interventional} {Simulation} and {Post}-{Interventional}
  {Device} {Positioning} for a {Novel} {Blood} {Flow} {Modulator}.
\newblock {\em Fluids}, 9(3):55, Mar. 2024.

\bibitem{tong_predicting_2023}
X.~Tong, Y.~Shan, X.~Leng, J.~Chen, J.~Fiehler, A.~H. Siddiqui, X.~Hu, A.~Liu,
  and J.~Xiang.
\newblock Predicting flow diverter sizing using the {AneuGuide}™ software: a
  validation study.
\newblock {\em Journal of NeuroInterventional Surgery}, 15(1):57--62, Jan.
  2023.

\bibitem{toth_intracranial_2018}
G.~Toth and R.~Cerejo.
\newblock Intracranial {Aneurysms}: {Review} of {Current} {Science} and
  {Management}.
\newblock {\em Vascular Medicine}, 23(3):276--288, June 2018.

\bibitem{TrevenSaje2015}
A.~Treven and M.~Saje.
\newblock Integrating rotation and angular velocity from curvature.
\newblock {\em Advances in Engineering Software}, 85:26--42, 2015.

\bibitem{ubachsComputationalModelingBraided2023}
R.~Ubachs, O.~van~der Sluis, S.~Smith, and J.~Mertens.
\newblock Computational modeling of braided venous stents — {Effect} of
  design features and device-tissue interaction on stent performance.
\newblock {\em Journal of the Mechanical Behavior of Biomedical Materials},
  142:105857, June 2023.

\bibitem{VandeGeest2006}
J.~P. Vande~Geest, M.~S. Sacks, and D.~A. Vorp.
\newblock A planar biaxial constitutive relation for the luminal layer of
  intra-luminal thrombus in abdominal aortic aneurysms.
\newblock {\em Journal of Biomechanics}, 39(13):2347–2354, Jan. 2006.

\bibitem{vollherbst_web_2020}
D.~F. Vollherbst, S.~Hohenstatt, S.~Schönenberger, M.~Bendszus, and M.~A.
  Möhlenbruch.
\newblock {WEB} as a combined support and embolization device in a giant
  partially thrombosed donut-shaped aneurysm.
\newblock {\em Journal of Clinical Neuroscience}, 75:210--212, May 2020.

\bibitem{Wakhloo2014}
A.~K. Wakhloo, P.~Lylyk, J.~de~Vries, C.~Taschner, J.~Lundquist, A.~Biondi,
  M.~Hartmann, I.~Szikora, L.~Pierot, N.~Sakai, H.~Imamura, N.~Sourour,
  I.~Rennie, M.~Skalej, O.~Beuing, A.~Bonafe, F.~Mery, F.~Turjman, P.~Brouwer,
  E.~Boccardi, L.~Valvassori, S.~Derakhshani, M.~W. Litzenberg, and M.~J.
  Gounis.
\newblock Surpass flow diverter in the treatment of intracranial aneurysms: A
  prospective multicenter study.
\newblock {\em American Journal of Neuroradiology}, 36(1):98--107, Aug. 2014.

\bibitem{wallace_balloon_assisted_2019}
A.~N. Wallace, E.~Samaniego, Y.~Kayan, C.~P. Derdeyn, J.~E. Delgado~Almandoz,
  S.~Dandapat, J.~L. Fease, M.~Thomas, A.~M. Milner, J.~M. Scholz, and
  S.~Ortega-Gutiérrez.
\newblock Balloon-assisted coiling of cerebral aneurysms with the dual-lumen
  {Scepter} {XC} balloon catheter: {Experience} at two high-volume centers.
\newblock {\em Interventional Neuroradiology: Journal of Peritherapeutic
  Neuroradiology, Surgical Procedures and Related Neurosciences},
  25(4):414--418, Aug. 2019.

\bibitem{weisbeckerGeneralizedPrestressingAlgorithm2014}
H.~Weisbecker, D.~M. Pierce, and G.~A. Holzapfel.
\newblock A generalized prestressing algorithm for finite element simulations
  of preloaded geometries with application to the aorta.
\newblock {\em International Journal for Numerical Methods in Biomedical
  Engineering}, 30(9):857--872, 2014.

\bibitem{wermer_risk_2007}
M.~J.~H. Wermer, I.~C. van~der Schaaf, A.~Algra, and G.~J.~E. Rinkel.
\newblock Risk of {Rupture} of {Unruptured} {Intracranial} {Aneurysms} in
  {Relation} to {Patient} and {Aneurysm} {Characteristics}: {An} {Updated}
  {Meta}-{Analysis}.
\newblock {\em Stroke}, 38(4):1404--1410, Apr. 2007.

\bibitem{yang2020intra}
X.~Yang, D.~Xia, T.~Kin, and T.~Igarashi.
\newblock {IntrA}: {3D} intracranial aneurysm dataset for deep learning.
\newblock In {\em Proceedings of the IEEE/CVF Conference on Computer Vision and
  Pattern Recognition}, pages 2656--2666, 2020.

\bibitem{py06nimg}
P.~A. Yushkevich, J.~Piven, H.~Cody~Hazlett, R.~Gimpel~Smith, S.~Ho, J.~C. Gee,
  and G.~Gerig.
\newblock User-guided {3D} active contour segmentation of anatomical
  structures: Significantly improved efficiency and reliability.
\newblock {\em NeuroImage}, 31(3):1116--1128, 2006.

\bibitem{Zunino2016a}
P.~Zunino, J.~Tamna\v{c}a, E.~Cutr\`{i}, S.~\v{C}ani\'{c}, L.~Formaggia, and
  F.~Migliavacca.
\newblock Integrated stent models based on dimension reduction: Review and
  future perspectives.
\newblock {\em Annals of Biomedical Engineering}, 44(2):604--617, 2016.

\bibitem{zavodszkyNovelVirtualFlow2020}
G.~Závodszky, B.~Csippa, G.~Paál, and I.~Szikora.
\newblock A novel virtual flow diverter implantation method with realistic
  deployment mechanics and validated force response.
\newblock {\em International Journal for Numerical Methods in Biomedical
  Engineering}, 36(6):e3340, 2020.

\end{thebibliography}

\section*{Acknowledgements}
The work described in this contribution has been funded by the Deutsche
Forschungsgemeinschaft (DFG, German Research Foundation) within the project
``Multi-scale algorithms and simulation methodologies for the long-term prognosis
of endovascular interventions in cerebral aneurysms'' (project number 465242983) within
the DFG priority programme ``SPP 2311: Robust coupling of continuum-biomechanical in
silico models to establish active biological system models for later use in clinical
applications -- Co-design of modeling, numerics and usability''.

The figures presented in this work have been created using the Adobe Illustrator
plug-in LaTeX2AI \url{https://github.com/latex2ai/LaTeX2AI}.

\section*{Data Availability Statement}

All simulations were conducted using the open-source multiphysics solver 4C. The
remaining data that support the findings of this study are available from the
corresponding author upon reasonable request.

\section*{Ethics Statement}

The study was approved by the local Research Ethics Committee of the Technical
University of Munich (186/20S A1). Informed consent was not applicable due to the
retrospective design in accordance with the standards of the local Ethics Committee.
The study was performed in accordance with the guidelines of the Declaration of
Helsinki.

\section*{Declaration of Competing Interest}

Jan Kirschke is a shareholder of Bonescreen GmbH and has received speaker honoraria
from Bracco and Novartis. The remaining authors declare that they have no known
competing financial interests or personal relationships that could have appeared to
influence the work reported in this paper.

\section*{CRediT authorship contribution statement}


\textbf{Martin Frank:} Writing -- Original Draft Preparation, Visualization, Methodology, Software.
\textbf{Ivo Steinbrecher:} Writing -- Review \& Editing, Methodology, Software, Supervision.
\textbf{Julian Schwarting:} Writing -- Review \& Editing, Visualization, Data Curation, Supervision.
\textbf{Matthias Mayr: } Writing -- Review \& Editing, Methodology, Project Administration, Resources.
\textbf{Chiara Emrich: } Visualization, Data Curation.
\textbf{Jan Kirschke: } Writing -- Review \& Editing, Resources, Project Administration, Funding Acquisition.
\textbf{Alexander Popp: } Writing -- Review \& Editing, Resources, Conceptualization, Funding Acquisition.

All authors read and approved the final manuscript.

\section*{Declaration of generative AI and AI-assisted technologies in the
  manuscript preparation process}
During the preparation of this work the authors used \textit{GPT-5.6 Sol} (OpenAI) and
\textit{Claude Opus 5.5} (Anthropic) in order to improve the readability, language, and
structure of the present manuscript and to assist with the formatting of references.
After using these tools, the authors reviewed and edited the content as needed and take
full responsibility for the content of the published article.

\end{document}